\documentclass[aps,prl,10pt,twocolumn,superscriptaddress,floatfix,longbibliography]{revtex4-2}
\usepackage{graphicx}
\usepackage{amsmath,amssymb,bm}
\usepackage{xcolor}
\usepackage[colorlinks=true,linkcolor=blue!50!black,citecolor=blue!50!black,urlcolor=blue!50!black]{hyperref}

\newcommand{\MeVfm}{\,\mathrm{MeV\,fm^{-3}}}
\newcommand{\dd}{\mathrm{d}}
\newcommand{\tconv}{\tau_{\rm conv}}

\newcommand{\Qs}{Q^{*}}
\newcommand{\Hs}{H^{*}}

\begin{document}

\title{Is Hadron--Quark Conversion Slow Enough to Stabilize Hybrid Stars?}

\author{Chen Zhang}
\affiliation{School of Physics Science and Engineering, Tongji University, Shanghai 200092, China}

\date{\today}

\begin{abstract}
Stability studies of cold hybrid stars often assume phase conversion is rapid or slow
compared with radial oscillations.
We explicitly calculate conversion timescales at the macroscopic hadron--quark interface.
For unpaired two- or three-flavor cores, diffusion sets the timescale, typically seconds to years.
Yet most of the branch stabilized by slow conversion is secularly unstable:
a separate mode grows, typically in seconds to weeks per local e-fold.
In a model with a color-flavor-locked core, slow interfacial strangeness production can extend
the growth time from hours to billions of years.
\end{abstract}

\maketitle


\textbf{\textit{Introduction.}}---A first-order transition to quark matter may leave a neutron star
with a sharp interface between a hadronic mantle and a quark core~\cite{Xia2020,Yasutake2016}. The response of that
interface to a radial perturbation affects the stability of the star~\cite{Haensel1989,Pereira2018}.
If matter crossing the interface converts quickly compared with the oscillation period
(rapid conversion), the interface stays on the transition isobar and, in the usual treatment
with the equilibrium adiabatic index, the turning-point criterion holds. If conversion is slow, the interface is tied to the fluid and stars that this criterion would classify as unstable
can remain stable against radial oscillations,
forming a branch with distinctive masses, radii and spectra~\cite{Lugones2023,Mariani2019,Ranea2022,Rau2023,RauSalaben2023,Zhang2026,Mariani2026}.
How does the conversion time $\tconv$ compare with the oscillation period, and what does that imply for stability?

The quantum nucleation of quark droplets in metastable hadronic matter
has been studied in the context of neutron-star conversion~\cite{Iida1997a,Iida1997b,Iida1998,RenZhang2020}.
Similar nucleation arguments have been invoked to motivate slow conversion
at hadron--quark interfaces in hybrid stars~\cite{Pereira2018,Lugones2023,LugonesGrunfeld2021}.
Yet conversion at an existing interface need not involve droplet nucleation.
Translating a planar interface costs no additional surface energy, and curvature
corrections are negligible for macroscopic cores [see Supplemental Material (SM)~\cite{supplement}, Sec.~\ref{sec:eos}].
For three-flavor quark matter, weak production and diffusion of strangeness can
limit the speed of a conversion front~\cite{Olinto1987,Furusawa2016} and dissipate
energy in a periodically driven interface~\cite{Alford2015}.
For both two and three flavors, the time $\tconv$ governing the linear response of an existing interface remains uncertain.

Here we first compute the diffusion-limited conversion time $\tconv$ for a cold interface between nucleonic ($npe\mu$) matter and
unpaired two-flavor quark matter.
Even at a planar interface, conversion at fixed flavor and lepton fractions
costs Gibbs energy near the transition pressure $P_{\mathrm{trans}}$.
Conversion remains possible if neutrons and proton--electron pairs cross
in proportions different from those in the parent fluid.
With both exchanges in local equilibrium, diffusion of lepton number
on both sides of the interface limits the rate. The same star can have damped kHz oscillations
and a separate mode that grows on much longer time scales.
For three flavors we compare bulk production and diffusion of strangeness
in an unpaired core with production confined to the interface of a paired core.

\textbf{\textit{Setup.}}---We assume local charge neutrality and a Maxwell interface
at $P_{\mathrm{trans}}$, with $\hbar=c=k_B=1$. We neglect thermal feedback and
use zero-temperature thermodynamics. The local temperature $T$ enters
transport and reaction rates.
We explore local temperatures from $10^5$ to $10^9$~K, spanning a broad range of neutron-star cooling stages.
Let $\omega$ be the angular frequency of a radial mode measured at infinity.
At the interface $\omega_{\rm loc}=\omega e^{-\Phi_{\rm trans}}$,
where $\Phi_{\rm trans}\equiv\Phi(r_{\rm trans})$ and the lapse $e^\Phi$ is normalized to unity at infinity.
In interface proper time $t$ the mode drives a Lagrangian pressure perturbation $\Delta P_{\rm trans}(t)=
\mathrm{Re}[\Delta P_{\rm trans}e^{i\omega_{\rm loc} t}]$.
At the equilibrium interface radius $r_{\rm trans}$ we take
$\Delta P_{\rm trans}\equiv\Delta P(r_{\rm trans})$ real.
It is continuous and uniform across the thin diffusion layers.

Let $\Delta P_{\mathrm{conv}}(t)$ denote the pressure interval
spanned in the unperturbed star by the converted layer, positive for
conversion of nucleonic matter $H$ into quark matter $Q$.
Its complex amplitude $\Delta P_{\mathrm{conv}}$ gives the magnitude and phase relative to the drive.
Of the layer driven across $P_{\mathrm{trans}}$, none converts in the slow
limit and all of it converts in the rapid limit,
\begin{equation}
\Delta P_{\mathrm{conv}}=0\ \ (\text{slow}),\qquad \Delta P_{\mathrm{conv}}=\Delta P_{\mathrm{trans}}\ \ (\text{rapid}).
\label{eq:limits}
\end{equation}

The local gravitational acceleration~\cite{Thorne1977} is
\begin{equation}
g\equiv\frac{1}{\varepsilon_j+P}\Bigl|\frac{\dd P}{\dd z}\Bigr|_j
=\frac{m+4\pi r^{3}P}{r^{2}\sqrt{1-2m/r}}\,.
\label{eq:gj}
\end{equation}
Here $\varepsilon_j$ is the energy density in $j=H,Q$, $z$ is proper
distance and $m$ the mass within radius $r$ in geometrized units. The Tolman--Oppenheimer--Volkoff
equation gives the second form, so $g$ is continuous. Since
$\varepsilon_j+P=n_j\mu$ with baryon density $n_j$ and common Gibbs energy per baryon $\mu$,
the pressure changes by $\mu g$ per unit baryon column in either phase.
The converted baryon column is thus $N_{\rm conv}\equiv\Delta P_{\rm conv}/(\mu g)$.
For the same pressure perturbation, rapid conversion would give
$N_{\rm rap}\equiv\Delta P_{\rm trans}/(\mu g)$.

At leading order we solve the radial pulsation equations~\cite{Chandrasekhar1964,Gondek1997,Karlovini2004,Pereira2018}
with the slow junction and a fixed-composition adiabatic index in the diffusing part of $H$~\cite{Canullan2025}.
In two-flavor $Q$ we approximate this index by its equilibrium value (SM, Sec.~\ref{sec:modes}).
We denote the angular frequencies at infinity for the slow and rapid junctions
by $\omega_{\rm slow}$ and $\omega_{\rm rapid}$, respectively.
Comparing the two limiting junctions, we call a star stable only for slow conversion if its fundamental mode
satisfies $\omega_{0,\rm slow}^2>0>\omega_{0,\rm rapid}^2$ with the same
bulk indices. When the composition or phase content is frozen, the slope
of mass $M$ versus central pressure $P_c$ alone cannot determine radial stability~\cite{Pereira2018,Canullan2025,Jimenez2026}.
We measure the growth rate $\gamma$ and $\tconv$ in proper time at the interface.

\begin{figure}[!htbp]
\includegraphics[width=\columnwidth]{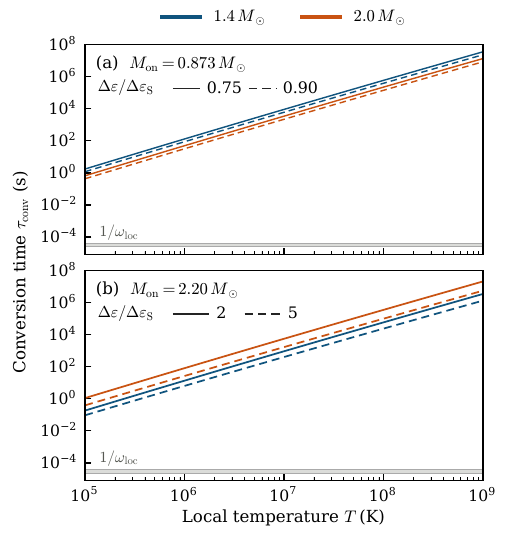}
\caption{Local conversion times for small oscillations of GM1 stars with
quark sound speed squared $c_s^2=1/2$ in both panels. Color denotes mass and line style denotes the energy-density jump in units of the Seidov value.
In each panel the shaded band spans $1/\omega_{\rm loc}$ for the slow-junction
fundamental modes of the four stars on fixed zero-temperature backgrounds
(SM, Secs.~\ref{sec:eos} and~\ref{sec:modes}).
(a) Both masses lie on the rising branch at $P_{\rm trans}=15.00\MeVfm$.
(b) At $184.05\MeVfm$ the mass peaks at core onset $M_{\rm on}=2.20\,M_\odot$.
All four stars in (b) satisfy $\omega_{0,\rm slow}^2>0>\omega_{0,\rm rapid}^2$
and are marked in Fig.~\ref{fig:growth} at $10^7$~K.}
\label{fig:tconv}
\end{figure}

Write $\xi\equiv\Delta r/r$ and, for the slow-junction mode, $\xi_{\rm trans}\equiv\xi(r_{\rm trans})$.
The stars in Fig.~\ref{fig:tconv} combine GM1 nucleonic matter~\cite{GM1991}
with constant-sound-speed quark cores~\cite{Alford2013} (SM, Sec.~\ref{sec:eos}).
For two flavors we freeze weak reactions during oscillations.
We test this assumption for the stars in Fig.~\ref{fig:tconv} and four others (SM, Sec.~\ref{sec:weak}).

\textbf{\textit{Diffusion-limited conversion.}}---Let $Y_i\equiv n_i/n$ be the number of particles of species $i$ per baryon.
The proton fraction $Y_H$ in $H$ and excess up-quark fraction
$Y_Q\equiv Y_u-1$ in $Q$ each equal the total lepton fraction in their phase.
At $P_{\mathrm{trans}}$ the two phases attain the same minimum Gibbs energy per baryon
at different compositions, $Y_H\ne Y_Q$. Converting an entire fluid element
at fixed flavor and lepton fractions therefore costs Gibbs energy in either
direction near coexistence (SM, Sec.~\ref{sec:eos}).

At the interface, strong interactions allow $n\leftrightarrow udd$
and $p\leftrightarrow uud$, while electrons cross separately with continuous
electrochemical potential. The neutral combination $p+e\leftrightarrow uud+e$
transfers a proton--electron pair. Neutrons and pairs can cross in proportions
different from those in the incident fluid. Each baryon converted from $H$
to $Q$ releases $\Delta Y\equiv Y_H-Y_Q$ of lepton number. Diffusion redistributes
this excess without weak reactions.

We first take one lepton species, with fraction $Y$.
Let $\mu(P,Y)$ be the Gibbs energy per baryon and
$v\equiv\partial\mu/\partial P=1/n$ the volume per baryon. We define
\begin{equation}
\mu_L\equiv\frac{\partial\mu}{\partial Y},\qquad
a\equiv\frac{\partial v}{\partial Y}=\frac{\partial\mu_L}{\partial P},\qquad
\chi\equiv\frac{\partial\mu_L}{\partial Y}.
\label{eq:defs}
\end{equation}
Here $\mu_L$ is the chemical potential conjugate to lepton number.
Its gradient drives lepton diffusion. The coefficient $a$ measures the
response of $\mu_L$ to compression at fixed composition, while the
compositional stiffness $\chi$ measures its response to changes in $Y$
at fixed pressure.
In $H$, $\mu_L=\mu_p+\mu_e-\mu_n$, and in $Q$,
$\mu_L=\mu_u+\mu_e-\mu_d$. Both vanish in beta equilibrium.
Thus $\mu_L$ differs from the electron chemical potential $\mu_e$.

\textbf{\textit{Bulk.}} With weak reactions frozen, lepton number moves
relative to the baryons by diffusion. In phase $j$ a fluid element
that retains its composition acquires $\mu_L=a_j\Delta P_{\mathrm{trans}}$.
The departure $\theta_j\equiv\mu_L-a_j\Delta P_{\mathrm{trans}}$ from this value obeys
$\partial_t\theta_j=D_j\,\partial_z^2\theta_j$ with diffusivity $D_j$ and vanishes far from
the interface (SM, Sec.~\ref{sec:linear}).

\textbf{\textit{Interface.}} We assume that both exchanges reach local equilibrium
at the interface. This kinetic assumption gives continuity of
$\mu_B=\mu-Y\mu_L$ and $\mu_L$. Since $\dd\mu_B=v\,\dd P-Y\,\dd\mu_L$,
the Clapeyron relation gives $a_{\rm co}\equiv\dd\mu_L/\dd P=\Delta v/\Delta Y$
along coexistence, with $\Delta v\equiv v_H-v_Q$. Within each phase $a_j$
is the slope at fixed composition. The pressure perturbation at the moving
interface is $\Delta P_{\mathrm{trans}}-\Delta P_{\mathrm{conv}}$. Hence at $z=0$,
\begin{equation}
\begin{aligned}
\mu_L&=a_{\rm co}\,(\Delta P_{\mathrm{trans}}-\Delta P_{\mathrm{conv}}),\\
\theta_j(0)&=(a_{\rm co}-a_j)\,\Delta P_{\mathrm{trans}}-a_{\rm co}\,\Delta P_{\mathrm{conv}} .
\end{aligned}
\label{eq:ya}
\end{equation}

\textbf{\textit{Conservation at the interface.}} In a half space, at distance $z$
into phase $j$, $\theta_j(z)=\theta_j(0)\exp[-z\sqrt{i\omega_{\rm loc}/D_j}]$,
with the square root of positive real part. The lepton flux into phase $j$ is
$\sqrt{i\omega_{\rm loc}}\,e_j\theta_j(0)$ with $e_j\equiv n_j\sqrt{D_j}/\chi_j$.
Conservation gives the Stefan condition~\cite{Carslaw1959},
\begin{multline}
i\omega_{\rm loc}\,N_{\rm conv}\,\Delta Y\\
=\sqrt{i\omega_{\rm loc}}\sum_{j=H,Q}e_j
\bigl[(a_{\rm co}-a_j)\,\Delta P_{\mathrm{trans}}-a_{\rm co}\,\Delta P_{\mathrm{conv}}\bigr].
\label{eq:stefan}
\end{multline}

\textbf{\textit{Volume response.}} The modes feel the interface through the change
$\delta V$ of volume per unit area beyond compression at fixed composition,
\begin{equation}
\delta V=-\Delta v\,N_{\rm conv}+\sum_ja_j\,q_j
=-\sum_j(a_{\rm co}-a_j)\,q_j .
\label{eq:dVmain}
\end{equation}
The volume changes by $-\Delta v$ per converted baryon~\cite{Alford2015}
and by $a_j$ per unit of lepton number $q_j=e_j\theta_j(0)/\sqrt{i\omega_{\rm loc}}$
stored per unit area in layer $j$. Integrating the flux balance
(\ref{eq:stefan}) gives $\sum_j q_j=\Delta Y\,N_{\rm conv}$,
which yields the second equality.

\textbf{\textit{Solution.}} Equations~(\ref{eq:ya})--(\ref{eq:dVmain}) give the full
frequency-dependent interface response (SM, Sec.~\ref{sec:linear}),
\begin{equation}
\begin{aligned}
\frac{N_{\rm conv}}{N_{\rm rap}}
=\frac{\Delta P_{\mathrm{conv}}}{\Delta P_{\mathrm{trans}}}&=\frac{Z}{1+F_P Z},\\
\mathcal{R}\equiv\frac{\delta V}{\delta V_{\rm rap}}&=Z\Bigl(F_V-\frac{Z}{1+F_P Z}\Bigr),
\end{aligned}
\label{eq:Rexact}
\end{equation}
where $\delta V_{\rm rap}\equiv-\Delta v\,N_{\rm rap}$.
The two ratios describe the converted baryon column and the volume response,
respectively, normalized to their rapid-conversion values.
The latter includes the contribution from lepton redistribution and
determines the radial displacement jump. The frequency dependence enters through
$Z\equiv(i\omega_{\rm loc}\tconv)^{-1/2}$, with
\begin{equation}
\medmuskip=2mu \thickmuskip=3mu
\tconv=\Bigl(\frac{\sqrt{D_H}}{L_H}+\frac{\sqrt{D_Q}}{L_Q}\Bigr)^{-2},\;
\frac{1}{L_j}\equiv\frac{n_j\mu g(a_{\rm co}-a_j)}{\Delta Y\chi_j},
\label{eq:tconv}
\end{equation}
\begin{equation}
F_V\equiv\sum_j\phi_j\Bigl(1-\frac{a_j}{a_{\rm co}}\Bigr),\quad
\phi_j=\frac{\sqrt{D_j\tconv}}{L_j},
\label{eq:F}
\end{equation}
and $F_P\equiv\sum_j\phi_j/(1-a_j/a_{\rm co})$.
Of the lepton flux driven by $\Delta P_{\mathrm{trans}}$ alone in Eq.~(\ref{eq:stefan}),
a fraction $\phi_j$ enters phase $j$, with $\phi_H+\phi_Q=1$.
The factor $F_V$ accounts for the volume change due to lepton redistribution,
while $F_P$ describes the feedback of interface motion on the diffusive driving force.

After a small pressure step $P_{\rm step}$, the ratio of the
converted baryon column to its rapid-conversion value initially grows as
$\Delta P_{\rm conv}(t)/P_{\rm step}\simeq 2\sqrt{t/(\pi\tconv)}$
[SM, Eq.~(\ref{eq:convstepshort})]. Thus $\tconv$ sets the time to convert
a given small fraction of the layer driven across $P_{\rm trans}$.
This diffusion-limited conversion timescale is independent of amplitude and frequency.

In a local linear extrapolation, moving the interface a distance $L_j>0$
from the transition isobar changes the adjacent composition by $\Delta Y$
in magnitude. The composition mismatch thus sets $L_j$, even when
diffusion samples only a thin layer per cycle.

\textbf{\textit{Junction condition.}} Pressure balance and the jump in
$\xi$ due to $\delta V$ give [SM, Sec.~\ref{sec:linear},
Eqs.~(\ref{eq:jumpP}) and (\ref{eq:jumpxi})]
\begin{equation}
[\Delta P]=0,\qquad
\left[\xi-\mathcal R\,\frac{\Delta P}{rP'}\right]=0 ,
\label{eq:junction}
\end{equation}
where the jump is the $H$ value minus the $Q$ value and $P'\equiv\dd P/\dd r$.
Setting $\mathcal R=0$ or 1 gives the slow or rapid junction, respectively.
Thus $\omega_{\rm slow}\equiv\omega|_{\mathcal R=0}$.
Earlier spectra used real junction parameters~\cite{Rau2023,RauSalaben2023}.
Here diffusion determines both amplitude and phase.
With weak reactions frozen, unequal bulk lepton potentials can drive
exchange even without net conversion. Thus Eq.~(\ref{eq:Rexact}) need
not approach the rapid junction at low frequency [SM, Eq.~(\ref{eq:reslow})].
Once the layers span a phase the half-space model fails.

\textbf{\textit{High-frequency limit.}} For $|Z|\ll\min(1,F_V,1/F_P)$,
Eq.~(\ref{eq:Rexact}) gives to first order in $Z$
\begin{equation}
\frac{\Delta P_{\mathrm{conv}}}{\Delta P_{\mathrm{trans}}}\simeq\frac{1}{\sqrt{i\omega_{\rm loc}\tconv}},\qquad
\mathcal{R}\simeq\frac{F_V}{\sqrt{i\omega_{\rm loc}\tconv}}.
\label{eq:R}
\end{equation}
The contraction $-\delta V$ lags the pressure by $45^\circ$, and the work
absorbed equals the heat produced by diffusion (SM, Sec.~\ref{sec:linear}).

Phase $j$ takes up a fraction $\phi_j$ of the released lepton number.
The volume change per converted baryon is thus
$-\Delta v+\Delta Y\sum_j\phi_ja_j=-F_V\,\Delta v$.

\begin{figure}[!htbp]
\centering
\includegraphics[width=\columnwidth]{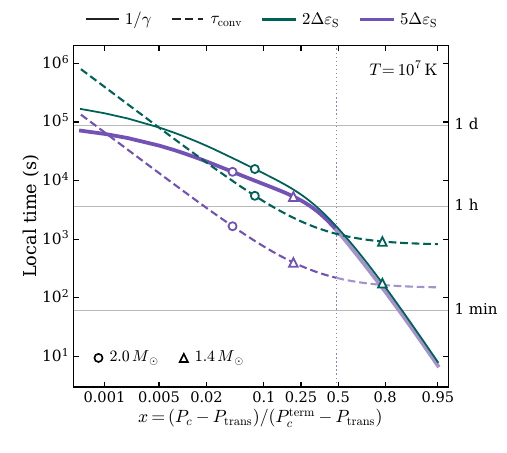}
\caption{Local linear growth time $1/\gamma$ (solid) and conversion time $\tconv$
(dashed) along the two GM1 sequences of Fig.~\ref{fig:tconv}(b) with
$c_s^2=1/2$ at $10^7$~K. Both exchanges equilibrate locally and weak reactions are frozen.
Circles and triangles mark the stars of Fig.~\ref{fig:tconv}(b).
Fractional central pressure $x$ (logit scale) runs from 0 at
core onset to 1 at slow-junction neutrality.
For $5\Delta\varepsilon_{\rm S}$ the lighter segments beyond the dotted
line assume that quark matter persists above the GM1 table range.}
\label{fig:growth}
\end{figure}

\textbf{\textit{Muons.}} With both electrons and muons, the total lepton fraction is
$Y\equiv Y_e+Y_\mu$, where $Y_e\equiv n_e/n$ and $Y_\mu\equiv n_\mu/n$.
With weak reactions frozen, electron and muon numbers
are separately conserved. Each species carries a distinct number flux
relative to the baryons in the nucleonic mantle.
Muons cannot cross the interface while the adjacent quark matter lacks
available states. We take any core muons to comove with the baryons,
so that $Y_\mu$ remains fixed in each core fluid element.
Including both fluxes preserves the full form of the local response in
Eq.~(\ref{eq:Rexact}) [SM, Eqs.~(\ref{eq:psi3}) and~(\ref{eq:dV3})].
We retain both fluxes in the calculations for Figs.~\ref{fig:tconv} and~\ref{fig:growth}.

\textbf{\textit{Transport coefficients.}}---Proton--neutron collisions limit the
drift of the charged component relative to neutrons in $H$~\cite{Kraav2021}.
When electron--muon interdiffusion is fast, the diffusivity of the slow mode
that changes the proton fraction is (SM, Secs.~\ref{sec:muons} and~\ref{sec:transport})
\begin{equation}
D_H=Y_H(1-Y_H)^{2}\,\frac{\chi_H\,\tau_{pn}}{m_p^{*}}.
\label{eq:DH}
\end{equation}
Here $\chi_H$ is the effective stiffness including muons.
Lepton collisions govern the fast interdiffusion mode.
For normal matter we use the local $pn$ collision rate
$\tau_{pn}^{-1}\simeq{4.7\times10^{14}}[T/(10^7\,\mathrm K)]^2(\rho_{\rm nuc}/\rho)^{1/3}\,\mathrm{s}^{-1}$~\cite{YS1990,Passamonti2017},
with $\rho\equiv(\varepsilon+P)/c^2$ and
$\rho_{\rm nuc}=2.8\times10^{14}\,\mathrm{g\,cm^{-3}}$.
We take the proton effective mass to be $m_p^*\simeq0.6m_p$~\cite{Passamonti2017,Beloborodov2016}
and scale the uncertain $pn$ friction~\cite{Dommes2020} by $1/3$ and $3$ in sensitivity tests
(SM, Secs.~\ref{sec:transport} and~\ref{sec:modeltests}).

For two unpaired quark flavors we adapt Eq.~(34) of
Ref.~\cite{Alford2015}, based on Ref.~\cite{Heiselberg1993}, to obtain the flavor
diffusivity $D_f=\pi q_D^{2/3}/(24\alpha_s^2 h T^{5/3})$,
with $T$ in energy units and $h\simeq1.81$. The Debye wave number is given by
$q_D^2=N_f g_s^2\mu_q^2/(2\pi^2)$ with $N_f=2$ and $\alpha_s\equiv g_s^2/(4\pi)$.
At quark Fermi momenta of a few hundred MeV the coupling need not be small.
We use $\alpha_s=1$ as a transport benchmark independent of the quark
equation of state and test values down to $0.2$ (SM, Sec.~\ref{sec:stratified}).
For constant-sound-speed cores we use the mean Fermi momentum
$\mu_q\equiv(k_{Fu}+k_{Fd})/2$ in $D_f$, with $k_{Fi}=(\pi^2 n_i)^{1/3}$.
Charge neutrality makes electrons follow the up-quark excess.
If we neglect their drag, electrons increase the restoring force without changing the flavor mobility.
This gives the upper estimate
${D_Q=(\chi_Q/\chi_q)D_f}$ (SM, Sec.~\ref{sec:transport}), where
$\chi_q\equiv\partial(\mu_u-\mu_d)/\partial Y$ at fixed $P$ and $Y_\mu$.
For ultrarelativistic electrons and a small density response at fixed pressure,
$\chi_Q\simeq\chi_q+\mu_e/(3Y_e)$.
The equation of state fixes $\chi_Q/\chi_q$. For the models used in Fig.~\ref{fig:tconv},
the small electron fraction on the quark side of the interface raises $D_Q/D_f$ to $29$--$83$.

\textbf{\textit{Results.}}---Figure~\ref{fig:tconv} compares $1.4$ and $2.0\,M_\odot$ stars
with energy-density jumps $\Delta\varepsilon\equiv\varepsilon_Q-\varepsilon_H$ below (a)
or well above (b) the Seidov threshold $\Delta\varepsilon_{\rm S}=(\varepsilon_{\rm trans}+3P_{\rm trans})/2$,
with $\varepsilon_{\rm trans}$ the hadronic energy density at core onset~\cite{Seidov1971}.
We choose $c_s^2=1/2$ in both panels, a value used in slow-conversion
studies~\cite{Ranea2022}. A larger quark sound speed can extend the
slow-stable branch when the mass decreases monotonically from core
onset~\cite{Mariani2026} (see SM, Sec.~\ref{sec:third}, for $c_s^2=1/3$).
Both equations of state in Fig.~\ref{fig:tconv}(a) support stars above $2\,M_\odot$
and yield binary tidal deformabilities within the GW170817 low-spin 90\% highest
posterior density interval~\cite{GW170817Properties} throughout the mass-ratio
range considered (SM, Fig.~\ref{fig:mrtides}).
In (b), agreement with this interval depends on which stellar branches the binary
components occupy (see Appendix~\ref{app:models}).

Along each sequence $\tconv\propto g^{-2}$. At $10^7$~K, $\tconv$ in (a) falls
with mass from $150$ to $57.0$~min ($0.75\,\Delta\varepsilon_{\rm S}$)
and from $100$ to $36.5$~min ($0.90\,\Delta\varepsilon_{\rm S}$).
In (b) the ordering reverses because the heavier star lies closer
to core onset, where $g$ is smaller.
A larger jump increases the volume change per converted baryon and thus the drive
(SM, Sec.~\ref{sec:pt}): from $2$ to $5\,\Delta\varepsilon_{\rm S}$, $\tconv$ falls
from $15.2$ to $6.7$~min at $1.4\,M_\odot$ and from $92$ to $28$~min at $2.0\,M_\odot$.
For all eight stars over $10^5$--$10^9$~K,
$\omega_{\rm loc}\tconv>3.98\times10^3$ and $|\mathcal{R}|<0.017$,
within $1.7\%$ of a slow junction.
We assume nucleonic mantles and frozen weak reactions.
In both panels the Fermi-surface approximation forbids quark direct Urca at the interface (SM, Sec.~\ref{sec:pt}).

Conversion becomes \emph{faster} as cooling confines collisions
to a narrower shell around the Fermi surface. For all eight stars in
Fig.~\ref{fig:tconv}, $\tconv$ scales approximately as $T^{1.8}$
over $10^5$--$10^9$~K (SM, Sec.~\ref{sec:transport}).

\textbf{\textit{Limits in amplitude.}}---Linearity requires a change in quark charge per
baryon much smaller than $Y_Q$ (SM, Sec.~\ref{sec:linear}).
In Fig.~\ref{fig:tconv}(b) the quark electron chemical
potential is only $0.29$--$0.65$~MeV below the muon mass.
Muon entry can then change the interface conditions at
$|\xi_{\rm trans}|$ as small as $9.2\times10^{-6}$ (SM, Sec.~\ref{sec:pt}).

\textbf{\textit{Damping and stability.}}---For a stable mode, expanding
the junction condition~(\ref{eq:junction}) about the slow limit gives
$\omega^2\simeq\omega_{\rm slow}^2+K\mathcal R$,
with $K\equiv\partial\omega^2/\partial\mathcal R|_0<0$ for the modes
considered here (SM, Sec.~\ref{sec:damping}).
To first order we evaluate $\mathcal R$ at the local frequency
$\omega_{\rm loc}=\omega_{\rm slow}e^{-\Phi_{\rm trans}}$.
The $45^\circ$ lag in Eq.~(\ref{eq:R}) then gives
\begin{equation}
\mathrm{Im}\,\omega=
\frac{F_V|K|}{2\sqrt{2}\,\omega_{\rm slow}\sqrt{\omega_{\rm loc}\tconv}} .
\label{eq:damping}
\end{equation}
For the eight stars in Fig.~\ref{fig:tconv}, the fractional correction
$|K\mathcal R|/\omega_{\rm slow}^2$ stays below $0.049$ over $10^5$--$10^9$~K.

At $10^7$~K, these stars have interface damping times
at infinity $t_d\equiv1/\mathrm{Im}\,\omega$ of $0.36$--$9.3$~s and quality factors
$\mathcal Q\equiv\omega_{\rm slow}t_d/2$ of $2.1\times10^3$--$8.0\times10^4$.
At fixed stellar structure, Eq.~(\ref{eq:damping}) gives
$t_d\propto\sqrt{\tconv}/F_V$ (SM, Sec.~\ref{sec:damping}).
In two reference stars, bulk viscosity from nucleonic direct Urca
can dominate at high $T$ or large amplitude (SM, Sec.~\ref{sec:weak}).

\textbf{\textit{Secular instability.}}---Frozen phase and composition can provide
a restoring force during an oscillation. On longer time scales conversion
and diffusion redistribute baryons and leptons. A perturbation can then
grow while lowering the star's energy, even at fixed baryon and lepton numbers.

For growth as $e^{\gamma t}$ the diffusion lengths $\sqrt{D_j/\gamma}$
can span much of a phase. We therefore solve for diffusion and
quasistatic radial motion throughout the finite, stratified star,
with composition and transport coefficients varying with radius.
Lepton storage enters the volume of each fluid element, leaving only conversion
in the displacement jump. The rate $\gamma$ is the eigenvalue of the transport equations and
interface conditions, Eqs.~(\ref{eq:endflux}) and (\ref{eq:endinterface}), solved with the
radial equations [SM, Eqs.~(\ref{eq:radialdP}) and (\ref{eq:stratxi})]; see Appendix~\ref{app:growthmethod}.
With weak reactions frozen, electron and muon numbers are separately conserved.
As $\gamma\to0$, redshifted lepton potentials become uniform within
each connected diffusion region. For fixed regions and exchange channels
the conserved numbers fix any static neutral point $P_c^*$ independently of the mobilities.

Take the $2.0\,M_\odot$ star in Fig.~\ref{fig:tconv}(b) with
$c_s^2=1/2$ and twice the Seidov jump at $10^7$~K. With both transfers
equilibrated, $|\Delta P_{\mathrm{conv}}/\Delta P_{\mathrm{trans}}|=7.59\times10^{-5}$ at the local fundamental
frequency of $5.03$~kHz. The same star has a growing mode with
$\Delta P_{\mathrm{conv}}/\Delta P_{\mathrm{trans}}=0.554$ and a local e-folding time of $4.37$~h.
A generic perturbation thus excites both a damped oscillation and a growing mode,
with respective e-folding times of $1.79$~s and $9.25$~h at infinity. The sign of the growing amplitude determines the direction of
net conversion.
For this mode, mantle weak reactions are negligible at small amplitudes.
Extrapolating linearly in compression, we estimate that the mantle weak rate reaches $\gamma$ at
$\Delta P_{\rm trans}/P_{\rm trans}\simeq2.8\times10^{-4}$
(SM, Sec.~\ref{sec:stratified}).

With weak reactions frozen we find growth at every sampled central
pressure on both descending branches [Fig.~\ref{fig:growth}].
For sufficiently small two-flavor cores, a fixed jump above the Seidov threshold
guarantees growth even at fixed lepton numbers if both exchanges equilibrate
and the sufficient stability condition in SM, Eq.~(\ref{eq:coregap}), holds.
Let $x\equiv(P_c-P_{\rm trans})/(P_c^{\rm term}-P_{\rm trans})$,
with $P_c^{\rm term}$ the slow-junction neutral point.
For twice the Seidov jump, from $x=0.1$ to $0.9$,
$\tconv$ falls by a factor of $5.2$ ($73$ to $14$~min) while $1/\gamma$
falls by a factor of $392$ ($3.67$~h to $34$~s).
Toward the slow-junction neutral point, less conversion suffices to
overcome the weakening restoring force. Here $\Delta P_{\mathrm{conv}}/\Delta P_{\mathrm{trans}}$ falls from
$0.56$ to $0.17$.

In Fig.~\ref{fig:growth}, the logarithmic slopes of $\tconv$ and $1/\gamma$
with respect to $\alpha_s$ both lie in $[0,5/3]$ and reflect local diffusion
and the core's share of dissipation, respectively
[SM, Eqs.~(\ref{eq:convAlpha}) and~(\ref{eq:growthalpha})].
At twice the Seidov jump, lowering $\alpha_s$ from 1 to 0.2
shortens $\tconv$ by a factor of 6.23 at both masses in Fig.~\ref{fig:tconv}(b),
yet reduces $1/\gamma$ by only $0.63\%$ at $2.0\,M_\odot$ and by $82\%$ at $1.4\,M_\odot$,
where the core carries $0.65\%$ and half of the mode's dissipation.
With weak reactions frozen, the ordering of $\tconv$ and $1/\gamma$
in all four stars of Fig.~\ref{fig:tconv}(b) persists over $10^5$--$10^9$~K (SM, Fig.~\ref{fig:growthT}).
Setting $D_Q=D_f$ can reverse it (Appendix~\ref{app:controls}).

Growth requires neither proton--electron exchange nor core muons.
Neutron exchange alone suffices in the $2.0\,M_\odot$ example (Appendix~\ref{app:controls}),
and growth persists in two $2.0\,M_\odot$ stars with muon-free cores (SM, Sec.~\ref{sec:third}).

To test the dependence on stellar structure, we compare GM1, DD2~\cite{Typel2010} and TM1e~\cite{Shen2020}
at $M_{\rm on}=2.01\,M_\odot$ for $c_s^2=1/3,1$ and jumps of $1.05$--$2$ times the Seidov value
(SM, Fig.~\ref{fig:growthmulti}).
At the central-pressure midpoint of the first or only branch of each of the 24 sequences,
local growth times at $10^7$~K with both exchanges equilibrated range from $3.7$--$7.6$~min for TM1e with $c_s^2=1/3$
to $1.1$--$3.2$~days for GM1 with $c_s^2=1$.
Conversion is $10$--$14$ times slower in these GM1 stars, and their stiff cores strengthen
the restoring force, raising $1/\gamma$ from $0.5$--$0.9$ to $20$--$36$ times $\tconv$.
With weak reactions frozen, $P_c^*$ can precede or follow the rapid-junction
neutral point depending on the mantle (see Appendix~\ref{app:models}).

\textbf{\textit{Strangeness in an unpaired core.}}---Where do the strange quarks
come from when the core grows? An existing $uds$ core can supply them
by diffusion while $u+d\leftrightarrow u+s$ replenishes them in the
bulk~\cite{Olinto1987,Alford2015}. We retain the local equilibrium of
neutron and proton--electron exchange. Neither carries strangeness.
For a baryon flux $J_B$ from the mantle into the core, the outward
diffusive flux at the quark surface must therefore be
$J_s^Q=Y_s^Q J_B$, where $Y_s^Q\equiv n_s/n_Q$.
When the core shrinks, the flux reverses and returns excess strange quarks
to the core, where the inverse weak reaction can consume them. Both
directions are thus open with a purely nucleonic mantle.

We solve for strangeness and lepton transport together, retaining the
time dependence of both (SM, Sec.~\ref{sec:uds}). To compare cores of similar
stiffness we use the $c_s^2=1/3$ counterpart of the $2.0\,M_\odot$ star
at twice the Seidov jump in Fig.~\ref{fig:tconv}(b) (SM, Fig.~\ref{fig:third}).
At $10^7$~K with Urca reactions frozen, this two-flavor reference has $\tconv=92$~min
and a growth time of $3.69$~h ($4.37$~h at $c_s^2=1/2$).
We match the unpaired three-flavor star in mass, transition pressure and jump.
With three flavors, $\tconv$ increases to $4.77$~d,
a factor of 74, while the growth time increases only to $5.21$~h. For the $1.4\,M_\odot$ pair, closer to slow-junction
neutrality, it increases from $9.53$ to $63.4$~s (SM, Fig.~\ref{fig:uds}).

In the $2.0\,M_\odot$ three-flavor star,
$|\Delta P_{\rm conv}/\Delta P_{\rm trans}|$ is $8.89\times10^{-6}$
at the local fundamental frequency of $4.89$~kHz and $0.527$ in the growing mode.
The local strangeness relaxation time $\tau_s=0.45$~s just inside
the core lies between the two mode time scales.
During an oscillation $\omega_{\rm loc}\tau_s\simeq1.4\times10^4$, so diffusion
draws on the strange quarks already in the core. For the growing mode
$\gamma\tau_s\simeq2.4\times10^{-5}$, so weak reactions can replenish
them. The growth time can thus be shorter than $\tconv$, which
characterizes the high-frequency response.

With strangeness conserved, the two $uds$ stars straddle a static
neutral point (SM, Sec.~\ref{sec:uds}). Redistribution suffices for growth
at $1.4\,M_\odot$. At $2.0\,M_\odot$ we find growth only with nonleptonic reactions.
A faster mode needs a larger strangeness flux.
At $10^7$~K, raising the production rate by $10^5$ at fixed structure
shortens $1/\gamma$ from $5.21$ to $5.06$~h at $2.0\,M_\odot$ but from
$63.4$ to $41.4$~s at $1.4\,M_\odot$.

\textbf{\textit{Secular growth with a color-flavor-locked core.}}---In color-flavor-locked
(CFL) matter the three quark flavors occur in equal numbers and the
neutral bulk contains no leptons~\cite{Alford1999,RajagopalWilczek2001}.
We assume a purely nucleonic mantle. Hyperons, if present, could
supply strangeness from the hadronic side~\cite{Alford2015}.
In the limit considered here, pairing suppresses quark transport of strangeness,
and we neglect transport by kaons and other bulk carriers.
We neglect lepton storage in the charged boundary layers~\cite{Alford2001}.
Each baryon converted from the mantle then leaves all its leptons
behind and requires one $d\to s$ transition. If strangeness
equilibrates instantaneously, lepton diffusion in the mantle alone sets
$\tconv$ for frozen Urca reactions (SM, Sec.~\ref{sec:cfl}).

How does a finite rate of strangeness production affect the growing
mode? Suppose the required weak reactions $u+d\leftrightarrow u+s$
occur at the interface. For a perturbation growing as $e^{\gamma t}$,
the baryon flux $J_B$ must equal the net production rate of strange
quarks per unit area,
\begin{equation}
J_B=\gamma\,\frac{\Delta P_{\rm conv}}{\mu g}
=\delta\,\Upsilon_s\lambda .
\label{eq:cflflux}
\end{equation}
Here $\lambda$ is the Gibbs energy released per converted baryon
after accounting for the leptons left in the mantle. We express the unknown rate per unit area
as the linear rate per unit volume in unpaired matter~\cite{Alford2015,Madsen1993},
$\Upsilon_s\lambda$, times an effective thickness $\delta$.
Here $\Upsilon_s\propto T^2$. The parameter $\delta$ specifies
the integrated reaction strength. Whether an unpaired layer
exists is a separate microscopic question.

We solve for $\gamma$ in a $2.0\,M_\odot$ star with a GM1 mantle and a
CFL core. We keep $P_{\rm trans}=184.05\MeVfm$ as in Fig.~\ref{fig:tconv}(b)
and take $c_s^2=1/3$ and a jump of $1.37\Delta\varepsilon_{\rm S}$.
The fundamental mode is stable for slow conversion and unstable for
rapid conversion. We couple Eq.~(\ref{eq:cflflux}) to quasistatic radial
motion of the entire star and to electron and muon transport with
direct Urca reactions in the mantle. The surface boundary condition
selects the growth rate (SM, Sec.~\ref{sec:cflstar}). Even for
instantaneous strangeness production, the mantle must accommodate
both lepton species.

At $10^7$~K the local e-folding time is $5.47$~h in this limit.
A hybrid star with an unpaired $uds$ core, matched in mass, transition pressure and
jump, gives $5.58$~h with bulk reactions and the same mantle processes.
In the unpaired core, diffusion supplies the interface with strange quarks
produced by bulk weak reactions over a characteristic depth of about $4$~m,
as estimated in a single-channel reaction--diffusion model (SM, Sec.~\ref{sec:cfl}).
For an illustrative $\delta=10$~fm in the CFL star, the mode still
grows, but one e-fold takes $5.65\times10^9$~yr. The ratio
$\Delta P_{\rm conv}/\Delta P_{\rm trans}$ changes only from $0.493$
to $0.496$. Nearly the same column must therefore convert per unit
pressure perturbation. The small flux supplied by the weak reaction then limits $\gamma$.

When interfacial strangeness production limits growth, $1/\gamma$ scales
as $1/(\delta T^2)$. For $\delta=10$~fm, freezing direct Urca in the mantle
changes the growth time by less than $1\%$ at all three temperatures
considered (SM, Table~\ref{tab:cflstar}). Nucleonic direct Urca can relax
the lepton excess but cannot supply the strangeness required by the core.

\textbf{\textit{Summary and outlook.}}---In this Letter, we present the first
microscopic calculation of the diffusion-limited conversion time governing
the linear response of hadron--quark interfaces in cold hybrid stars.
We find that slow conversion can stabilize radial oscillations while
leaving a hybrid star secularly unstable. At an existing interface, neutrons and
proton--electron pairs can cross independently, so lepton diffusion sets
$\tconv$ in our unpaired two-flavor models. At high frequencies the
interfacial contraction lags the pressure by $45^\circ$, damping the motion.
Yet a distinct mode grows over most of the central-pressure range
stabilized by slow conversion in our unpaired models. Diffusion can then
extend far beyond the thin layers sampled during kHz oscillations.
Transport and the star's restoring force jointly set the growth rate.
In unpaired three-flavor matter, strangeness diffusion can lengthen
$\tconv$ far more than $1/\gamma$. Bulk weak reactions can replenish
strange quarks during secular growth even when frozen during oscillations.
In our CFL model, slow strangeness production confined to the interface
can extend the growth time from hours to billions of years.

The short growth times we find disfavor unpaired cores in long-lived
stars on branches stabilized by slow conversion. Low-mass stars with
unusually small radii~\cite{Zhang2026} could thus probe CFL matter if
they persist on these branches. First, we must exclude faster instabilities and determine how stellar
survival depends on the initial perturbation, cooling and nonlinear evolution.
Second, microscopic calculations could quantify interfacial weak rates
and the effects of nucleon pairing~\cite{Page2013,Goglichidze2023} and
two-flavor color superconductivity~\cite{Alford2014} on transport.
Third, we could extend our framework to phase interfaces in self-bound
hybrid stars~\cite{ZhangPretel2026,Zhang2024,Yang2026}.

\textbf{\textit{Acknowledgments.}}---C.Z. is supported by the Fundamental Research Funds for the Central Universities and the Shanghai Pujiang Program. We thank Prof. Chengjun Xia, Prof. Enping Zhou and Prof. Huan Chen for helpful discussions at an early stage of this work.

\textbf{\textit{AI Use Disclosure.}}---Fable 5.2 (Anthropic) and GPT-6.2, 6.3 Astra (OpenAI) assisted with derivations, numerical implementations and cross  checks. They also assisted with drafting and review. The author proposed and directed the research, evaluated the physical assumptions and results, and takes full responsibility for this work.

\onecolumngrid
\clearpage
\twocolumngrid
\pdfbookmark[1]{End Matter}{endmethod}
\begin{center}
\textbf{End Matter}
\end{center}

\begingroup
\appendix
\setcounter{secnumdepth}{1}
\hypersetup{bookmarksnumbered=true}
\makeatletter
\def\toclevel@section{2}
\renewcommand{\section}{\@startsection{section}{1}{0pt}{0pt}{0pt}{\normalfont\small\bfseries\itshape}}
\def\@runin@to@section#1#2#3{#1#2:\ #3.\textnormal{---}}
\makeatother
\section{From diffusion to a stellar eigenvalue}
\leavevmode\label{app:growthmethod}We give the construction for a normal two-flavor core with no muons at its boundary.
Set the metric potential $\Phi$ to zero at $r_{\rm trans}$ so that
$e^{\gamma t}$ uses proper time there. Let $e^\Psi\dd r$ be the radial
proper length. Bold vectors are indexed by mobile lepton species.
Write $\bm\lambda$ for the potentials ($\mu_L$ for one species), $\bm a$
for their pressure derivatives at fixed composition and $\mathsf C\equiv n\chi^{-1}$
with $\chi_{ik}\equiv(\partial\lambda_i/\partial Y_k)_{P,Y_{j\ne k}}$
and $Y_k$ the lepton numbers per baryon. In the mantle
$\lambda_i\equiv\mu_p+\mu_i-\mu_n$ for each species $i=e,\mu$ present.
In the core $\lambda_e\equiv\mu_u+\mu_e-\mu_d$ and we hold any muon fraction fixed.
A vanishing weak rate conserves lepton number while allowing the local
fractions to change by $\bm y$, with
$n\bm y=\mathsf C(\bm\lambda-\bm a\Delta P)$.

The outward flux $\bm J$ in the baryon frame and its divergence obey
\begin{equation}
\begin{aligned}
\bm J&=-\mathsf L e^{-\Phi-\Psi}(e^\Phi\bm\lambda)',\\
(e^\Phi r^2\bm J)'&=-e^\Psi r^2
  \bigl(\gamma n\bm y+e^\Phi\mathsf\Upsilon\bm\lambda\bigr).
\end{aligned}
\label{eq:endflux}
\end{equation}
Here $\mathsf L$ is the mobility and $\mathsf\Upsilon$ contains local
linearized reaction rates. We prescribe a uniform local temperature.
With $\mathsf\Upsilon=0$ the static limit fixes the constant
redshifted potentials by integrated lepton balance.

For growth ($\omega=-i\gamma$), we neglect the inertial $\omega^2$ term [SM, Eq.~(\ref{eq:radialdP})]
since $\gamma/\omega_{\rm loc}<1.2\times10^{-5}$ for the stars in Fig.~\ref{fig:growth}
(SM, Sec.~\ref{sec:stratified}). We use fixed-composition adiabatic indices in both phases.
At fixed $\Delta P$ the volume per baryon changes by $\bm a^T\bm y$.
The corresponding term in $\xi'$ is $n\bm a^T\bm y/r$. Since this
accounts for storage throughout the fluid, the jump in displacement
at the sharp boundary is $[\xi]=\Delta P_{\mathrm{conv}}[1/(rP')]$. Using the thin-layer
volume response here would count storage twice.

For exchange equilibrium, $\lambda_e$ and $\Delta P$ are continuous.
With $\bm r_\ell\equiv(Y_e^H-Y_e^Q,Y_\mu^H)^T$ the numbers released per
converted baryon, the other interface conditions are
\begin{equation}
\begin{aligned}
\bm r_\ell^T\bm\lambda^I&=\Delta v(\Delta P_{\mathrm{trans}}-\Delta P_{\mathrm{conv}}),\\
\begin{pmatrix}J_e^H-J_e^Q\\ J_\mu^H\end{pmatrix}
&=\frac{\gamma\Delta P_{\mathrm{conv}}}{\mu g}\bm r_\ell .
\end{aligned}
\label{eq:endinterface}
\end{equation}
The superscript $I$ denotes an interface value. Here $\bm\lambda^I$ is evaluated on the mantle side.
We impose regularity and zero flux at the center. Muon flux vanishes
where muons disappear from the mantle, and electron flux at the outer
edge of the diffusion region (SM, Sec.~\ref{sec:stratified}). The crust retains its polytropic index.

Equations~(\ref{eq:endflux}) and (\ref{eq:endinterface}) and the radial equations
[SM, Eqs.~(\ref{eq:radialdP}) and (\ref{eq:stratxi})] form a linear boundary problem with eigenvalue $\gamma$.
We solve it on a mesh refined toward
the interface. With $\xi(0)=1$ we seek zeros of $\Delta P(R_\star)$
at the stellar radius $R_\star$. A pole of the normalized problem can also
produce a sign change. We therefore replace the central normalization
by $\Delta P(R_\star)=0$ and require an eigenvalue of the homogeneous
system at the candidate rate. For frozen weak reactions the dissipative quasistatic
rates are real. We do not count roots or treat dynamical zero modes
(SM, Sec.~\ref{sec:stratified}).

\section{Growth of the same star}
\leavevmode\label{app:controls}Consider the $2.0\,M_\odot$ star with $\Delta\varepsilon=2\Delta\varepsilon_{\rm S}$ in
Fig.~\ref{fig:tconv}(b) at $10^7$~K.
The fundamental is stable for $\mathcal R=0$, unstable for
$\mathcal R=1$ and neutral at $\mathcal R_0=0.579$.
This is a volume response. The ratio 0.554 in the stratified star
measures the converted column alone.
Formally solving $\mathcal R(-i\gamma)=\mathcal R_0$ with the half-space
response gives $\Delta P_{\mathrm{conv}}/\Delta P_{\mathrm{trans}}=0.56$
and $1/\gamma=2.28$~h (SM, Sec.~\ref{sec:damping}).
The stellar growth time is longer ($4.37$~h) because the released leptons
are confined to a finite region: the longest diffusion length in the mantle is 32~km, exceeding
the 10.7~km proper distance to the muon threshold (SM, Sec.~\ref{sec:stratified}).
In the mantle, heating slows diffusion as $T^2$ and speeds direct Urca as $T^4$.
Linearized nucleonic direct Urca thus raises the stratified rate by only
$3.8\times10^{-6}$ in relative terms at $10^7$~K but shortens the
growth time from $18.2$ to $7.36$~d at $10^8$~K. We assign no core
weak rate (SM, Sec.~\ref{sec:stratified}).

With our transport coefficients the growth time ($4.37$~h) exceeds
$\tconv$ ($92$~min). Setting $D_Q=D_f$ throughout the core reverses
this ordering: $\tconv$ rises to $5.41$~h but the growth time only to $4.89$~h,
since the mantle carries over $99\%$ of the original mode's dissipation (SM, Table~\ref{tab:transport}).

Keeping the original diffusivities, we next vary the interface kinetics.
Allowing only neutron exchange lengthens the local growth time to
$5.95$~h. The mantle retains its leptons and the core supplies electrons
to the newly formed quark matter. Closing both channels while retaining
diffusion in each phase, we find no positive real root in scans of this
star and three others (SM, Sec.~\ref{sec:modeltests}).

\section{Dependence on the stellar model}
\leavevmode\label{app:models}For Fig.~\ref{fig:tconv}(b) with $\Delta\varepsilon=5\Delta\varepsilon_{\rm S}$,
consider a binary with masses $1.400$ and $1.326\,M_\odot$ at the
GW170817 chirp mass of $1.186\,M_\odot$. Replacing two nucleonic stars
by two hybrid stars reduces $\widetilde\Lambda$ from 1066 to 136,
bringing it within the GW170817 low-spin 90\% highest posterior density
interval~\cite{GW170817Properties} (SM, Sec.~\ref{sec:pt}).
Yet the $1.4\,M_\odot$ hybrid star has a local growth time
$1/\gamma=89.1$~min at $10^7$~K (Fig.~\ref{fig:growth}).

For $M_{\rm on}=2.01\,M_\odot$ and stiff cores ($c_s^2=1$),
we find growing modes on both sides of the third family in GM1 and DD2 (SM, Figs.~\ref{fig:growthmulti} and \ref{fig:mrcs2}).
At fixed lepton numbers the two static neutral points lie just outside
the third family. We find no positive real root in the stars sampled
on the third family.

At the same transition pressure, the static neutral point $P_c^*$ precedes
rapid-junction neutrality for some mantle equations of state and follows it
for others (SM, Table~\ref{tab:othereos}).
Diffusion relaxes the bulk composition, while finite
lepton reservoirs limit net conversion. Either effect can dominate.
See SM, Secs.~\ref{sec:stratified} and \ref{sec:modeltests}.
\par
\endgroup

\onecolumngrid
\clearpage
\pdfbookmark[1]{Supplemental Material}{smpart}
\hypertarget{supplementstart}{}
\counterwithout*{equation}{section}
\setcounter{equation}{0}
\setcounter{figure}{0}
\setcounter{table}{0}
\setcounter{section}{0}
\setcounter{secnumdepth}{1}
\renewcommand{\theequation}{S\arabic{equation}}
\renewcommand{\thefigure}{S\arabic{figure}}
\renewcommand{\thetable}{S\arabic{table}}
\renewcommand{\thesection}{S\arabic{section}}
\renewcommand{\theHequation}{S\arabic{equation}}
\renewcommand{\theHtable}{S\arabic{table}}
\renewcommand{\theHfigure}{S\arabic{figure}}

\begin{center}
{\large\bfseries Supplemental Material}\\[4pt]
{\bfseries Is Hadron--Quark Conversion Slow Enough to Stabilize Hybrid Stars?}
\end{center}

\section{Equations of state and frozen-composition states}
\label{sec:eos}

Nucleonic matter is described by the relativistic mean-field model of Glendenning and
Moszkowski~\cite{GM1991} with incompressibility 300~MeV and effective mass $0.7\,m_N$
($g_\sigma/m_\sigma=3.434$~fm, $g_\omega/m_\omega=2.674$~fm, $g_\rho/m_\rho=2.100$~fm,
$b=0.00295$, $c=-0.00107$), with free electrons and muons.
We also use DD2 and TM1e (Sec.~\ref{sec:modeltests}). We assume a nucleonic mantle
even above the $\Sigma^-$ onset pressure of $23.6\MeVfm$ that we calculate
for GM1 using the hyperon couplings of Ref.~\cite{Iida1998}. We assume a persistent core, with two flavors
in Secs.~\ref{sec:eos}--\ref{sec:third} and three in Secs.~\ref{sec:uds}--\ref{sec:cflstar}.
Thermal corrections to the equation of state are of relative order $(T/E_F)^2$
for Fermi energy $E_F$. The latent heat per baryon is $O(T^2/E_F)$ and
dissipative heating is quadratic in amplitude. We prescribe the local temperature
for transport and reactions. To sample different stages of neutron-star cooling~\cite{Yakovlev2004},
we use 61 logarithmically spaced temperatures from $10^5$ to $10^9$~K in Fig.~\ref{fig:tconv}.
For the bands in Fig.~\ref{fig:tconv} we hold the stellar structure and bulk
adiabatic indices fixed and omit the $T$-dependent frequency shift due to $\mathcal R$.
In hot protoneutron stars, high entropy and neutrino trapping can lower
the fundamental radial frequency~\cite{Sun2025}.

\textbf{\textit{Reference models.}}---For the reference stars we use a two-flavor
version of the modified bag model~\cite{Alford2005} with massless quarks,
$P=a_4\sum_{f=u,d}\mu_f^4/(4\pi^2)-B+P_\ell$, with lepton pressure $P_\ell$.
For our two GM1 reference sets we take $B=55\MeVfm$ and determine $a_4$
by matching the Gibbs energies per baryon at $P_{\rm trans}=10$ or $80\MeVfm$.
The first-order relation gives $\alpha_s=\pi(1-a_4)/2$~\cite{Farhi1984}.
The low-pressure comparison in Sec.~\ref{sec:transport} uses
$a_4=0.867$ at $P_{\rm trans}=2\MeVfm$, where $n_H=0.12\,{\rm fm^{-3}}$
is the mantle density at the interface.

\begin{figure}[htbp]
\centering
\includegraphics[width=0.37\textwidth]{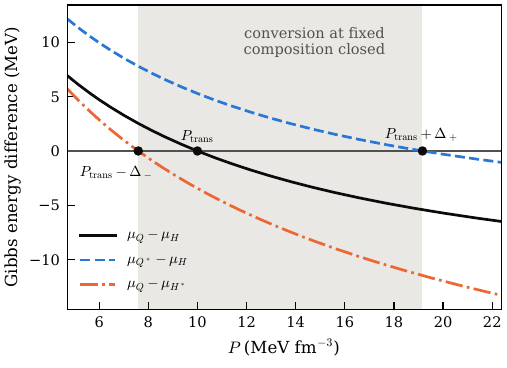}
\caption{Gibbs energy differences per baryon at an interface with $P_{\mathrm{trans}}=10\MeVfm$, at
the composition frozen at $P_{\mathrm{trans}}$. Solid: quark matter relative to hadronic matter, each
keeping the composition it has at $P_{\mathrm{trans}}$. Dashed and dash-dotted: $\Qs$ and $\Hs$ at fixed parent composition. In the shaded window, both conversions at fixed composition cost Gibbs energy.}
\label{fig:thresholds}
\end{figure}

\textbf{\textit{Conversion at fixed composition.}}---Deconfinement produces $\Qs$ with $Y_u=1+Y_H$ and $Y_d=2-Y_H$.
Hadronization produces $\Hs$ with proton fraction $Y_Q$. In each direction we take the parent's
flavor and lepton fractions at $P_{\rm trans}$ and hold them fixed in both phases as $P$ varies.
Including leptons in $\mu=(\varepsilon+P)/n$,
we find the thresholds from
\begin{equation}
\begin{aligned}
\mu_{\Qs}(P_{\mathrm{trans}}+\Delta_+)&=\mu_{H}(P_{\mathrm{trans}}+\Delta_+),\\
\mu_{\Hs}(P_{\mathrm{trans}}-\Delta_-)&=\mu_{Q}(P_{\mathrm{trans}}-\Delta_-).
\end{aligned}
\label{eq:thresholds}
\end{equation}
Both processes cost Gibbs energy for $P_{\rm trans}-\Delta_-<P<P_{\rm trans}+\Delta_+$ (Fig.~\ref{fig:thresholds}).
At $P_{\rm trans}=10\MeVfm$, $\Qs$ and $\Hs$ cost 5.3 and 3.4 MeV per baryon at coexistence.
At $80\MeVfm$ they cost 20 and 21 MeV. Expansion requires a smaller fractional pressure excursion
($\Delta_-/P_{\rm trans}=24\%$ and $81\%$) than compression ($\Delta_+/P_{\rm trans}=92\%$ and $147\%$).
With the eigenfunctions of Table~\ref{tab:main}, even the nearer threshold requires
$|\xi_{\rm trans}|=1.8\%$--$18\%$ by linear extrapolation, so small oscillations convert no matter at fixed composition.

\textbf{\textit{Nucleation versus interface motion.}}---For a locally neutral droplet of radius $R$, the thin-wall potential is~\cite{Iida1997a,Iida1997b,Iida1998,RenZhang2020}
\[
 U(R)=4\pi R^2\sigma_s-\frac{4\pi}{3}R^3\Delta\mathcal G ,
\]
where $\sigma_s$ is the surface tension and
$\Delta\mathcal G\equiv n_{\rm product}(\mu_{\rm parent}-\mu_{\rm product})$ is the bulk Gibbs energy gain
per unit volume of the new phase at fixed pressure. A barrier exists for $\sigma_s>0$ and $\Delta\mathcal G>0$.
Within the window of Eq.~(\ref{eq:thresholds}), $\Delta\mathcal G<0$ in both directions at fixed parent composition.
For $\sigma_s\ge0$, $U(R)$ then increases monotonically, leaving no critical droplet for nucleation or tunneling.

An existing interface can advance relative to the fluid without nucleating droplets.
At fixed $\sigma_s$, translating a planar interface costs no surface energy.
The bulk cost persists at fixed parent composition. In our two-flavor model with weak reactions frozen,
independent particle fluxes and diffusion relax this constraint while conserving flavor and lepton numbers. For a spherical core
of area $A$ and volume $V$, the flat-space curvature pressure is
\[
 P_\sigma\equiv\frac{\dd(\sigma_s A)}{\dd V}
 =\frac{2\sigma_s}{r_{\rm trans}}
 \simeq 10^{-16}\MeVfm
 \left(\frac{\sigma_s}{50\,\mathrm{MeV\,fm^{-2}}}\right)
 \left(\frac{1\,\mathrm{km}}{r_{\rm trans}}\right).
\]
This small curvature pressure does not preclude microscopic resistance to particle transfer.

\textbf{\textit{Constant-sound-speed cores.}}---To vary the energy-density jump independently
of the transition pressure~\cite{Alford2013}, we use the free massless kinetic energy density
$\mathcal K\equiv\tfrac34\pi^{2/3}(n_u^{4/3}+n_d^{4/3})$ in
\begin{equation}
\varepsilon_q=E_0+A_q\,\mathcal{K}\,(\mathcal{K}/\mathcal{K}_0)^{\beta-1},\qquad \beta\equiv\tfrac34(1+c_s^{2}),
\label{eq:css}
\end{equation}
with $\mathcal{K}_0=1000\MeVfm$ a reference scale. Since
$\partial\mathcal K/\partial n_i=k_{Fi}=(\pi^2n_i)^{1/3}$ for $i=u,d$,
$\mu_i=\beta(\varepsilon_q-E_0)k_{Fi}/\mathcal K$.
Using $\sum_i n_i k_{Fi}=4\mathcal K/3$ gives, at any composition,
\[
 P_q=\sum_i n_i\mu_i-\varepsilon_q
 =\tfrac43\beta(\varepsilon_q-E_0)-\varepsilon_q
 =c_s^2(\varepsilon_q-E_0)-E_0 .
\]
We add free leptons and fix $A_q,E_0$ by the Maxwell condition and the prescribed
jump in the total energy density. At $c_s^2=1/3$ this reduces to the bag form
with $E_0=B$ and $A_q=a_4^{-1/3}$. The equilibrium pressure alone cannot
determine the composition derivatives $\chi_Q$, $a_Q$ and $\chi_q$.
They depend on the ansatz in Eq.~(\ref{eq:css}).
Here $\chi_q$ is the quark contribution to $\chi_Q$, which also includes
the electron restoring force (Sec.~\ref{sec:transport}). For these models we use
$(k_{Fu}+k_{Fd})/2$ in the flavor diffusion coefficient instead of the mean quark
chemical potential used for the reference sets. Their ratio is $a_4^{1/3}$ at $c_s^2=1/3$.

\section{Stellar models and radial modes}
\label{sec:modes}

\textbf{\textit{Equations.}}---In this section Newton's constant is set to 1 as well.
With the metric
$\dd s^{2}=-e^{2\Phi}\dd t_\infty^{2}+e^{2\Psi}\dd r^{2}+r^{2}\dd\Omega^{2}$,
$e^{-2\Psi}=1-2m/r$, the background obeys
$P'=-(m+4\pi r^{3}P)(\varepsilon+P)/[r(r-2m)]$, $m'=4\pi\varepsilon r^{2}$,
$\Phi'=-P'/(\varepsilon+P)$. With $t_\infty$ the time at infinity, radial perturbations proportional to $e^{i\omega t_\infty}$ are
described by $\xi\equiv\Delta r/r$ and the Lagrangian pressure perturbation $\Delta P$
\cite{Chandrasekhar1964,Chandrasekhar1964ApJ,Gondek1997,Zhang2026},
\begin{align}
\xi'&=-\Bigl(\frac{3}{r}+\frac{P'}{P+\varepsilon}\Bigr)\xi-\frac{\Delta P}{r\Gamma P},\\
\Delta P'&=\Bigl[\omega^{2}e^{2\Psi-2\Phi}(P+\varepsilon)r-4P'+\frac{P'^{2}r}{P+\varepsilon}
-8\pi e^{2\Psi}(P+\varepsilon)Pr\Bigr]\xi
+\Bigl[\frac{P'}{P+\varepsilon}-4\pi(P+\varepsilon)re^{2\Psi}\Bigr]\Delta P,
\label{eq:radialdP}
\end{align}
with $\Gamma\equiv(\varepsilon+P)P^{-1}\partial P/\partial\varepsilon$,
$\Delta P=-3\Gamma P\xi$ at the center, $\Delta P=0$ at the surface
and Eq.~(\ref{eq:junction}) at the interface. For oscillations we take
the derivative at fixed local composition in the diffusing mantle,
along beta equilibrium in the core and in the thin outer mantle below
$P_{\rm out}$, the pressure at the outer edge of the diffusion region
(Sec.~\ref{sec:stratified}), and use the crustal polytropic index.
The choice of core index matters little. In the reference cores the equilibrium
and frozen derivatives differ by about $10^{-4}$.
Using the fixed-composition core index changes the eight slow-junction
frequencies in Fig.~\ref{fig:tconv} by less than $0.13\%$ and leaves the signs of
$\omega_0^2$ unchanged for both junctions. The terminal pressures defining
Fig.~\ref{fig:growth} rise by $0.97$ and $1.27\MeVfm$ ($0.04\%$ and $0.03\%$) for twice and
five times the Seidov jump, respectively.
We join each nucleonic table to the piecewise-polytropic SLy crust of Ref.~\cite{Read2009}
where their energy densities coincide, at $P=0.236\MeVfm$ for GM1
($n=0.063\,\mathrm{fm^{-3}}$), $0.175\MeVfm$ for DD2 and $0.185\MeVfm$ for TM1e.
The mantle index matters more. For the two GM1 reference sets with the equilibrium index throughout,
the central pressure at rapid-junction neutrality agrees with $P_c(M_{\max})$
to $0.03\%$, as the turning-point criterion requires when the whole star responds in equilibrium.
Freezing the mantle composition stiffens the mantle and moves rapid neutrality above $P_c(M_{\max})$
by $0.3\%$ and $3.7\%$, respectively. For growth we freeze the composition
in both bulk indices and include diffusion explicitly.

For the four reference stars in Table~\ref{tab:main} over $10^6$--$10^8$~K,
$\tconv$ spans $53$~s to $1.6\times10^8$~s (about five years) and
$\omega_{\rm loc}\tconv\simeq2\times10^5$--$4\times10^{12}$.
Only $5\times10^{-7}$--$2\times10^{-3}$ of the driven column converts
[Eq.~(\ref{eq:R})].

\begin{table}[htbp]
\caption{Reference GM1 stars with bag constant $B=55\MeVfm$.
Pressures are in $\mathrm{MeV\,fm^{-3}}$ and densities in $\mathrm{fm^{-3}}$.
$R_\star$ and $r_{\mathrm{trans}}$ are the stellar and interface radii.
The gradient $n_H\mu g$ is per unit proper length at the interface.
$f\equiv\omega/(2\pi)$ is the fundamental frequency at infinity and $\omega_{\rm loc}$ is the local
slow-junction angular frequency. We give the damping time $t_d\equiv1/\mathrm{Im}\,\omega$
and quality factor $\mathcal Q\equiv\omega_{\rm slow}t_d/2$ at $10^7$~K.
The frequency and displacement are for the slow junction unless marked rapid.}
\label{tab:main}
\begin{ruledtabular}
\begin{tabular}{lcccc}
 & \multicolumn{2}{c}{$P_{\mathrm{trans}}=10$} & \multicolumn{2}{c}{$P_{\mathrm{trans}}=80$} \\
\hline
$a_4$ & \multicolumn{2}{c}{0.815} & \multicolumn{2}{c}{0.789} \\
$n_H$, $n_Q$ & \multicolumn{2}{c}{0.208, 0.257} & \multicolumn{2}{c}{0.427, 0.440} \\
$Y_H$, $Y_Q$ & \multicolumn{2}{c}{0.092, 0.0069} & \multicolumn{2}{c}{0.194, 0.0071} \\
$Y_\mu^H$ & \multicolumn{2}{c}{0.024} & \multicolumn{2}{c}{0.079} \\
\hline
$M$ ($M_\odot$) & 1.40 & 2.070 (max.) & 2.00 & 2.102 (max.) \\
$R_\star$, $r_{\mathrm{trans}}$ (km) & 13.40, 9.20 & 12.25, 10.43 & 13.36, 5.29 & 12.56, 7.02 \\
$f$ slow, rapid (Hz) & 3569, 2965 & 339, 110 & 2060, 1854 & 689, 389 \\
$n_H\mu g$ ($\mathrm{MeV\,fm^{-3}\,km^{-1}}$) & 4.00 & 7.93 & 12.5 & 21.6 \\
$\omega_{\rm loc}/(2\pi)$ (Hz) & 4687 & 523 & 3646 & 1280 \\
$|\Delta P_{\mathrm{trans}}|/(P_{\mathrm{trans}}\,|\xi_{\mathrm{trans}}|)$ & 13.4 & 4.6 & 5.7 & 4.5 \\
$L_H$, $L_Q$ (km) & 1.16, 5.99 & 0.58, 3.02 & 15.6, 151 & 9.07, 87.8 \\
$\tconv$ at $10^{6}$~K (s) & $2.07\times10^{2}$ & 52.6 & $2.36\times10^{4}$ & $7.94\times10^{3}$ \\
$\tconv$ at $10^{7}$~K (s) & $1.44\times10^{4}$ & $3.66\times10^{3}$ & $1.99\times10^{6}$ & $6.71\times10^{5}$ \\
$\tconv$ at $10^{8}$~K (s) & $9.31\times10^{5}$ & $2.37\times10^{5}$ & $1.59\times10^{8}$ & $5.36\times10^{7}$ \\
$|\Delta P_{\mathrm{conv}}/\Delta P_{\mathrm{trans}}|$ at $10^7$~K & $4.9\times10^{-5}$ & $2.9\times10^{-4}$ & $4.7\times10^{-6}$ & $1.4\times10^{-5}$ \\
$F_V$ at $10^7$~K & 1.16 & 1.16 & 2.2 & 2.2 \\
$t_d$ (s) & 6.9 & 4.7 & $1.1\times10^2$ & 31 \\
$\mathcal Q$ & $7.7\times10^4$ & $5.0\times10^3$ & $6.9\times10^5$ & $6.8\times10^4$ \\
\end{tabular}
\end{ruledtabular}
\end{table}

\newpage
\section{Linear response of the interface with two conserved charges}
\label{sec:linear}

\begingroup
\setlength{\abovedisplayskip}{6pt plus 2pt minus 2pt}
\setlength{\belowdisplayskip}{6pt plus 2pt minus 2pt}
\textbf{\textit{Composition at a moving boundary.}}---With one lepton species the Gibbs energy
is $G=N_B\mu(P,Y)$, where $N_B$ is baryon number and $N_L=YN_B$ is lepton number.
Using Eq.~(\ref{eq:defs}) and $V=N_Bv$ gives
\[
 \dd G=\mu\,\dd N_B+N_B(v\,\dd P+\mu_L\,\dd Y)
 =V\,\dd P+(\mu-Y\mu_L)\,\dd N_B+\mu_L\,\dd N_L .
\]
The potential conjugate to $N_B$ at fixed $P,N_L$ is $\mu_B=\mu-Y\mu_L$.
Thus $\mu_B=\mu_n$ in $H$ and $\mu_B=\mu_u+2\mu_d$ in $Q$.
Neutron and proton--electron transfers equilibrate $\mu_B$ and $\mu_B+\mu_L$,
respectively. Subtracting the two equilibrium conditions gives $[\mu_L]=0$,
although the common value can differ from zero. The electrostatic potential step
drops out of both neutral combinations.

Measure the Lagrangian baryon column $s$ outward from the unperturbed interface,
positive in $H$. With $\dd\ell=e^\Psi\dd r$ and $\dd s=n_j\dd\ell$,
the hydrostatic equation of Sec.~\ref{sec:modes} gives
$\dd P_0/\dd\ell=-(\varepsilon_j+P)g=-n_j\mu g$ [Eq.~(\ref{eq:gj})].
Thus $\dd P_0/\dd s=-\mu g$ is continuous even though $n_j$ jumps.
Within the thin layers $z=|s|/n_j$ is proper distance into phase $j$ and
$P_0(s)=P_{\rm trans}-\mu g s$.

The interface moves to $s=N_{\rm conv}=\Delta P_{\rm conv}/(\mu g)$.
Since it stores no baryons, $N_{\rm conv}$ is the same on both sides.
On side $j$ the pressure there differs from $P_{\rm trans}$ by
$p_j=\Delta P_j-\mu gN_{\rm conv}$.
Neglecting surface inertia and curvature stresses, mechanical balance requires
$p_H=p_Q$. The common background shift then gives
$\Delta P_H=\Delta P_Q=\Delta P_{\rm trans}$. Hence
\[
 P(s,t)=P_0(s)+\Delta P_{\rm trans}(t),\qquad
 p(t)\equiv P(N_{\rm conv}(t),t)-P_{\rm trans}
 =\Delta P_{\rm trans}(t)-\Delta P_{\rm conv}(t).
\]
At the instant shown in Fig.~\ref{fig:interfacepressure}, only the layer
$0<s<N_{\rm conv}$ has converted from $H$ to $Q$. Between the interface
and the transition isobar, a baryon column $N_{\rm rap}-N_{\rm conv}=p/(\mu g)$
remains hadronic despite $P>P_{\rm trans}$. In the rapid limit the
interface follows the isobar and $p=0$.

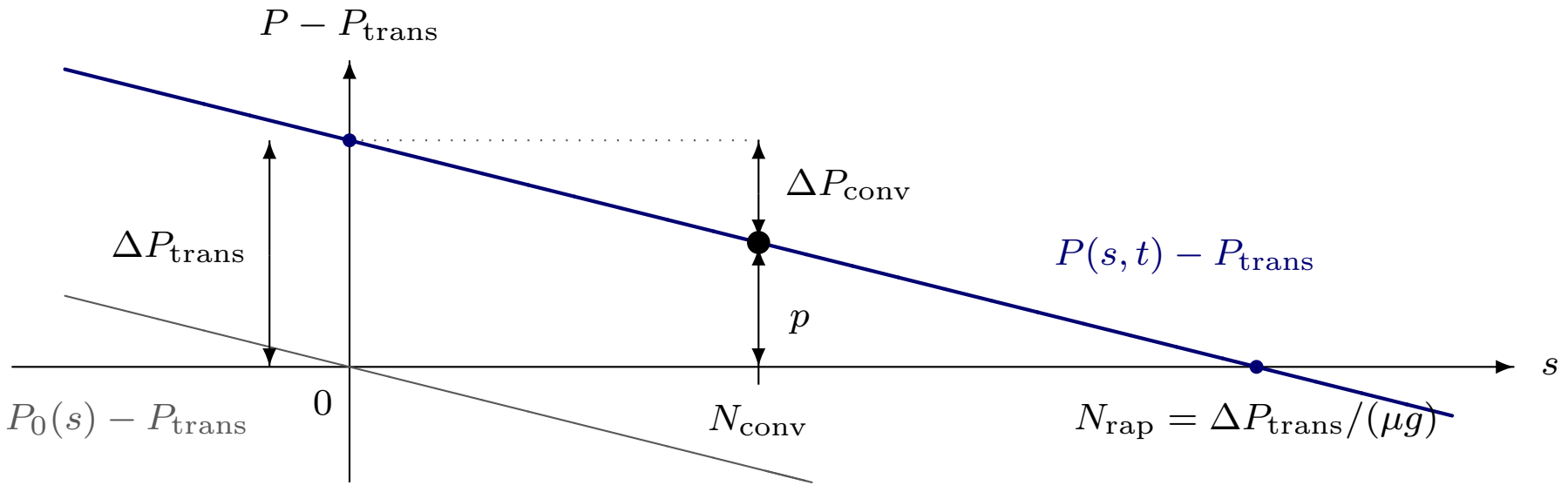
\begin{figure}[!htbp]
\centering
\makebox[\linewidth][c]{%
\setlength{\unitlength}{0.96pt}\footnotesize%
\begin{picture}(360,117)(0,3)%
\thinlines%
\put(6,35){\vector(1,0){338}}%
\put(82,9){\vector(0,1){95}}%
\put(350,35){\makebox(0,0)[l]{$s$}}%
\put(82,112){\makebox(0,0){$P-P_{\rm trans}$}}%
\put(76,27){\makebox(0,0){$0$}}%
{\color{black!65}%
\put(18,51){\line(4,-1){168}}%
\put(32,23){\makebox(0,0){$P_0(s)-P_{\rm trans}$}}%
\qbezier[32](82,86)(128,86)(174,86)}%
{\color{blue!45!black}\thicklines%
\put(18,102){\line(4,-1){312}}%
\put(270,60){\makebox(0,0){$P(s,t)-P_{\rm trans}$}}%
\put(82,86){\circle*{3}}%
\put(286,35){\circle*{3}}}%
\put(64,60){\vector(0,1){26}}%
\put(64,60){\vector(0,-1){25}}%
\put(59,62){\makebox(0,0)[r]{$\Delta P_{\rm trans}$}}%
\put(174,74){\vector(0,1){12}}%
\put(174,74){\vector(0,-1){10}}%
\put(180,76){\makebox(0,0)[l]{$\Delta P_{\rm conv}$}}%
\put(174,48){\vector(0,1){14}}%
\put(174,48){\vector(0,-1){13}}%
\put(181,45){\makebox(0,0)[l]{$p$}}%
\put(174,63){\circle*{5}}%
\put(174,31){\line(0,1){4}}%
\put(174,23){\makebox(0,0){$N_{\rm conv}$}}%
\put(286,23){\makebox(0,0){$N_{\rm rap}=\Delta P_{\rm trans}/(\mu g)$}}%
\end{picture}}
\caption{Interface motion during compression. The gray and blue lines show
the initial and perturbed pressure profiles versus the outward baryon column $s$.
For the same $\Delta P_{\rm trans}$, the blue dots mark where the interface
would lie in the slow limit ($s=0$) and in the rapid limit (the transition
isobar at $s=N_{\rm rap}$). The pressure drop $\Delta P_{\rm conv}$ across
the converted layer leaves an overpressure $p=\Delta P_{\rm trans}-\Delta P_{\rm conv}$
at the actual interface (black dot, $s=N_{\rm conv}$).}
\label{fig:interfacepressure}
\end{figure}

Along coexistence, $\dd\mu_B=v\,\dd P-Y\,\dd\mu_L$ gives
\[
 0=\dd(\mu_B^H-\mu_B^Q)=\Delta v\,\dd P-\Delta Y\,\dd\mu_L .
\]
Linearizing about $\mu_L=0$ gives the interface value $\mu_L(0)=a_{\rm co}p$,
where $a_{\rm co}=\Delta v/\Delta Y$. Measured from $Y_j$ at $P_{\rm trans}$,
the adjacent composition changes by $(a_{\rm co}-a_j)p/\chi_j$.
The Lagrangian change $y$ is measured from the element's own initial composition.
At $s=N_{\rm conv}$ the background pressure was $P_{\rm trans}-\Delta P_{\rm conv}$.
Along the beta-equilibrium profile $\dd\mu_L=0$ gives $\dd Y_{\rm eq}/\dd P=-a_j/\chi_j$.
Extrapolating that profile in phase $j$ to the moving boundary gives
$Y_{\rm eq}(P_{\rm trans}-\Delta P_{\rm conv})-Y_j
=a_j\Delta P_{\rm conv}/\chi_j$ to first order. Subtracting this offset gives
\[
 \theta_j(0)=\chi_j y(0)
 =(a_{\rm co}-a_j)p-a_j\Delta P_{\rm conv}
 =(a_{\rm co}-a_j)\Delta P_{\rm trans}-a_{\rm co}\Delta P_{\rm conv},
\]
as in Eq.~(\ref{eq:ya}), with $\theta_j\equiv\mu_L-a_j\Delta P_{\rm trans}$.
Using $(a_{\rm co}-a_j)p$ alone would miss the first-order shift of the
background composition and give the wrong coefficient of $\Delta P_{\rm conv}$.
Evaluating the perturbations at $s=0$ instead of $N_{\rm conv}$
changes them only at second order.

\textbf{\textit{Flux and stored column.}}---In the baryon frame the flux $J=-\mathcal L_j\partial_z\mu_L$
with mobility $\mathcal L_j$ vanishes in the stratified background because
$\mu_L=0$ throughout, even where $Y_{\rm eq}$ varies. Since $n_j\partial_t y=-\partial_z J$
and $\Delta P_{\rm trans}$ is uniform across the layers,
$\partial_t\theta_j=D_j\partial_z^2\theta_j$ with $D_j=\mathcal L_j\chi_j/n_j$.
The decaying solution for $e^{i\omega_{\rm loc} t}$ gives the flux and stored column
\begin{equation}
J_j=\sqrt{i\omega_{\rm loc}}\,e_j\theta_j(0),\qquad
e_j\equiv n_j\sqrt{D_j}/\chi_j,\qquad q_j\equiv\int_0^\infty n_j y\,\dd z=J_j/(i\omega_{\rm loc}).
\label{eq:flux}
\end{equation}
\textbf{\textit{From lepton conservation to the conversion time.}}---Each baryon converted from $H$ to $Q$ releases $\Delta Y$ units of lepton number.
Take $J_j$ positive into phase $j$. With no lepton storage at the interface,
the fluxes and stored columns obey
\[
 i\omega_{\rm loc}\Delta Y\,N_{\rm conv}=J_H+J_Q,\qquad
 \Delta Y\,N_{\rm conv}=q_H+q_Q .
\]
Inserting Eqs.~(\ref{eq:ya}) and (\ref{eq:flux}) into the flux balance gives the Stefan
condition~(\ref{eq:stefan}). For $\Delta Y\ne0$, dividing both sides by
$i\omega_{\rm loc}\Delta Y/(\mu g)$ yields
\[
 \Delta P_{\rm conv}=\sum_j\frac{\mu g e_j}{\Delta Y\sqrt{i\omega_{\rm loc}}}
 \left[(a_{\rm co}-a_j)\Delta P_{\rm trans}-a_{\rm co}\Delta P_{\rm conv}\right].
\]
The first term in brackets drives diffusion. The second describes the pressure
feedback as the interface moves through the fluid.

Substituting $e_j=n_j\sqrt{D_j}/\chi_j$ gives the coefficient of $\Delta P_{\rm trans}$ in phase $j$,
\[
 Z_j\equiv\frac{\mu g e_j(a_{\rm co}-a_j)}{\Delta Y\sqrt{i\omega_{\rm loc}}}
 =\underbrace{\frac{n_j\mu g(a_{\rm co}-a_j)}{\Delta Y\chi_j}}_{1/L_j}
 \sqrt{\frac{D_j}{i\omega_{\rm loc}}}.
\]
For the positive $L_j$ used here, the linearized composition change
$(a_{\rm co}-a_j)p/\chi_j$ equals $\Delta Y$ at $p=n_j\mu g L_j$.
Thus $L_j$ is the proper distance corresponding to this pressure offset in
the unperturbed phase. This extrapolation uses only the local slope at coexistence.

With $f_j\equiv1-a_j/a_{\rm co}$, the coefficient of $-\Delta P_{\rm conv}$ is
$Z_j/f_j=\mu g e_j a_{\rm co}/(\Delta Y\sqrt{i\omega_{\rm loc}})$.
The expression on the right remains finite even if $f_j$ vanishes.
Moving the feedback term to the left gives
\begin{equation}
 \frac{\Delta P_{\rm conv}}{\Delta P_{\rm trans}}
 =\frac{\sum_jZ_j}{1+\sum_j Z_j/f_j}.
 \label{eq:psifull}
\end{equation}
Both phases respond to the same pressure drive. Their fluxes add, and their
common frequency dependence factors out of the numerator,
\[
 Z\equiv\sum_j Z_j
 =\frac{1}{\sqrt{i\omega_{\rm loc}}}
 \left(\frac{\sqrt{D_H}}{L_H}+\frac{\sqrt{D_Q}}{L_Q}\right)
 \equiv\frac{1}{\sqrt{i\omega_{\rm loc}\tconv}} .
\]
Equating coefficients gives Eq.~(\ref{eq:tconv}),
\[
 \tconv=\left(\frac{\sqrt{D_H}}{L_H}+\frac{\sqrt{D_Q}}{L_Q}\right)^{-2}.
\]
Normalizing each contribution to the drive then gives the real weights
\[
 \phi_j\equiv\frac{Z_j}{Z}
 =\frac{\sqrt{D_j}/L_j}{\sum_k\sqrt{D_k}/L_k}
 =\frac{\sqrt{D_j\tconv}}{L_j},\qquad
 \sum_j\phi_j=1 .
\]
Thus $\sum_j Z_j/f_j=F_P Z$ with $F_P\equiv\sum_j\phi_j/f_j$, and
Eq.~(\ref{eq:psifull}) gives the first line of Eq.~(\ref{eq:Rexact}).

\textbf{\textit{From lepton storage to the volume factor.}}---Each converted baryon changes
the volume by $-\Delta v$. At fixed pressure the additional volume per baryon
in layer $j$ is $a_j y$. Its integral per unit area is $a_j\int_0^\infty n_jy\,\dd z=a_jq_j$.
Using $\sum_jq_j=\Delta Y\,N_{\rm conv}$ and $\Delta v=a_{\rm co}\Delta Y$ gives
\[
 \delta V=-\Delta v\,N_{\rm conv}+\sum_j a_jq_j
 =-\sum_j(a_{\rm co}-a_j)q_j .
\]
Substitute $q_j=e_j\theta_j(0)/\sqrt{i\omega_{\rm loc}}$ and divide by
$\delta V_{\rm rap}=-\Delta v\,\Delta P_{\rm trans}/(\mu g)$. Equation~(\ref{eq:ya}) gives
\begin{align*}
 \mathcal R
 &=\frac{\mu g}{\Delta v\sqrt{i\omega_{\rm loc}}}\sum_j e_j(a_{\rm co}-a_j)
 \left[(a_{\rm co}-a_j)-a_{\rm co}\frac{\Delta P_{\rm conv}}{\Delta P_{\rm trans}}\right]\\
 &=\sum_j Z_j\left(f_j-\frac{\Delta P_{\rm conv}}{\Delta P_{\rm trans}}\right),
\end{align*}
where the second line again uses $\Delta v=a_{\rm co}\Delta Y$.
Eliminating the converted column with Eq.~(\ref{eq:psifull}) yields
\begin{equation}
 \mathcal R=\sum_jZ_jf_j-\frac{(\sum_jZ_j)^2}{1+\sum_jZ_j/f_j}.
 \label{eq:Rfull}
\end{equation}
The first sum is $ZF_V$, with the volume factor of Eq.~(\ref{eq:F}) given by
\[
 F_V\equiv\frac{\sum_j Z_j f_j}{Z}
 =\sum_j\phi_j\left(1-\frac{a_j}{a_{\rm co}}\right).
\]
Hence $\mathcal R=Z[F_V-Z/(1+F_P Z)]$, the second line of Eq.~(\ref{eq:Rexact}).
No frequency limit has been taken. If contributions of opposite sign nearly cancel,
use the unnormalized sums in Eqs.~(\ref{eq:psifull}) and (\ref{eq:Rfull}).
The sums $\sum_j Z_j f_j$ and $\sum_j Z_j/f_j$ remain regular even at $Z=0$.
Small $|Z|$ alone then does not justify a first-order expansion.

\textbf{\textit{Junction conditions.}}---To collect the two conditions in Eq.~(\ref{eq:junction}),
take $[X]\equiv X_H-X_Q$. The pressure balance derived above gives
\begin{subequations}
\begin{equation}
 0=[p]=[\Delta P]-[\mu g]N_{\rm conv}=[\Delta P].
 \label{eq:jumpP}
\end{equation}

Enclose both diffusion layers between material surfaces in $H$ (outer) and $Q$ (inner).
The proper volume per unit area of this thin shell equals its proper thickness.
Extrapolating both bulk displacements to $r_{\rm trans}$ subtracts ordinary compression.
The remaining thickness change is the outer minus the inner displacement, both
measured outward. With proper radial distance $\dd\ell=e^\Psi\dd r$ and
$\Delta r_j=r_{\rm trans}\xi_j$, we obtain
\[
 \delta V=e^{\Psi_{\rm trans}}(\Delta r_H-\Delta r_Q)
         =e^{\Psi_{\rm trans}}r_{\rm trans}[\xi].
\]
Since $P'_j=-e^{\Psi_{\rm trans}}n_j\mu g$ by Eq.~(\ref{eq:gj}) and $v_j=1/n_j$,
$[1/P']=-e^{-\Psi_{\rm trans}}\Delta v/(\mu g)$.
Substituting $\delta V=-\mathcal R\,\Delta v\,\Delta P_{\rm trans}/(\mu g)$
from Eq.~(\ref{eq:Rexact}) and using $\Delta P_H=\Delta P_Q=\Delta P_{\rm trans}$
from Eq.~(\ref{eq:jumpP}) gives
\begin{equation}
 r_{\rm trans}[\xi]=e^{-\Psi_{\rm trans}}\delta V
 =\mathcal R\,\Delta P_{\rm trans}[1/P']
 \quad\Longrightarrow\quad
 \left[\xi-\mathcal R\,\frac{\Delta P}{rP'}\right]=0 .
 \label{eq:jumpxi}
\end{equation}
For compression with $\Delta v>0$, the rapid limit gives $[\xi]<0$ as
the shell contracts, while the slow limit gives $[\xi]=0$.

\textbf{\textit{Dissipation.}}---For real $\omega_{\rm loc}>0$, use
$i\omega_{\rm loc}q_j=J_j$ in Eq.~(\ref{eq:dVmain}) and conjugate
Eq.~(\ref{eq:ya}) to obtain
\[
 -i\omega_{\rm loc}\delta V\,\Delta P_{\rm trans}^*
 =\sum_j J_j\theta_j(0)^*+a_{\rm co}\Delta P_{\rm conv}^*\sum_j J_j .
\]
The last term is $i\omega_{\rm loc}\Delta v\,|\Delta P_{\rm conv}|^2/(\mu g)$
by lepton conservation, so it does no cycle-averaged work.
Multiplying $\mathcal L_j\partial_z^2\theta_j=i\omega_{\rm loc}n_j\theta_j/\chi_j$
by $\theta_j^*$ and integrating by parts gives
$\mathrm{Re}[J_j\theta_j(0)^*]=\int_0^\infty\mathcal L_j|\partial_z\theta_j|^2\,\dd z$.
Since $\partial_z\theta_j=\partial_z\mu_L$, Eq.~(\ref{eq:flux}) then gives
\begin{equation}
-\tfrac12\mathrm{Re}(i\omega_{\rm loc}\,\delta V\,\Delta P_{\rm trans}^*)
=\tfrac12\sum_j\int_0^\infty\mathcal L_j|\partial_z\mu_L|^2\,\dd z
=\sqrt{\omega_{\rm loc}/8}\sum_j e_j|\theta_j(0)|^2 .
\label{eq:jumpwork}
\end{equation}
\end{subequations}
This holds at any frequency within the model. For equilibrated transfers all
the absorbed power is dissipated by diffusion.

\textbf{\textit{High-frequency limit.}}---For positive $L_j$, the weights $\phi_j$ describe the relative contributions to the drive at any frequency.
To see when they also give the shares of the released lepton number, use
Eq.~(\ref{eq:flux}) and the first line of Eq.~(\ref{eq:Rexact}) to write
\[
 \frac{q_j}{\sum_k q_k}
 =Z_j\left(\frac{\Delta P_{\rm trans}}{\Delta P_{\rm conv}}-\frac{1}{f_j}\right)
 =\phi_j\left[1+Z\left(F_P-\frac{1}{f_j}\right)\right].
\]
For $|Z|\ll\min(1,F_V,1/F_P)$, Eq.~(\ref{eq:Rexact}) gives
$\Delta P_{\rm conv}/\Delta P_{\rm trans}=Z+O(Z^2)$ and
$\mathcal R=ZF_V+O(Z^2)$. In this limit each share approaches $\phi_j$ and the volume change per
converted baryon approaches $-\Delta v+\Delta Y\sum_j\phi_j a_j=-F_V\Delta v$.
Using $\delta V=\mathcal R\,\delta V_{\rm rap}$ in Eq.~(\ref{eq:R}) and inserting
the definitions of $\phi_j$ and $L_j$ gives
\begin{equation}
\frac{\delta V}{\Delta P_{\rm trans}}
\simeq-\frac{\Delta v}{\mu g}\frac{F_V}{\sqrt{i\omega_{\rm loc}\tconv}}
=-\frac{\Delta v}{\mu g\sqrt{i\omega_{\rm loc}}}\sum_j\frac{\sqrt{D_j}}{L_j}f_j
=-\frac{1}{\sqrt{i\omega_{\rm loc}}}\sum_j e_j(a_{\rm co}-a_j)^2 .
\label{eq:response}
\end{equation}
The square in Eq.~(\ref{eq:response}) arises because $a_{\rm co}-a_j$ both drives diffusion
[Eq.~(\ref{eq:ya})] and gives the volume released per unit of lepton number moved
[Eq.~(\ref{eq:dVmain})].

\textbf{\textit{Time scales.}}---For an initially unperturbed interface, replace $i\omega_{\rm loc}$
by the Laplace variable $\zeta$ in Eq.~(\ref{eq:psifull}). The transfer function
is $1/(F_P+\sqrt{\zeta\tconv})$. A small positive pressure step $P_{\rm step}$ at
$t=0$ drives a baryon column $N_{\rm rap}\equiv P_{\rm step}/(\mu g)$ across
$P_{\rm trans}$. In the rapid limit this entire column converts [Eq.~(\ref{eq:limits})].
Multiplying the transfer function by $P_{\rm step}/\zeta$ and inverting gives
\begin{subequations}
\begin{equation}
\frac{N_{\rm conv}(t)}{N_{\rm rap}}
=\frac{\Delta P_{\rm conv}(t)}{P_{\rm step}}
=\frac{1-e^{u^2}\operatorname{erfc}(u)}{F_P},\qquad
u\equiv F_P\sqrt{t/\tconv}.
\label{eq:convstepfull}
\end{equation}
Here $\operatorname{erfc}$ denotes the complementary error function.
Initially diffusion carries the released leptons a distance of order $\sqrt{D_jt}$
into each phase. To find the time $t_*$ to convert a small fraction $f_*$ of the
reference column, set $N_{\rm conv}(t_*)=f_*N_{\rm rap}$.
Using $e^{u^2}\operatorname{erfc}(u)=1-2u/\sqrt{\pi}+u^2+O(u^3)$
in Eq.~(\ref{eq:convstepfull}) gives, to leading order,
\begin{equation}
\frac{N_{\rm conv}(t)}{N_{\rm rap}}\simeq 2\sqrt{\frac{t}{\pi\tconv}}
\quad (u\ll1),\qquad
t_*\simeq\frac{\pi}{4}f_*^2\tconv
\quad (F_P f_*\ll1).
\label{eq:convstepshort}
\end{equation}
\end{subequations}
The early flux gives the same result. Before appreciable
pressure feedback, $\theta_j(0)\simeq(a_{\rm co}-a_j)P_{\rm step}$.
Diffusion into an initially unperturbed half space at this fixed boundary value gives
\[
 J_j(t)\simeq\frac{e_j(a_{\rm co}-a_j)P_{\rm step}}{\sqrt{\pi t}},\qquad
 \Delta Y N_{\rm conv}(t)=\int_0^t[J_H(t')+J_Q(t')]\,\dd t' .
\]
Using $\sum_j e_j(a_{\rm co}-a_j)=\Delta Y/(\mu g\sqrt{\tconv})$
in the integral recovers the $\sqrt{t}$ law.
At fixed $f_*$, the time $t_*$ is proportional to $\tconv$. At fixed $\tconv$,
doubling the target fraction quadruples $t_*$ in this regime [Eq.~(\ref{eq:convstepshort})].
For a sinusoidal drive, the same timescale sets the high-frequency amplitude ratio
$|\Delta P_{\rm conv}/\Delta P_{\rm trans}|\simeq(\omega_{\rm loc}\tconv)^{-1/2}$
[Eq.~(\ref{eq:R})]. This ratio measures the oscillating column relative to its
rapid-limit amplitude.

The first correction to the initial growth law is $-F_Pt/\tconv$.
Pressure feedback becomes important at $u\sim1$, on the scale $\tconv/F_P^2$.
For example, with the effective coefficients of Eq.~(\ref{eq:muons}) at $10^7$~K,
$F_P=0.877$ and $0.521$ in order of increasing transition pressure
for the two reference sets. At $t=\tconv$, Eq.~(\ref{eq:convstepfull}) gives
$N_{\rm conv}/N_{\rm rap}=0.612$ and $0.758$, respectively.
These ratios refer to the column driven across $P_{\rm trans}$ by the step.
The frozen bulk remains out of beta equilibrium, and the formal late-time ratio
for $F_P>0$ is $1/F_P$, greater than unity in both examples.
Reaching $N_{\rm rap}$ therefore need not mean that conversion is complete.
Neither timescale measures the time to equilibration of the star.
The half-space solution applies only while weak reactions remain frozen
and $\sqrt{D_jt}$ is small compared with the available reservoirs.

For growth as $e^{\gamma t}$, set $i\omega_{\rm loc}=\gamma>0$ in
Eq.~(\ref{eq:Rfull}) and write
$\mathcal R=Z/[F_P(1+F_P Z)]+Z(F_V-1/F_P)$.
Using $Z_j=\mu g e_j(a_{\rm co}-a_j)/(\Delta Y\sqrt{\gamma})$, the second term becomes
\[
 Z(F_V-1/F_P)=\frac{\mu g}{\Delta v\sqrt{\gamma}}\left[
 \sum_j e_j(a_{\rm co}-a_j)^2-
 \frac{\bigl[\sum_j e_j(a_{\rm co}-a_j)\bigr]^2}{\sum_j e_j}\right].
\]
The common slope $a_{\rm co}$ cancels in this difference. Expanding
the sums for the two phases gives
\begin{equation}
\mathcal R=\frac{Z}{F_P(1+F_P Z)}
+\frac{\mu g}{\Delta v\sqrt{\gamma}}\,
\frac{e_He_Q}{e_H+e_Q}(a_H-a_Q)^2 .
\label{eq:reslow}
\end{equation}
As $\gamma\to0^+$ the first term tends to $1/F_P^2$. For $a_H\ne a_Q$,
unequal bulk lepton potentials drive exchange even without net conversion.
The second term then grows as $\gamma^{-1/2}$ because the half spaces
can store leptons over arbitrarily large distances. Once a diffusion length
spans a phase the stellar calculation of Sec.~\ref{sec:stratified} is required.

\textbf{\textit{Thresholds and linearity.}}---For one lepton species and small $\Delta Y$ at fixed $\Delta v>0$,
expand the Gibbs energy difference in Eq.~(\ref{eq:thresholds}) about coexistence.
The term linear in $\Delta Y$ vanishes in beta equilibrium. Keeping the
quadratic cost and the first-order change in pressure slope gives
\[
 0=\mu_{\Qs}(P_{\rm trans}+\Delta_+)-\mu_H(P_{\rm trans}+\Delta_+)
 \simeq \tfrac12\chi_Q(\Delta Y)^2-(\Delta v-a_Q\Delta Y)\Delta_+ .
\]
\endgroup
Neglecting pressure curvature and using $\Delta v=a_{\rm co}\Delta Y$ gives
$\Delta_+\simeq\chi_Q\Delta Y/[2(a_{\rm co}-a_Q)]$ and similarly
$\Delta_-\simeq\chi_H\Delta Y/[2(a_{\rm co}-a_H)]$. Thus
$n_H\mu gL_H\sim2\Delta_-$ and $n_Q\mu gL_Q\sim2\Delta_+$ only in this
small-mismatch limit. In particular, $\Delta Y$ can greatly exceed $Y_Q$.
We use the local derivatives in Eq.~(\ref{eq:tconv}) throughout.
Linearization requires $|(a_{\rm co}-a_Q)p|\ll Y_Q\chi_Q$ and
$|\Delta P_{\rm conv}|/(n_j\mu g)\ll\sqrt{D_j/\omega_{\rm loc}}$.
For small conversion the first pressure scale is $0.24$ and $0.93$ times
$P_{\rm trans}$ for the two bag-model reference sets, respectively,
using the fast-interdiffusion correction in Eq.~(\ref{eq:muons}).
In the models of Fig.~\ref{fig:tconv}(b) muon entry sets the limit, at far smaller amplitudes (Sec.~\ref{sec:pt}).

\section{Muons and independent exchange rates}
\label{sec:muons}

\textbf{\textit{Two mantle currents.}}---With weak reactions frozen the mantle conserves
electrons and muons separately, with proton fraction $Y_e+Y_\mu$.
For $i,k=e,\mu$ let $\lambda_i\equiv\mu_p+\mu_i-\mu_n=\partial\mu/\partial Y_i$,
$a_i\equiv\partial v/\partial Y_i=\partial\lambda_i/\partial P$ and
$\chi_{ik}\equiv\partial\lambda_i/\partial Y_k$. Composition derivatives are at fixed
pressure and other fractions, pressure derivatives at fixed composition.
With electrons alone, $\lambda_e$ is the $\mu_L$ of Sec.~\ref{sec:linear}.
Set $\bm\lambda\equiv(\lambda_e,\lambda_\mu)^T$ and $\bm a_H\equiv(a_e,a_\mu)^T$.
Let $\bm y\equiv(y_e,y_\mu)^T$ denote the Lagrangian changes in the two lepton fractions.
For $P_{\rm trans}=10$ ($80$)$\MeVfm$ in the GM1 reference sets,
$a_e=-3.04$ ($-0.596$) and $a_\mu=-3.82$ ($-0.667$)~$\mathrm{fm^3}$,
$\chi_{ee}=1060$ ($1373$), $\chi_{e\mu}=325$ ($721$) and
$\chi_{\mu\mu}=1330$ ($1452$)~MeV. The difference between $a_\mu$ and $a_e$,
$26\%$ ($12\%$), sets the muon correction $\kappa_\mu$ in Eq.~(\ref{eq:muons}).

For species densities $n_i$ and drift velocities $u_i$,
$J_e\equiv n_eu_e$, $J_\mu\equiv n_\mu u_\mu$ and $n_pu_p=-n_nu_n=J_e+J_\mu$
in the baryon frame at zero electric current. The friction coefficients
$\mathcal J_{ik}$ give the mobility $\mathsf L$ through
$\bm J^T\mathsf L^{-1}\bm J=\sum_{i<k}\mathcal J_{ik}(u_i-u_k)^2$,
summed over $n,p,e,\mu$. Proton--neutron drag alone leaves free
electron--muon interdiffusion. We include the lepton collision rates
of Sec.~VII of Ref.~\cite{Dommes2020}. As in Sec.~\ref{sec:linear},
$\bm J=-\mathsf L\partial_z\bm\lambda$ and
$\bm\theta\equiv\bm\lambda-\bm a_H\Delta P_{\rm trans}=\chi\bm y$ obeys
$\partial_t\bm\theta=\mathsf D\partial_z^2\bm\theta$ with $\mathsf D=\chi\mathsf L/n_H$.
Choosing the decaying solution for each diffusion eigenmode gives
$\partial_z\bm\theta(0)=-\sqrt{i\omega_{\rm loc}}\,\mathsf D^{-1/2}\bm\theta(0)$.
The flux law then yields
\begin{equation}
\bm J_H=\sqrt{i\omega_{\rm loc}}\,\mathsf E_H\bm\theta(0),\qquad
\mathsf E_H\equiv\mathsf L\mathsf D^{-1/2}=n_H\chi^{-1}\mathsf D^{1/2}.
\label{eq:mantleflux}
\end{equation}
Although $\mathsf D$ need not be symmetric,
$\chi^{-1/2}\mathsf D\chi^{1/2}=\chi^{1/2}\mathsf L\chi^{1/2}/n_H$
is symmetric positive definite for symmetric positive definite $\chi$ and $\mathsf L$.
Taking the principal square root in this basis gives
\[
 \mathsf E_H=\sqrt{n_H}\,\chi^{-1/2}
 (\chi^{1/2}\mathsf L\chi^{1/2})^{1/2}\chi^{-1/2},
\]
so $\mathsf E_H$ in Eq.~(\ref{eq:mantleflux}) is itself symmetric positive definite.
The slow mode changes the proton fraction against proton--neutron friction.
The fast mode exchanges electrons for muons at nearly fixed proton fraction.
At $10^6$~K the slow and fast ($D_{\rm fast}$) diffusivities are $2.1\times10^7$ and
$1.2\times10^{10}\,\mathrm{cm^2\,s^{-1}}$ for the first set, $6.8\times10^7$ and
$2.6\times10^{10}\,\mathrm{cm^2\,s^{-1}}$ for the second.
Two half spaces with both currents describe an oscillation because even the fast diffusion length
$\sqrt{2D_{\rm fast}/\omega_{\rm loc}}$, at most $0.191$~km for the four reference stars at $T\ge10^5$~K,
is short compared with the proper distance of $1.26$--$8.35$~km from
the interface to the mantle muon threshold.
Diffusion applies at the mode frequency since the electron collision time times $\omega_{\rm loc}$ is below $2\times10^{-4}$.

\textbf{\textit{Equilibrated transfers.}}---Neutron and proton--electron exchanges keep
$\mu_B$ and $\lambda_e$ continuous. At zero temperature, creating a muon
in a muon-free core costs at least $m_\mu$. The proton--muon channel is
therefore closed while $\mu_p^H+\mu_\mu^H<2\mu_u^Q+\mu_d^Q+m_\mu$.
Subtracting the proton--electron equilibrium condition
$\mu_p^H+\mu_e^H=2\mu_u^Q+\mu_d^Q+\mu_e^Q$ and using
$\mu_\mu^H-\mu_e^H=\lambda_\mu^I-\lambda_e^I$ gives
\begin{equation}
\lambda_\mu^I-\lambda_e^I<m_\mu-\mu_e^Q .
\label{eq:gate}
\end{equation}
Here $\bm\lambda^I\equiv(\lambda_e^I,\lambda_\mu^I)^T$ is evaluated on the mantle
side and $\mu_e^Q$ is the electron chemical potential immediately inside $Q$.
Both sides of Eq.~(\ref{eq:gate}) vary in a perturbation. In this regime
the muons remain in $H$. Each converted baryon releases
$\bm r_\ell\equiv(Y_e^H-Y_e^Q,Y_\mu^H)^T$. Order the channels as electrons in $H$,
muons in $H$, electrons in $Q$. Set $\bm a\equiv(\bm a_H^T,a_Q)^T$,
$\mathsf E\equiv\mathrm{diag}(\mathsf E_H,e_Q)$ and
$\mathsf N\equiv\bigl(\begin{smallmatrix}1&0&1\\0&1&0\end{smallmatrix}\bigr)$.
The vector $\mathsf N^T\bm\lambda^I$ assigns the same $\lambda_e^I$ to both electron
channels. With fluxes positive into each phase, the three stored columns
follow from the fluxes as in Eq.~(\ref{eq:flux}),
\[
 \bm q=\frac{\mathsf E(\mathsf N^T\bm\lambda^I-\bm a\Delta P_{\rm trans})}
 {\sqrt{i\omega_{\rm loc}}},\qquad
 \mathsf N\bm q=\bm r_\ell N_{\rm conv}.
\]
The second relation adds the two electron columns and counts the muon column
separately. Equating the changes in $\mu_B$ using
$\dd\mu_B=v\,\dd P-\sum_iY_i\,\dd\lambda_i$ and imposing these two balances gives
\begin{equation}
\bm r_\ell^T\bm\lambda^I=\Delta v(\Delta P_{\rm trans}-\Delta P_{\rm conv}),\qquad
\mathsf N\mathsf E(\mathsf N^T\bm\lambda^I-\bm a\Delta P_{\rm trans})
=\sqrt{i\omega_{\rm loc}}\,\frac{\Delta P_{\rm conv}}{\mu g}\bm r_\ell .
\label{eq:three}
\end{equation}
Write $\mathsf M\equiv\mathsf N\mathsf E\mathsf N^T$,
$\bm b\equiv\mathsf N\mathsf E\bm a$ and
$\nu\equiv\Delta v-\bm r_\ell^T\mathsf M^{-1}\bm b$.
Solving the flux balance in Eq.~(\ref{eq:three}) for the interface potentials gives
\[
 \bm\lambda^I=\mathsf M^{-1}
 \left(\bm b\Delta P_{\rm trans}+\sqrt{i\omega_{\rm loc}}\,\bm r_\ell N_{\rm conv}\right).
\]
Substituting into the coexistence condition and using $\Delta P_{\rm conv}=\mu gN_{\rm conv}$ yields
\[
 \left(\mu g\Delta v+\sqrt{i\omega_{\rm loc}}\,\bm r_\ell^T\mathsf M^{-1}\bm r_\ell\right)
 N_{\rm conv}=\nu\Delta P_{\rm trans}.
\]
The column response and conversion time are
\begin{equation}
\frac{\Delta P_{\rm conv}}{\Delta P_{\rm trans}}
=\frac{\nu}{\Delta v+\sqrt{i\omega_{\rm loc}}\,\bm r_\ell^T\mathsf M^{-1}\bm r_\ell/(\mu g)},\qquad
\frac{1}{\sqrt{\tconv}}=\frac{\mu g\,\nu}{\bm r_\ell^T\mathsf M^{-1}\bm r_\ell},
\label{eq:psi3}
\end{equation}
where we identify $\tconv$ by factoring
$\sqrt{i\omega_{\rm loc}}\,\bm r_\ell^T\mathsf M^{-1}\bm r_\ell/(\mu g)$
out of the denominator so that the numerator becomes $1/\sqrt{i\omega_{\rm loc}\tconv}$.
With electrons alone, $\mathsf M=e_H+e_Q$, $\bm b=e_Ha_H+e_Qa_Q$ and
$\bm r_\ell=\Delta Y$. Thus $1/\sqrt{\tconv}=(\mu g/\Delta Y)
\sum_j e_j(a_{\rm co}-a_j)$, as in Eq.~(\ref{eq:tconv}).

For the volume change, start from $\delta V=-\Delta vN_{\rm conv}+\bm a^T\bm q$.
By symmetry of $\mathsf E$, $\bm a^T\mathsf E\mathsf N^T=\bm b^T$, so
\begin{align*}
 \bm a^T\bm q
 &=\frac{\bm b^T\bm\lambda^I-\bm a^T\mathsf E\bm a\,\Delta P_{\rm trans}}
 {\sqrt{i\omega_{\rm loc}}}\\
 &=\bm b^T\mathsf M^{-1}\bm r_\ell N_{\rm conv}
 -\left(\bm a^T\mathsf E\bm a-\bm b^T\mathsf M^{-1}\bm b\right)
 \frac{\Delta P_{\rm trans}}{\sqrt{i\omega_{\rm loc}}}.
\end{align*}
Since $\mathsf M$ is symmetric, the total coefficient of $N_{\rm conv}$ is $-\nu$, giving
\begin{equation}
\delta V=-\nu\,\frac{\Delta P_{\rm conv}}{\mu g}
-\left(\bm a^T\mathsf E\bm a-\bm b^T\mathsf M^{-1}\bm b\right)
\frac{\Delta P_{\rm trans}}{\sqrt{i\omega_{\rm loc}}} .
\label{eq:dV3}
\end{equation}
\begingroup
\setlength{\abovedisplayskip}{6pt plus 1pt minus 2pt}
\setlength{\belowdisplayskip}{6pt plus 1pt minus 2pt}
The second term in Eq.~(\ref{eq:dV3}) describes lepton exchange without net conversion.
For $N_{\rm conv}=0$, $\mathsf N\bm q=0$ allows only transfer of electrons
between the two phases, along $\bm w\equiv(1,0,-1)^T$.
Indeed, $\mathsf E(\bm a-\mathsf N^T\mathsf M^{-1}\bm b)$ lies in this
same null space. Multiplying by $\bm w^T\mathsf E^{-1}$ fixes its coefficient
along $\bm w$, and contracting with $\bm a^T$ gives
\[
 \bm a^T\mathsf E\bm a-\bm b^T\mathsf M^{-1}\bm b
 =\frac{(\bm w^T\bm a)^2}{\bm w^T\mathsf E^{-1}\bm w}
 =\frac{(a_e-a_Q)^2}{(\mathsf E_H^{-1})_{ee}+1/e_Q}.
\]
With electrons alone this reduces to $e_He_Q(a_H-a_Q)^2/(e_H+e_Q)$,
the exchange coefficient in Eq.~(\ref{eq:reslow}).
To recover Eq.~(\ref{eq:Rexact}), write $Z\equiv(i\omega_{\rm loc}\tconv)^{-1/2}$ and define
\[
 F_P\equiv\frac{\Delta v}{\nu},\qquad
 F_V\equiv\frac{1}{F_P}+
 \frac{(\bm a^T\mathsf E\bm a-\bm b^T\mathsf M^{-1}\bm b)
 \,\bm r_\ell^T\mathsf M^{-1}\bm r_\ell}{\nu\,\Delta v}.
\]
The definition of $\tconv$ in Eq.~(\ref{eq:psi3}) gives
$\mu g/\sqrt{i\omega_{\rm loc}}=Z\bm r_\ell^T\mathsf M^{-1}\bm r_\ell/\nu$.
Substituting into the pressure ratio and normalizing Eq.~(\ref{eq:dV3})
by $\delta V_{\rm rap}=-\Delta v\,\Delta P_{\rm trans}/(\mu g)$ yields
\begin{align*}
 \frac{\Delta P_{\rm conv}}{\Delta P_{\rm trans}}
 &=\frac{\nu}{\Delta v+\nu/Z}=\frac{Z}{1+F_P Z},\\
 \mathcal R&=\frac{1}{F_P}\frac{\Delta P_{\rm conv}}{\Delta P_{\rm trans}}
 +\left(F_V-\frac{1}{F_P}\right)Z
 =F_V Z+\frac{1}{F_P}\left(\frac{Z}{1+F_P Z}-Z\right)
 =Z\left(F_V-\frac{Z}{1+F_P Z}\right).
\end{align*}
Thus Eq.~(\ref{eq:Rexact}) holds in the two-current half-space model without
taking either the high-frequency or the fast-interdiffusion limit.

\textbf{\textit{Fast interdiffusion.}}---Electron--muon counterflow changes the relative
lepton fractions at nearly fixed proton fraction. To isolate the slow mode,
let the lepton friction coefficients tend to zero at fixed proton--neutron
friction. Only $J_e+J_\mu=n_pu_p=-n_nu_n$ then encounters drag. With $\bm 1\equiv(1,1)^T$ and the mobility
$\mathcal L_H=[\mathcal J_{pn}(1/n_p+1/n_n)^2]^{-1}$ of Sec.~\ref{sec:transport},
$\mathsf L^{-1}\to\bm 1\,\bm 1^T/\mathcal L_H$.
For the symmetric matrix $\widetilde{\mathsf D}\equiv\chi^{-1/2}\mathsf D\chi^{1/2}$
used after Eq.~(\ref{eq:mantleflux}), this gives
\[
 \widetilde{\mathsf D}^{-1}=n_H\chi^{-1/2}\mathsf L^{-1}\chi^{-1/2}
 \ \longrightarrow\ \frac{n_H}{\mathcal L_H}
 (\chi^{-1/2}\bm 1)(\chi^{-1/2}\bm 1)^T .
\]
The only nonzero eigenvalue is the inverse slow diffusivity
$1/D_H=n_H/(\mathcal L_H\chi_H)$,
where $\chi_H^{-1}\equiv\bm 1^T\chi^{-1}\bm 1$. The other eigenvalue
$1/D_{\rm fast}$ vanishes. Taking the square root of the rank-one limit gives
\[
 \mathsf E_H^{-1}=\frac{1}{n_H}\chi^{1/2}
 (\widetilde{\mathsf D}^{-1})^{1/2}\chi^{1/2}
 \ \longrightarrow\ \frac{\chi_H}{n_H\sqrt{D_H}}\bm 1\,\bm 1^T .
\]
Thus for finite currents Eq.~(\ref{eq:mantleflux}) gives
$\theta_\mu(0)=\theta_e(0)$ and
$J_e+J_\mu=\sqrt{i\omega_{\rm loc}}\,e_H\theta_e(0)$ with
$e_H=n_H\sqrt{D_H}/\chi_H$.
Since the frozen slopes differ,
$\lambda_\mu^I-\lambda_e^I=(a_\mu-a_e)\Delta P_{\rm trans}$.
With $\Delta Y\equiv Y_e^H+Y_\mu^H-Y_e^Q$, the coexistence condition in
Eq.~(\ref{eq:three}) becomes
\[
 \Delta v\,p=\Delta Y\lambda_e^I+Y_\mu^H(a_\mu-a_e)\Delta P_{\rm trans}
 =\Delta Y(\lambda_e^I+\kappa_\mu\Delta P_{\rm trans}).
\]
Here $\kappa_\mu$ is the common shift of the two frozen slopes required
to keep the diffusive departures unchanged when using the shifted potential.
It also enters the volume response. With $q_H\equiv q_e^H+q_\mu^H$,
$q_Q=q_e^Q$ and $q_\mu^H=Y_\mu^H N_{\rm conv}$, lepton conservation gives
\[
 a_e q_e^H+a_\mu q_\mu^H
 =a_e q_H+(a_\mu-a_e)Y_\mu^H N_{\rm conv}
 =a_e q_H+\kappa_\mu(q_H+q_Q).
\]
\endgroup
Taking $a_H=a_e$ before the shift, we recover the one-lepton formulas with
\begin{equation}
\chi_H=\left[\sum_{i,k}(\chi^{-1})_{ik}\right]^{-1},\qquad
a_j\to a_j+\kappa_\mu\quad(j=H,Q),\qquad
\kappa_\mu\equiv\frac{Y_\mu^H}{\Delta Y}(a_\mu-a_e).
\label{eq:muons}
\end{equation}
The common shift applies only to the reduced diffusion problem.
For physical chemical imbalances and composition changes we use the original
thermodynamic derivatives. In particular, $\lambda_e^I=a_{\rm co}p-\kappa_\mu\Delta P_{\rm trans}$
and the lepton fraction just inside $Q$ differs from its equilibrium value at $P_{\rm trans}$
by $(\lambda_e^I-a_Qp)/\chi_Q$ with unshifted $a_Q$.
For the two reference sets we obtain $\chi_H=750$ and $1065$~MeV in Eq.~(\ref{eq:DH}) and
$\kappa_\mu=-0.217$ and $-0.030\,\mathrm{fm^3}$.
The reduction is accurate because $D_{\rm fast}$ exceeds the slow diffusivity by a factor of several hundred.
We use it for the GM1 reference stars in Table~\ref{tab:main}, where the full rates make
$\tconv$ larger by $0.1\%$--$0.5\%$.
For Fig.~\ref{fig:tconv} at $\alpha_s=1$ and 61 temperatures from $10^5$ to $10^9$~K,
it underestimates $\tconv$ in Eq.~(\ref{eq:psi3}) by up to $1.16\%$ in (a) and $2.57\%$ in (b).
We use the full transport for constant-sound-speed cores, other nucleonic equations of state and growth.
Where the mantle has no muons the corresponding row and column of
its transport matrices are omitted.

\textbf{\textit{Sensitivity of the conversion time to quark transport.}}---With both transfers equilibrated
and weak reactions frozen, vary only the coupling in $D_f$ at fixed temperature and stellar structure.
Neglecting electron drag, $q_D^2\propto\alpha_s$ gives
$D_Q\propto D_f\propto\alpha_s^{-5/3}$ (Sec.~\ref{sec:transport}).
For one lepton species, $L_H$, $L_Q$ and $D_H$ are fixed. Differentiating
Eq.~(\ref{eq:tconv}) with the weights of Eq.~(\ref{eq:F}) gives
\begin{equation}
 \frac{\dd\ln\tconv}{\dd\ln\alpha_s}
 =-\phi_Q\frac{\dd\ln D_Q}{\dd\ln\alpha_s}
 =\frac53\phi_Q\in[0,5/3].
 \label{eq:convAlphaOne}
\end{equation}
The bound follows from $L_H,L_Q>0$, which make $\phi_H$ and $\phi_Q$ nonnegative with unit sum.

With two mantle currents, only $e_Q=n_Q\sqrt{D_Q}/\chi_Q\propto\alpha_s^{-5/6}$
varies in Eq.~(\ref{eq:psi3}). Let $\bm e\equiv(1,0)^T$ select the electron channel.
Then $\mathsf M=\mathsf E_H+e_Q\bm e\bm e^T$ and
$\bm b=\mathsf M\bm a_H+e_Q(a_Q-a_e)\bm e$. Define
\[
 \nu_0\equiv\Delta v-\bm r_\ell^T\bm a_H,\qquad
 G_{ee}\equiv\bm e^T\mathsf E_H^{-1}\bm e,\quad
 G_{er}\equiv\bm e^T\mathsf E_H^{-1}\bm r_\ell,\quad
 G_{rr}\equiv\bm r_\ell^T\mathsf E_H^{-1}\bm r_\ell .
\]
Using
$\mathsf M^{-1}=\mathsf E_H^{-1}
-e_Q\mathsf E_H^{-1}\bm e\bm e^T\mathsf E_H^{-1}/(1+G_{ee}e_Q)$
in the numerator and denominator of Eq.~(\ref{eq:psi3}) gives
\[
 \nu=\nu_0\frac{1+A_\nu e_Q}{1+G_{ee}e_Q},\qquad
 \bm r_\ell^T\mathsf M^{-1}\bm r_\ell=G_{rr}\frac{1+A_r e_Q}{1+G_{ee}e_Q},\qquad
 A_\nu\equiv G_{ee}+\frac{(a_e-a_Q)G_{er}}{\nu_0},\quad
 A_r\equiv G_{ee}-\frac{G_{er}^2}{G_{rr}} .
\]
The common denominator cancels, leaving
\begin{equation}
 \frac{1}{\sqrt{\tconv}}=\frac{\mu g\,\nu_0}{G_{rr}}\frac{1+A_\nu e_Q}{1+A_r e_Q}.
 \label{eq:convAlphaRatio}
\end{equation}
For $Y_\mu^H>0$, $\bm r_\ell$ and $\bm e$ are linearly independent, so positive definiteness
of $\mathsf E_H^{-1}$ implies $A_r>0$ by the strict Cauchy--Schwarz inequality.
We also find $\nu_0>0$ and $A_\nu>A_r$ for all four sequences in Fig.~\ref{fig:tconv}
at the 61 temperatures sampled from $10^5$ to $10^9$~K.
Under these conditions, logarithmic differentiation of Eq.~(\ref{eq:convAlphaRatio}) gives
\begin{equation}
 0\le\frac{\dd\ln\tconv}{\dd\ln\alpha_s}
 =\frac53\frac{(A_\nu-A_r)e_Q}{(1+A_\nu e_Q)(1+A_r e_Q)}
 \le\frac53\frac{\sqrt{A_\nu}-\sqrt{A_r}}{\sqrt{A_\nu}+\sqrt{A_r}}<\frac53 .
 \label{eq:convAlpha}
\end{equation}
Dividing the denominator by $e_Q>0$ gives the bound in Eq.~(\ref{eq:convAlpha}) via
$e_Q^{-1}+A_\nu A_r e_Q\ge 2\sqrt{A_\nu A_r}$,
with equality at $e_Q=1/\sqrt{A_\nu A_r}$. With electrons alone, $A_r=0$ and
$A_\nu e_Q/(1+A_\nu e_Q)=\phi_Q$, recovering Eq.~(\ref{eq:convAlphaOne}).

\hypertarget{mobilitybound}{}
\textbf{\textit{Independent exchange rates.}}---Retain the two half spaces, frozen
weak reactions and no muon transfer or surface storage.
Let $\bm u\equiv(N_{\rm conv},N_c)^T$, with net baryon column
$N_{\rm conv}=\Delta P_{\rm conv}/(\mu g)$ transferred from $H$ to $Q$,
$N_c$ as proton--electron pairs and $N_{\rm conv}-N_c$ as neutrons.
The stored lepton columns and interface potentials satisfy
\begin{equation}
\bm q=\mathsf U\bm u,\qquad
\mathsf U\equiv\begin{pmatrix}Y_e^H&-1\\Y_\mu^H&0\\-Y_e^Q&1\end{pmatrix},\qquad
\bm\ell\equiv(\lambda_e^H,\lambda_\mu^H,\lambda_e^Q)^T
=\bm a\Delta P_{\rm trans}+\sqrt{i\omega_{\rm loc}}\,\mathsf E^{-1}\bm q .
\end{equation}
With $\bm e_1\equiv(1,0)^T$, take a real symmetric positive semidefinite
instantaneous resistance $\mathsf R_I$. The conjugate forces
$\mu_B^H-\mu_B^Q$ and $\lambda_e^H-\lambda_e^Q$ obey
\begin{equation}
\Delta v\,\bm e_1(\Delta P_{\rm trans}-\mu g N_{\rm conv})-\mathsf U^T\bm\ell
=i\omega_{\rm loc}\mathsf R_I\bm u .
\end{equation}
Setting $\mathsf Z\equiv\mathsf U^T\mathsf E^{-1}\mathsf U$ and
$\bm d\equiv\Delta v\,\bm e_1-\mathsf U^T\bm a$ gives
\begin{equation}
\left(\sqrt{i\omega_{\rm loc}}\,\mathsf Z+i\omega_{\rm loc}\mathsf R_I
+\mu g\Delta v\,\bm e_1\bm e_1^T\right)\bm u=\bm d\Delta P_{\rm trans},
\qquad \delta V=-\Delta v N_{\rm conv}+\bm a^T\bm q=-\bm d^T\bm u .
\end{equation}
The same $\bm d$ occurs twice by the Maxwell relation in Eq.~(\ref{eq:defs}).

For $\omega_{\rm loc}>0$ and $\Delta v>0$, multiply by $\bm u^\dagger$.
The right side becomes $-\delta V^*\Delta P_{\rm trans}
=\Delta v|\Delta P_{\rm trans}|^2\mathcal R^*/(\mu g)$.
Resistance adds a nonnegative imaginary part and gravity a nonnegative
real part to the diffusion term, whose phase is $\pi/4$. Thus
$\mathrm{Re}\,\mathcal R\ge0$, $\mathrm{Im}\,\mathcal R\le0$ and
$\sqrt{\omega_{\rm loc}}\,\bm u^\dagger\mathsf Z\bm u\le|\Delta P_{\rm trans}|\,|\delta V|$.
Since $\mathsf U$ has full column rank, $\mathsf Z$ is positive definite.
Cauchy--Schwarz gives $|\delta V|^2\le(\bm d^T\mathsf Z^{-1}\bm d)
(\bm u^\dagger\mathsf Z\bm u)$, so
\begin{equation}
|\mathcal R|\le
\frac{\mu g\,\bm d^T\mathsf Z^{-1}\bm d}{\Delta v\sqrt{\omega_{\rm loc}}}
=\frac{F_V}{\sqrt{\omega_{\rm loc}\tconv}} .
\label{eq:volume_bound}
\end{equation}
The equality identifies the high-frequency coefficient at $\mathsf R_I=0$
from Eqs.~(\ref{eq:psi3}) and (\ref{eq:dV3}).
Using $\sqrt{\omega_{\rm loc}/2}\,\bm u^\dagger\mathsf Z\bm u
\le\Delta v|\Delta P_{\rm trans}|^2\mathrm{Re}\,\mathcal R/(\mu g)$
from the real part of the product gives
$2\,\mathrm{Re}\,\mathcal R\,|\mathrm{Im}\,\mathcal R|\le|\mathcal R|^2
\le\sqrt{2}\,F_V\,\mathrm{Re}\,\mathcal R/\sqrt{\omega_{\rm loc}\tconv}$.
Thus $0\le-\mathrm{Im}\,\mathcal R\le F_V/\sqrt{2\omega_{\rm loc}\tconv}$.
At the real slow-mode frequency the right side of Eq.~(\ref{eq:damping})
bounds the interface damping rate to first order in $\mathcal R$,
even for a lag different from $45^\circ$. Neither bound constrains
the secular growth rate of a stratified star.
Multiplying all half-space mobilities by a common factor at fixed
thermodynamics divides $\tconv$ by that factor and leaves $F_V$ unchanged.
Raising the largest bound in Fig.~\ref{fig:tconv} to 0.5 would require
a factor of about $9.4\times10^2$ at $10^5$~K, provided diffusion still applies.
This rescaling does not model a paired phase.

For neutron exchange alone set $N_c=0$ and retain only the first force
equation with zero neutron resistance. The neutron-only conversion time is
$\tau_n=[Z_{11}/(\mu g\,d_1)]^2$, where $Z_{11}$ and $d_1$ are the first
diagonal entry of $\mathsf Z$ and the first component of $\bm d$, respectively.
Diffusion continues on both sides.
For the $2.0\,M_\odot$ star in Fig.~\ref{fig:tconv}(b) at twice the Seidov jump and $10^7$~K,
$\tau_n/\tconv=5.29$ and $|\mathcal R|$ at the fundamental frequency
is $3.52\times10^{-5}$ compared with $7.84\times10^{-5}$ for both exchanges.
Closing the proton--electron channel thus lengthens $\tconv$ fivefold and halves the already small volume response.

\section{Transport coefficients}
\label{sec:transport}

\textbf{\textit{Nucleonic matter.}}---In the two-fluid limit let $w\equiv u_p-u_n$ be
the drift of the charged component relative to the neutrons.
With $n_p=nY$ and $n_n=n(1-Y)$, the lepton flux in the baryon frame is
\[
 J=n_pu_p=-n_nu_n,\qquad
 w=J(1/n_p+1/n_n),\qquad J=nY(1-Y)w .
\]
At fixed pressure the difference in driving forces per baryon is
$-\nabla\mu_L$. The opposite friction forces per unit volume on the
two fluids have magnitude $\mathcal J_{pn}|w|$. In the collisional regime
their balance gives
\[
 -\nabla\mu_L=\mathcal J_{pn}w(1/n_p+1/n_n),\qquad
 J=-\mathcal L_H\nabla\mu_L=-\frac{n^2Y^2(1-Y)^2}{\mathcal J_{pn}}\nabla\mu_L .
\]
For normal $npe$ matter this balance follows from Eq.~(4) of Ref.~\cite{Kraav2021}
upon neglecting relative inertia and electron--neutron drag.
Using $\nabla\mu_L=\chi_H\nabla Y$ at fixed pressure and comparing
with $J=-nD_H\nabla Y$ gives $D_H=nY^2(1-Y)^2\chi_H/\mathcal J_{pn}$.
Inserting $\mathcal J_{pn}=n_pm_p^*/\tau_{pn}$ and $Y=Y_H$ yields Eq.~(\ref{eq:DH}).
When magnetic corrections to scattering are negligible, the same local friction
coefficient applies to drift driven by magnetic forces or by $-\nabla\mu_L$.
We adopt the normal-state collision rate
$\tau_{pn}^{-1}=4.7\times10^{14}[T/(10^7\,\mathrm K)]^2
(\rho_{\rm nuc}/\rho)^{1/3}\,\mathrm{s}^{-1}$~\cite{YS1990,Passamonti2017},
with $\rho\equiv(\varepsilon+P)/c^2$ and $\rho_{\rm nuc}=2.8\times10^{14}\,{\rm g\,cm^{-3}}$.
In $\mathcal J_{pn}$ we use $m_p^*=561$~MeV ($0.598m_p$), corresponding to the estimate
$m_p^*\simeq10^{-24}$~g in Ref.~\cite{Beloborodov2016}.
The adopted rate may overestimate the friction~\cite{Dommes2020}.
The factor-of-three variations here and in Sec.~\ref{sec:modeltests} test sensitivity
without bounding the microscopic uncertainty. For the
$10\MeVfm$ interface in Table~\ref{tab:main}, including muons by
Eq.~(\ref{eq:muons}), $D_H=2.1\times10^7\,{\rm cm^2\,s^{-1}}$ at $10^6$~K.

\textbf{\textit{Quark matter.}}---We adapt Eq.~(34) of Ref.~\cite{Alford2015},
based on Ref.~\cite{Heiselberg1993}, to $N_f=2$ unpaired flavors,
\begin{equation}
 D_f=\frac{\pi q_D^{2/3}}{24\alpha_s^2 hT^{5/3}},\qquad
 h\simeq1.81,\qquad q_D^2=\frac{N_f g_s^2\mu_q^2}{2\pi^2},\qquad
 \alpha_s\equiv\frac{g_s^2}{4\pi}=1 .
\end{equation}
For the reference bag models $\mu_q\equiv(\mu_u+\mu_d)/2$. For the
constant-sound-speed models we use the mean quark Fermi momentum
(Sec.~\ref{sec:eos}). Write $\chi_q\equiv\partial(\mu_u-\mu_d)/\partial Y$
at fixed pressure and fixed muon fraction.

\textbf{\textit{Electron contribution to the stiffness.}}---In two-flavor quark matter,
charge neutrality gives $Y=Y_u-1=Y_e+Y_\mu$. Thus $\dd Y_e=\dd Y$ at fixed $Y_\mu$.
Since $\mu_L=\mu_u-\mu_d+\mu_e$, Eq.~(\ref{eq:defs}) gives
$\chi_Q=\chi_q+(\partial\mu_e/\partial Y)_{P,Y_\mu}$.
For cold free electrons of mass $m_e$ and Fermi momentum $k_{Fe}=(3\pi^2 n_QY_e)^{1/3}$,
differentiating $\mu_e^2=m_e^2+k_{Fe}^2$ gives
\[
 \left(\frac{\partial\mu_e}{\partial Y}\right)_{P,Y_\mu}
 =\frac{k_{Fe}^2}{3\mu_e}
 \left[\frac{1}{Y_e}+\frac{1}{n_Q}
 \left(\frac{\partial n_Q}{\partial Y}\right)_{P,Y_\mu}\right].
\]
The second term accounts for the density change required to keep the pressure fixed.
Using the unshifted $a_Q$ of Eq.~(\ref{eq:defs}), we have
\[
 a_Q\equiv\left(\frac{\partial (1/n_Q)}{\partial Y}\right)_{P,Y_\mu}
 =-\frac{1}{n_Q^2}\left(\frac{\partial n_Q}{\partial Y}\right)_{P,Y_\mu},
 \qquad
 \left(\frac{\partial\ln n_Q}{\partial\ln Y_e}\right)_{P,Y_\mu}=-n_QY_ea_Q .
\]
Substitution gives
\[
 \chi_Q=\chi_q+\frac{\mu_e}{3Y_e}
 \left(1-\frac{m_e^2}{\mu_e^2}\right)\left(1-n_QY_ea_Q\right).
\]
For $m_e^2/\mu_e^2\ll1$ and $|n_QY_ea_Q|\ll1$, this reduces to
$\chi_Q\simeq\chi_q+\mu_e/(3Y_e)$ as in the Letter.
At the interfaces in Fig.~\ref{fig:tconv}, $Y_e=Y$. Where muons are present deeper in the core,
the electron term involves $Y_e=Y-Y_\mu$.

At the two reference bag-model interfaces $Y_\mu=0$. In the massless limit
$\mu_u$, $\mu_d$ and $\mu_e$ all scale as $n_Q^{1/3}$ at fixed composition.
Thus $(\partial\mu_L/\partial n_Q)_Y=\mu_L/(3n_Q)$ vanishes at beta equilibrium,
so $a_Q=(\partial\mu_L/\partial P)_Y=0$. The density is then unchanged
to first order at fixed pressure. With $n_u=n_Q(1+Y)$ and $n_d=n_Q(2-Y)$,
differentiating $\mu_i\propto n_i^{1/3}$ gives
\[
 \chi_q=\frac{\mu_u}{3(1+Y)}+\frac{\mu_d}{3(2-Y)},\qquad
 \chi_Q=\chi_q+\frac{\mu_e}{3Y}.
\]

\textbf{\textit{Quark stiffness at constant sound speed.}}---For the cores of Fig.~\ref{fig:tconv},
we also need the density correction to $\chi_q$.
Write $P_n\equiv(\partial P/\partial n_Q)_{Y,Y_\mu}$ and
$P_Y\equiv(\partial P/\partial Y)_{n_Q,Y_\mu}$ for the total pressure,
including the leptons. The constraint $\dd P=P_n\dd n_Q+P_Y\dd Y=0$ gives
\[
 \left(\frac{\partial n_Q}{\partial Y}\right)_{P,Y_\mu}
 =-\frac{P_Y}{P_n},\qquad a_Q=\frac{P_Y}{n_Q^2 P_n}.
\]
From Eq.~(\ref{eq:css}) we have $\mu_i=A_q\beta(\mathcal K/\mathcal K_0)^{\beta-1}k_{Fi}$
for $i=u,d$. At fixed $Y$ and $Y_\mu$ the common density exponent is
$4(\beta-1)/3+1/3=c_s^2$. At fixed $n_Q$,
$\partial_Y\mathcal K=n_Q(k_{Fu}-k_{Fd})$. Applying the chain rule gives
\begin{align*}
 \left(\frac{\partial(\mu_u-\mu_d)}{\partial Y}\right)_{n_Q,Y_\mu}
 &=\frac{\mu_u}{3(1+Y)}+\frac{\mu_d}{3(2-Y)}
 +(\beta-1)(\mu_u-\mu_d)\frac{n_Q(k_{Fu}-k_{Fd})}{\mathcal K},\\
 \chi_q&=\left(\frac{\partial(\mu_u-\mu_d)}{\partial Y}\right)_{n_Q,Y_\mu}
 -\frac{c_s^2(\mu_u-\mu_d)}{n_Q}\frac{P_Y}{P_n}.
\end{align*}
At fixed $n_Q,Y_\mu$, $\partial_Y\varepsilon_q=n_Q(\mu_u-\mu_d)$ and
$\dd P_e=n_e\dd\mu_e$, so
$P_Y=n_Q[c_s^2(\mu_u-\mu_d)+k_{Fe}^2/(3\mu_e)]$.
For massless electrons in beta equilibrium this reduces to
$P_Y=n_Q\mu_e(1/3-c_s^2)$. The density correction thus vanishes for
$c_s^2=1/3$, recovering the result above, and remains finite for
$c_s^2=1/2$ in Fig.~\ref{fig:tconv}.

\textbf{\textit{Diffusivity.}}---At fixed muon fraction, neutrality requires one electron to
follow each excess up quark as up and down quarks diffuse in opposite directions.
Electrons therefore increase the restoring force through $\mu_L=\mu_u-\mu_d+\mu_e$
but leave $\mathcal L_Q$ unchanged when we neglect their drag. Using $D=\mathcal L\chi/n$ from Sec.~\ref{sec:linear} gives
\[
 D_f=\frac{\mathcal L_Q\chi_q}{n_Q},\qquad
 D_Q=\frac{\mathcal L_Q\chi_Q}{n_Q}=\frac{\chi_Q}{\chi_q}D_f .
\]
We evaluate $\chi_Q$ at fixed $P$ and $Y_\mu$ in both models. For $\chi_q$ we use
the same constraints in constant-sound-speed cores and the massless expression above
in the reference bag models. For the four equations of state used in Fig.~\ref{fig:tconv},
replacing only the electron term by $\mu_e/(3Y_e)$ changes $D_Q$ at the interface by less than $0.01\%$.
On the quark side of the interface, $D_Q/D_f$ is about 24 for the models in Table~\ref{tab:main}.
In order of increasing jump, it is 29 and 31 for the models used in Fig.~\ref{fig:tconv}(a)
and 45 and 83 for those used in panel (b). At $10\MeVfm$ and
$10^6$~K we obtain $D_Q=3.1\times10^8\,{\rm cm^2\,s^{-1}}$.

\textbf{\textit{Temperature dependence.}}---For the one-lepton reduction of
Table~\ref{tab:main}, the background fixes $L_j$. Differentiating
Eq.~(\ref{eq:tconv}) with the weights in Eq.~(\ref{eq:F}) gives
\[
 \frac{\dd\ln\tconv}{\dd\ln T}
 =-\sum_j\phi_j\frac{\dd\ln D_j}{\dd\ln T}
 =2\phi_H+\tfrac53\phi_Q ,
\]
since $D_H\propto T^{-2}$ and $D_Q\propto T^{-5/3}$.
Cooling narrows the phase space for scattering near the Fermi surfaces through
Pauli blocking. The reduced drag speeds diffusion and shortens $\tconv$ in the collisional regime.
The weights vary with $T$. Between $10^6$ and $10^8$~K the mean slope
$\Delta\ln\tconv/\Delta\ln T$ is about 1.8 and 1.9 for $P_{\rm trans}=10$
and $80\MeVfm$, respectively. With both mantle currents, the mean slopes over
$10^5$--$10^9$~K in Fig.~\ref{fig:tconv} are 1.826 and 1.822 in (a) and 1.817 and 1.787
in (b), in order of increasing jump.

\textbf{\textit{Electron drag.}}---The small electron fraction requires a large
drift for a given neutral flavor flux $J_u=-J_d=J_e$. At an interface
with no quark-side muons, in the baryon frame,
electron scattering adds
$\mathcal J_{eu}(1/n_e-1/n_u)^2+\mathcal J_{ed}(1/n_e+1/n_d)^2$
to the inverse mobility $\chi_q/(nD_f)$, where $n_i$ are number densities.
To estimate its scale we extend the screened rates of Sec.~VII of
Ref.~\cite{Dommes2020} to quarks with unit Fermi velocities, charges
$2/3,-1/3$ in proton units and a color factor of three per quark species
in the screening sums and per quark in a scattering pair.
At $10^7$~K this reduces $D_Q$ to $91.0\%$ and $90.2\%$ of its original value in
Fig.~\ref{fig:tconv}(a) and to $83\%$ and $63\%$ in (b), in order of increasing jump.
The corresponding increases in $\tconv$ are $5.0\%$ and $5.6\%$ in (a),
and $10.6\%$ and $32.8\%$ in (b).
The correction grows with the quark density. In (b) $\mu_e^Q$ lies just below $m_\mu$
for both jumps, fixing $n_e\simeq5\times10^{-3}\,\mathrm{fm^{-3}}$, while the quark term
$\chi_q/(n_QD_f)$ falls as $n_Q$ rises from $1.41$ to $2.67\,\mathrm{fm^{-3}}$.
With this extra drag the interface remains slow. For all eight stars at 61 temperatures from $10^5$ to $10^9$~K,
$\omega_{\rm loc}\tconv>4.66\times10^3$ and the bound
in Eq.~(\ref{eq:volume_bound}) stays below $0.0154$.

\textbf{\textit{\boldmath Diffusion at $10^5$~K.}}---For the eight stars in Fig.~\ref{fig:tconv},
$\omega_{\rm loc}\tau_{pn}<1.6\times10^{-6}$ and $\omega_{\rm loc}\tau_i<3.5\times10^{-4}$
for mantle leptons, with $\tau_i\equiv n_i\mu_i/\sum_{k\ne i}\mathcal J_{ik}$.
The fast diffusion length reaches at most $4.5\%$ of the distance to the mantle muon threshold.
The electron mean free path can approach half the slow diffusion length, but proton--neutron friction
dominates the slow mode. Halving or doubling the mantle lepton friction coefficients
changes $\tconv$ by less than $0.5\%$.
Driving Eq.~(\ref{eq:endflux}) at $\gamma=i\omega_{\rm loc}$ with the slow-junction pressure eigenfunction
on the stratified background changes $|\Delta P_{\rm conv}/\Delta P_{\rm trans}|$
by less than $0.12\%$ relative to the half-space result~(\ref{eq:psi3}).

\textbf{\textit{Sensitivity and validity.}}---The two reference sets respond differently to the transport inputs.
For the $10$ and $80\MeVfm$ sets
at $10^7$~K, using $\alpha_s$ inferred from the equation of state ($0.29$, $0.33$)
in $D_f$ shortens $\tconv$ by factors 3.8 and 1.9, respectively.
Setting $D_Q=D_f$ instead of including the electron restoring force
lengthens it by factors 2.9 and 1.6.
Changing only the proton--neutron friction by a factor of three in either
direction changes $\tconv$ by factors 1.6--1.8 and 2.1--2.4, respectively.
All three responses follow from the weights in Eq.~(\ref{eq:F}). At $10^7$~K, $\phi_Q=0.52$ at $10\MeVfm$
and $0.25$ at $80\MeVfm$. Thus $\tconv$ is about equally sensitive to quark diffusion and to proton--neutron friction
in the first set and more sensitive to the friction in the second.

The diffusion description holds throughout the range considered.
In these four stars $\omega_{\rm loc}\tau_{pn}<10^{-6}$ for $T\ge10^5$~K, and
with $\alpha_s=1$ the kinetic estimate $\tau_q\sim3D_f/c^2$ gives
$\omega_{\rm loc}\tau_q\lesssim6\times10^{-8}$. This estimate does not test
electron equilibration in quark matter.
The crossing $\omega_{\rm loc}\tconv=1$ at $T_x=36$--$1.7\times10^3$~K
with $\alpha_s=1$ is a formal extrapolation: there $\omega_{\rm loc}\tau_{pn}$ reaches 5.5 and the electron--muon
diffusion length exceeds the mantle in all four stars, so the half-space diffusion solution no longer applies.

The separation of time scales can fail at low transition pressure, where the short lengths $L_H$ and $L_Q$
allow faster conversion [Eq.~(\ref{eq:tconv})], especially at a low fundamental frequency.
For the two stars at $P_{\rm trans}=2\MeVfm$ (Sec.~\ref{sec:eos})
($2.000$ and $2.054\,M_\odot$), the central pressures are $167.28$ and
$278.42\MeVfm$, the interface radii $11.37$ and $11.02$~km, and
$n_H\mu g=3.71$ and $4.22\MeVfm\,{\rm km}^{-1}$.
The fundamental frequencies are $2352$ and $203$~Hz locally and
$1631$ and $136$~Hz at infinity, respectively.
The corresponding $(L_H,L_Q)$ in km are $(0.067,0.13)$ and $(0.059,0.11)$.
At $10^6$~K, $\alpha_s=1$ gives $\tconv=0.270$ and $0.208$~s, hence $\omega_{\rm loc}\tconv\simeq4.0\times10^3$
and 270, respectively. Using $\alpha_s=0.2085$ from the equation of state
in $D_f$ shortens $\tconv$ by a factor of $8.86$, reducing these values to 450 and 30.
The conversion times are then $30.5$ and $23.5$~ms, only about 72 and 4.8 local periods.
The heavier star is no longer close to the slow limit: at its 203~Hz slow-junction frequency, $|Z|=0.18$ and the full response
in Eq.~(\ref{eq:Rexact}) gives $|\mathcal R|=0.162$ ($0.184$ at leading order,
Eq.~(\ref{eq:R})), one sixth of the rapid-junction value.

\section{Interface damping and the limit of the half-space model}
\label{sec:damping}

In $\xi_0$ and $\Delta P_0$, subscript 0 denotes the real slow-junction mode. Set $\Phi(\infty)=0$.
For a nearby mode with the same bulk indices, differentiate
$\xi_0\Delta P-\xi\Delta P_0$ using the radial equations of Sec.~\ref{sec:modes}.
The terms proportional to this combination have coefficient
$-3/r-4\pi r e^{2\Psi}(\varepsilon+P)=-3/r-\Phi'-\Psi'$.
Multiplying by the integrating factor $r^3e^{\Phi+\Psi}$ gives
\begin{equation}
 \frac{\dd}{\dd r}\bigl\{r^3e^{\Phi+\Psi}(\xi_0\Delta P-\xi\Delta P_0)\bigr\}
 =(\omega^2-\omega_{\rm slow}^2)(\varepsilon+P)e^{3\Psi-\Phi}r^4\xi_0\xi .
\end{equation}
The center and surface terms vanish on integration. The inner region contributes
its upper endpoint and the outer region its lower endpoint. At $r_{\rm trans}$
the boundary term is $r_{\rm trans}^3 e^{\Phi_{\rm trans}+\Psi_{\rm trans}}\Delta P_{0,{\rm trans}}[\xi]$.
Equation~(\ref{eq:junction}) then gives, as $\mathcal R\to0$,
\begin{equation}
 K=-\frac{r_{\rm trans}^2e^{\Phi_{\rm trans}}\Delta v\,|\Delta P_{0,{\rm trans}}|^2}{\mu g\,I},\qquad
 I\equiv\int_0^{R_\star}(\varepsilon+P)e^{3\Psi-\Phi}r^4|\xi_0|^2\,\dd r .
\end{equation}
Thus $K<0$ for $\Delta v>0$ except at a pressure node, where $K=0$.
We estimate $K$ by a forward difference from $\mathcal R=0$ to $10^{-3}$.
For the four stars in Table~\ref{tab:main} we obtain
$K/\omega_{\rm slow}^2=-0.33,-0.84,-0.20,-0.69$ in column order.
For comparison, the frequencies in Table~\ref{tab:main} give $-0.31$, $-0.89$, $-0.19$ and $-0.68$ for the full
fractional change of $\omega^2$ between the slow and rapid junctions.
Writing $\omega=\omega_{\rm slow}+\delta\omega$ and retaining first order
in $\mathcal R$ gives $2\omega_{\rm slow}\delta\omega=K\mathcal R$.
We evaluate $\mathcal R$ at $\omega_{\rm loc}=\omega_{\rm slow}e^{-\Phi_{\rm trans}}$.
Using $1/\sqrt{i}=(1-i)/\sqrt{2}$ in Eq.~(\ref{eq:R}) gives
\[
 \delta\omega\simeq\frac{KF_V(1-i)}
 {2\sqrt{2}\,\omega_{\rm slow}\sqrt{\omega_{\rm loc}\tconv}} .
\]
For $K<0$ and $F_V>0$, the imaginary part is positive
[Eq.~(\ref{eq:damping})], corresponding to damping with our $e^{i\omega t_\infty}$ convention.

The local kinetic energy density scales with the square of the velocity amplitude
$e^{\Psi-\Phi}\omega_{\rm slow}r|\xi_0|$.
Including the proper volume and energy redshift gives the weight
$e^{2\Psi-2\Phi}e^\Psi e^\Phi=e^{3\Psi-\Phi}$ in $I$.
The leading interface power per proper area and time is
$s_{\rm int}=\sqrt{\omega_{\rm loc}/8}\,|\Delta P_{0,{\rm trans}}|^2\sum_j e_j(a_{\rm co}-a_j)^2$
[Eqs.~(\ref{eq:jumpwork}) and (\ref{eq:response})]. One factor of $e^{\Phi_{\rm trans}}$ redshifts the energy
lost and another converts the local rate to a rate per unit $t_\infty$.
Since energy scales as the squared amplitude, the amplitude damping time
$2E/(4\pi r_{\rm trans}^2 e^{2\Phi_{\rm trans}}s_{\rm int})$, with mode energy at infinity
$E=2\pi\omega_{\rm slow}^2 I$, agrees with Eq.~(\ref{eq:damping})
to $3\times10^{-4}$ for these stars at $10^6$--$10^9$~K.
In this approximation the two contributions to $1/t_d$ scale as $T^{-1}$ and $T^{-5/6}$
because they are proportional to $\sqrt{D_H}$ and $\sqrt{D_Q}$.
For the four stars in Table~\ref{tab:main}, $t_d$ scales roughly as $T^{0.9}$.

Over $10^5$--$10^9$~K the largest sampled
$|K\mathcal R|/\omega_{\rm slow}^2$ in Fig.~\ref{fig:tconv} at zero
interface resistance is $0.0481$ for the $1.4\,M_\odot$ star at twice the
Seidov jump at $10^5$~K. Here $K/\omega_{\rm slow}^2\simeq-3.08$.
Halving the step used to determine $K$ from $10^{-3}$ to $5\times10^{-4}$
changes this slope by less than $0.1\%$. These are perturbative estimates
at the slow-junction frequency. The growing mode has a different eigenfunction,
as illustrated for the \hyperlink{samestar}{$2.0\,M_\odot$ star} in Sec.~\ref*{sec:stratified}.

For a star stable only under slow conversion the fundamental
$\omega^2(\mathcal R)$ changes sign between $\mathcal R=0$ and 1.
Let $\mathcal R_0$ denote a zero. Neglecting inertia for growth as
$e^{\gamma t}$ gives the formal half-space test
$\mathcal R(-i\gamma)=\mathcal R_0$, with $i\omega_{\rm loc}$ replaced by
$\gamma$ in the diffusion solution. The lengths $\sqrt{D_j/\gamma}$
can then span the star, invalidating the half-space approximation.
We use this test only for comparison with Sec.~\ref{sec:stratified}.

\section{Weak reactions and bulk viscosity}
\label{sec:weak}

\textbf{\textit{Rates.}}---We use equilibrium direct Urca emissivities
$\mathcal E_k$ in $\mathrm{erg\,cm^{-3}\,s^{-1}}$, with
$T_9\equiv T/(10^9\,{\rm K})$ and $n_0=0.16\,{\rm fm^{-3}}$.
Each open nucleonic channel $k=e,\mu$ has
$\mathcal E_k=4.00\times10^{27}(n_e/n_0)^{1/3}
(m_{n,\rm Urca}^*m_{p,\rm Urca}^*/m_n^2)T_9^6$~\cite{Yakovlev2001,Haensel1992}.
Here $m_{i,\rm Urca}^*\equiv(k_{Fi}^2+M^{*2})^{1/2}$ uses the mean-field Dirac mass
$M^*$, independently of the mass adopted in the drag rate.
The Fermi momenta must satisfy $k_{Fn}\le k_{Fp}+k_{Fk}$.
In GM1 the electron and muon channels open above $23.2$ and $43.1\MeVfm$,
respectively. Quark direct Urca is open at the two reference interfaces.
For these bag models we take
$\mathcal E_Q=8.8\times10^{26}\alpha_s(n/n_0)Y_e^{1/3}T_9^6$
\cite{Iwamoto1982,Blaschke2001} with $\alpha_s$ from the equation of state.
In the core integrals we approximate $Y_e$ in this formula by $Y_u-1=Y_e+Y_\mu$,
exact at both reference interfaces. Near the terminal configurations this
increases the cube-root factor at the center by about $0.9\%$ and $1.3\%$,
respectively. These emissivities are order-of-magnitude inputs.
Our baseline calculations assign no quark weak rate to the constant-sound-speed models of
Secs.~\ref{sec:pt} and \ref{sec:modeltests}.

In the rate equations we express $T$ in MeV and convert $\mathcal E_k$ to
$\mathrm{MeV\,fm^{-3}\,s^{-1}}$. Overdots denote local proper-time derivatives.
For imbalance $\eta_k\equiv-\lambda_k$ the rates due to reactions alone are~\cite{Fernandez2005}
\begin{equation}
 n\dot Y_k=\Delta\Gamma_k=\frac{\mathcal E_k}{T}H_D(\eta_k/T),\qquad
 H_D(u)\equiv\frac{714u/\pi^2+420u^3/\pi^4+42u^5/\pi^6}{457}.
\end{equation}
At fixed pressure $\dot{\bm\lambda}=\chi\dot{\bm Y}$.
For $|\eta_k|\ll T$ this gives $n\dot Y_k=-\Upsilon_k\lambda_k$,
$\Upsilon_k=714\mathcal E_k/(457\pi^2 T^2)$, and the relaxation rates are
the eigenvalues of $\chi\mathsf\Upsilon/n$ with
$\mathsf\Upsilon\equiv\mathrm{diag}(\Upsilon_k)$.
For the reference cores there is one reacting species, with $\chi_Q$ and $\mathcal E_Q$.
At $10^7$~K we obtain $1.9\times10^9$ and $5.9\times10^9$~s for the two
mantle relaxation times at $80\MeVfm$ and $(5$--$7)\times10^9$~s
at the two reference quark interfaces. All scale as $T^{-4}$.

At $10^9$~K both nucleonic channels are closed in Fig.~\ref{fig:tconv}(a).
In (b) the shortest mantle relaxation time is about $20$~s at the interface,
so $\omega_{\rm loc}\tau_w>4.7\times10^5$.
To test sensitivity to thermal smearing, we also use the open-channel bag-model rate
with $\alpha_s=1$ at all four quark interfaces. Including both nucleonic and quark reactions
in the local diffusion equations changes $\Delta P_{\rm conv}/\Delta P_{\rm trans}$ by less than
$2.3\times10^{-6}$ in relative terms. The actual quark rate for these cores is unknown.

\textbf{\textit{Amplitude.}}---For the four stars of Table~\ref{tab:main},
even the shortest of these linear relaxation times satisfies
$\omega_{\rm loc}\tau_w\ge10^5$ for $T\le10^9$~K. The imbalance during an oscillation can shorten the relaxation
time~\cite{Fernandez2005,Haensel2002}.
At $10^7$~K, $|\eta_k|$ can exceed $T$ already at
$|\xi_{\rm trans}|\sim10^{-5}$. At finite amplitude we estimate
$1/\tau_w\equiv\max_i|\dot\lambda_i/\lambda_i|$ using the frozen bulk
values $\lambda_i=a_i\Delta P$ and the interface potentials of
Sec.~\ref{sec:muons}. In the fast interdiffusion limit, to leading
order in $Z$, we use $\lambda_e^I=(a_{\rm co}-\kappa_\mu)\Delta P_{\rm trans}$
and $\lambda_\mu^I-\lambda_e^I=(a_\mu-a_e)\Delta P_{\rm trans}$.
At $|\xi_{\rm trans}|=10^{-3}$,
$\omega_{\rm loc}\tau_w=4\times10^4$--$8\times10^7$ for $T\le10^8$~K and
$3\times10^4$--$9\times10^5$ at $10^9$~K.
For $|\eta_k|\gg T$, $\tau_w\propto|\eta_k|^{-4}$. Extrapolating the
linear imbalances at $10^7$~K gives $\omega_{\rm loc}\tau_w=1$ at
$|\xi_{\rm trans}|=1.4\%$--$2.4\%$ for $10\MeVfm$ and
$4.7\%$--$9.3\%$ for $80\MeVfm$. These are indicative scales only.

\textbf{\textit{Bulk viscosity.}}---Even when weak reactions barely change the composition in one cycle,
their cumulative dissipation can dominate the damping. For $\omega_{\rm loc}(r)\tau_w\gg1$, where
$\omega_{\rm loc}(r)=\omega_{\rm slow}e^{-\Phi(r)}$ for the unperturbed mode, the mean proper power density is
$w_{\rm bulk}=\sum_k\mathcal E_k\langle (\eta_k/T) H_D(\eta_k/T)\rangle$,
averaged over a cycle with $\eta_k=-a_k\Delta P_0\cos(\omega_{\rm slow}t_\infty)$
and $t_\infty$ measured at infinity. The linear, cubic and quintic terms
in $H_D$ contribute with the respective cycle averages
$\langle\cos^2\rangle=1/2$, $\langle\cos^4\rangle=3/8$ and
$\langle\cos^6\rangle=5/16$.
Using the mode energy $E$ at infinity and the redshift factors of Sec.~\ref{sec:damping},
we obtain the amplitude damping time by integrating the power over proper volume
\begin{equation}
 t_{\rm bulk}=\frac{2E}{4\pi\int_0^{R_\star} w_{\rm bulk}\,e^{2\Phi+\Psi}r^2\,\dd r}.
\end{equation}
We evaluate the coefficients along the star at uniform local temperature,
omitting modified Urca, reactions in the thin diffusion layers, the crust
and shear viscosity. The quark contribution is negligible because $a_Q$
vanishes for massless quarks and electrons and is small with the electron mass.
At $10\MeVfm$ the entire mantle lies below direct Urca onset.
At small amplitude $H_D(u)\propto u$ and $\mathcal E_k\propto T^6$,
so at fixed mode amplitude $w_{\rm bulk}\propto T^4$ and $t_{\rm bulk}\propto T^{-4}$.
At $80\MeVfm$ we obtain $t_{\rm bulk}=9.2\times10^2\,T_9^{-4}$ and
$3.3\times10^2\,T_9^{-4}$~s at small amplitude for the $2.0\,M_\odot$
and maximum-mass stars, respectively. These equal $t_d$ at
$6.3\times10^8$ and $6.5\times10^8$~K.
For $|\eta_k|\gg T$ both stars give
$t_{\rm bulk}\simeq3.4\,(|\xi_{\rm trans}|/10^{-2})^{-4}$~s.
The crossover occurs at $|\xi_{\rm trans}|=0.7\%$--$1.0\%$ at $10^6$~K,
$0.4\%$--$0.6\%$ at $10^7$~K and $0.2\%$--$0.3\%$ at $10^8$~K.

\section{Stellar models and tidal deformability for Figs.~\ref{fig:tconv} and \ref{fig:growth}}
\label{sec:pt}

\begin{figure}[!htbp]
\centering
\includegraphics[width=\linewidth]{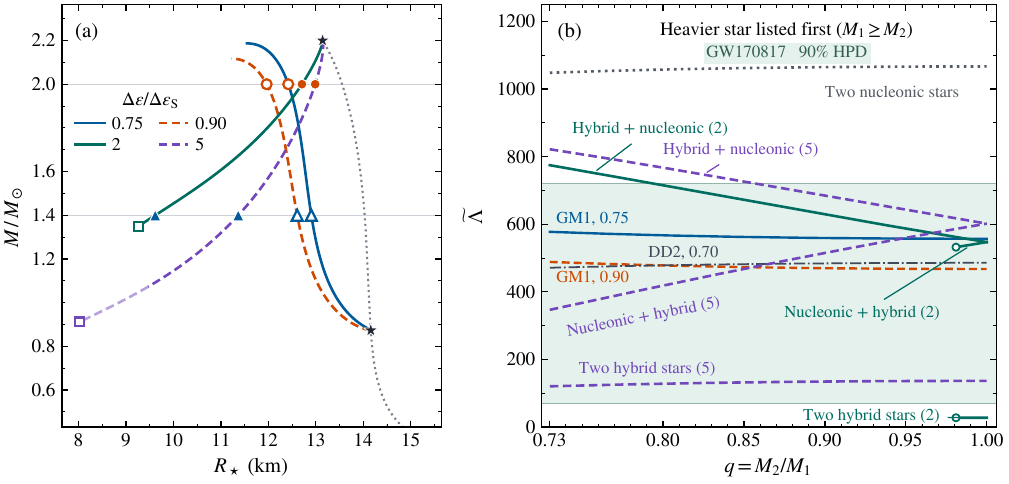}
\caption{Stellar structure and equilibrium tides for the models of Fig.~\ref{fig:tconv}.
(a) Star symbols mark core onset on the nucleonic sequence (gray dotted line).
The two sequences of Fig.~\ref{fig:tconv}(a) end at maximum mass. Those of Fig.~\ref{fig:tconv}(b) descend
to slow-mode neutrality (squares). The lighter segment assumes the quark phase persists
beyond the GM1 table. Triangles and circles mark $1.4$ and $2.0\,M_\odot$,
open for Fig.~\ref{fig:tconv}(a) and filled for Fig.~\ref{fig:tconv}(b).
(b) Binary tides with the heavier star listed first. The GM1 curves labeled 0.75 and 0.90
and the DD2 comparison (0.70) describe two hybrid stars.
For the large jumps we show all available branch combinations. Numbers denote
$\Delta\varepsilon/\Delta\varepsilon_{\rm S}$ in both panels.
Open circles in (b) mark the secondary's slow-neutral limit. Shading shows the GW170817
low-spin 90\% marginal highest posterior density interval for $\widetilde\Lambda$.}
\label{fig:mrtides}
\end{figure}

\textbf{\textit{GM1 sequences.}}---Figure~\ref{fig:mrtides}(a) locates the eight stars of Fig.~\ref{fig:tconv}
on their mass--radius curves. For each of the four sequences
the equilibrium Gibbs energies cross only at $P_{\rm trans}$ within the GM1 table,
which covers the centers of all eight stars. In Fig.~\ref{fig:tconv}(a) the jumps $0.75$ and $0.90$ in Seidov units give
maximum masses of $2.187$ and $2.117\,M_\odot$, respectively.
At $10^7$~K the larger jump reduces $g^2\tconv$ by $23\%$.
It also increases $g$ by $8\%$ at $1.4\,M_\odot$ and $10\%$ at $2.0\,M_\odot$,
further shortening $\tconv$.

In Fig.~\ref{fig:tconv}(b), increasing the jump from twice to five times the Seidov value
at $10^7$~K increases the driving term $\nu$ in Eq.~(\ref{eq:psi3}) by $31\%$
as $\Delta v$ grows. The quark coefficient $e_Q$ rises by $49\%$ and
$\bm r_\ell^T\mathsf M^{-1}\bm r_\ell$ falls by $20\%$.
Together these changes reduce $g^2\tconv$ by $63\%$, so conversion speeds up
even at $1.4\,M_\odot$, where $g$ decreases.

For $c_s^2=1/2$
the coefficient $\partial\varepsilon_q/\partial\mathcal K$ in Eq.~(\ref{eq:css}) varies
with density (see Sec.~\ref{sec:third} for the bag limit).
At the interfaces $k_{Fd}-k_{Fu}-k_{Fe}$ is $0.31$ and $1.78$~MeV in Fig.~\ref{fig:tconv}(a)
and $17.5$ and $46.6$~MeV in (b), in order of increasing jump.
These positive values preclude direct Urca locally in the Fermi-surface approximation.
In (a) the channel opens at least $330$~m inside the core, well beyond the
quark diffusion layer ($<13$~m at $10^5$--$10^9$~K).
We omit quark reactions except in the sensitivity test of Sec.~\ref{sec:weak}. With the oscillation indices of Sec.~\ref{sec:modes}, the
terminal pressures in Fig.~\ref{fig:growth} are $P_c^{\rm term}=2221.1$ and $5057.9\MeVfm$. For the larger jump, $x>0.4871$
takes $P_c$ beyond the GM1 table ($2558.0\MeVfm$). We assume that the quark phase
persists there. The mantle requires no extrapolation.

\textbf{\textit{Tidal deformability.}}---Figure~\ref{fig:mrtides}(b) shows the equilibrium binary
tidal deformability $\widetilde\Lambda$ computed with finite-pressure interface matching~\cite{Hinderer2008,TakatsyKovacs2020}
at chirp mass $1.186\,M_\odot$ and $0.73\le q\equiv M_2/M_1\le1$.
We compare with the GW170817 low-spin 90\% highest posterior density interval
70--720~\cite{GW170817Properties} for $\widetilde\Lambda$ alone, without imposing a joint constraint on $q$ and $\widetilde\Lambda$.
For Fig.~\ref{fig:tconv}(a) both components are hybrid stars throughout this mass-ratio range.
The two jumps give 557--578 and 468--489, respectively, both within the interval.
The DD2 comparison with $P_{\rm trans}=10\MeVfm$, $c_s^2=1/2$ and
$\Delta\varepsilon=0.70\,\Delta\varepsilon_{\rm S}$ gives 471--486.
At 1.4 and $2.0\,M_\odot$ this model gives $|\mathcal R|<1.4\times10^{-3}$
from $10^6$ to $10^8$~K.

For Fig.~\ref{fig:tconv}(b) two nucleonic stars give 1048--1067 for either jump, above the interval.
Two hybrid stars give 27.6--27.7 at $2\Delta\varepsilon_{\rm S}$, below it, and 121--137 at $5\Delta\varepsilon_{\rm S}$, within it.
If only the heavier star is hybrid, the binary enters the interval at $q\simeq0.794$ and $0.858$,
respectively. If only the lighter star is hybrid, the binary lies within the interval wherever that branch is available.
At $2\Delta\varepsilon_{\rm S}$ a hybrid secondary requires $q\gtrsim0.981$
because the slow mode becomes neutral at $1.3494\,M_\odot$. These comparisons assume the
specified branches are populated.

\textbf{\textit{Amplitude and muons.}}---At the two interfaces of Fig.~\ref{fig:tconv}(b) the quark electron
chemical potential lies only $m_\mu-\mu_e^Q=0.652$ and
$0.287$~MeV below the muon mass, so a small compression admits muons to the quark phase
and changes the interface conditions. The smaller gap is $33\,k_BT$ at $10^8$~K and only
$3.3\,k_BT$ at $10^9$~K. We use a sharp threshold.
At $10^7$~K Eq.~(\ref{eq:gate}) gives compression thresholds for muon entry
$\Delta P_{\rm trans}/P_{\rm trans}\simeq7.9\times10^{-4}$ and $2.6\times10^{-4}$.
The displacement at which an oscillation reaches them depends on the eigenfunction.
For the $1.4$ and $2.0\,M_\odot$ stars, in that order, the slow-junction
eigenfunctions give $|\Delta P_{\mathrm{trans}}|/(P_{\mathrm{trans}}|\xi_{\mathrm{trans}}|)=5.46$
and 14.45 for twice the Seidov jump, and 20.01 and 28.35 for five times the jump.
The corresponding displacement amplitudes are $1.44\times10^{-4}$ and $5.45\times10^{-5}$, and
$1.30\times10^{-5}$ and $9.19\times10^{-6}$.
The linear oscillation results of Fig.~\ref{fig:tconv}(b) therefore hold only below
$|\xi_{\rm trans}|\sim10^{-5}$--$10^{-4}$.
In the high-frequency limit these sharp thresholds vary by less than $0.4\%$
over the 61 temperatures sampled from $10^5$ to $10^9$~K.

At $10^9$~K the Fermi--Dirac distribution at the cold interface value of $\mu_e^Q$
gives $n_\mu^Q/n_e^Q=3.14\times10^{-6}$ even for the smaller gap.
To test the effect of mobile thermal muons, we allow equilibrated muon transfer
and add electron--muon counterflow in $Q$ at fixed total flavor mobility.
We take its mobility to be $(T\tau_\mu^Q/m_\mu)(\partial n_\mu^Q/\partial\mu_\mu^Q)_T$.
Varying the trial collision time $\tau_\mu^Q$ over $0\le\omega_{\rm loc}\tau_\mu^Q\le0.01$
changes $\tconv$ by less than $0.85\%$ in this local model.

\section{Secular modes of the stratified star}
\label{sec:stratified}

\textbf{\textit{Finite storage.}}---To see why the half-space test of Sec.~\ref{sec:damping}
can fail, consider a layer of thickness $d$ with constant diffusivity $D$
and mobility $\mathcal L$. For a perturbation proportional to $e^{\gamma t}$,
fix $\theta(0)$ at the interface and impose zero flux at the far end.
Solving $D\,\partial_z^2\theta=\gamma\theta$ with $\partial_z\theta(d)=0$ gives
\[
 k=\sqrt{\gamma/D},\qquad
 \theta(z)=\theta(0)\frac{\cosh[k(d-z)]}{\cosh(kd)},\qquad
 J(0)=-\mathcal L\partial_z\theta(0)=\mathcal L k\tanh(kd)\,\theta(0).
\]
For $kd\gg1$ we recover the half-space flux of Eq.~(\ref{eq:flux}) with
$i\omega_{\rm loc}=\gamma$. For $kd\ll1$ the stored column
$J(0)/\gamma$ approaches $(\mathcal L/D)d\,\theta(0)$.
The entire layer then participates, and its thickness sets the storage capacity.
In a star the shell area, composition and pressure perturbation also vary with radius.

\textbf{\textit{Storage and transport.}}---For growth as $e^{\gamma t}$ we set
$\Phi(r_{\rm trans})=0$ and measure $\gamma$ per unit proper time at
the interface. At radius $r$, local proper time and radial distance
satisfy $\dd\tau=e^\Phi\dd t$ and $\dd\ell=e^\Psi\dd r$.
In each phase the transport vectors include only the locally mobile lepton species.
In a fluid element with Lagrangian pressure perturbation $\Delta P$,
the changes $\bm y$ in the mobile lepton fractions give
\[
 \bm\lambda=\bm a\Delta P+\chi\bm y,\qquad
 n\bm y=\mathsf C(\bm\lambda-\bm a\Delta P),\qquad
 \mathsf C\equiv n\chi^{-1}.
\]
Diffusion is driven by the negative gradient of the redshifted
potentials, expressed in local units. For fluxes positive toward increasing
$r$ in both phases, the constitutive law is
\[
 \bm J=-\mathsf L e^{-\Phi}\partial_\ell(e^\Phi\bm\lambda)
 =-\mathsf L e^{-\Phi-\Psi}(e^\Phi\bm\lambda)' .
\]
A comoving shell has background proper volume $r^2e^\Psi\dd r$ per unit
solid angle. Its change in lepton content per unit background volume is $n\bm y$,
since the number of baryons in the shell is fixed. The outward current
per unit solid angle and unit interface time is $e^\Phi r^2\bm J$.
The local reaction rate per unit volume is $-\mathsf\Upsilon\bm\lambda$
per unit $\tau$, whereas the storage term already uses $t$. Thus
\[
 r^2e^\Psi\gamma n\bm y
 =-(e^\Phi r^2\bm J)'-r^2e^{\Phi+\Psi}\mathsf\Upsilon\bm\lambda .
\]
These are the two lines of Eq.~(\ref{eq:endflux}) in
Appendix~\ref{app:growthmethod}. Even with weak reactions frozen,
the storage term remains.

\textbf{\textit{Mechanical response.}}---With $\Phi(r_{\rm trans})=0$, the time dependence
$e^{i\omega t}=e^{\gamma t}$ gives $\omega=-i\gamma$. Hence $\omega^2e^{-2\Phi}$ in
Eq.~(\ref{eq:radialdP}) becomes $-\gamma^2e^{-2\Phi}$. For $\gamma^2$ negligible compared with
the squared dynamical frequencies we drop this inertial term while retaining $\gamma$ in transport
and conversion. Its effect on the rates is given below. Radial baryon conservation and $\Phi'=-P'/(\varepsilon+P)$ give
\[
 \frac{\Delta n}{n}=-\frac{e^\Phi}{r^2}(r^3e^{-\Phi}\xi)'
 =-r\xi'-\left(3+\frac{rP'}{\varepsilon+P}\right)\xi .
\]
At fixed pressure the volume per baryon changes by $\bm a^T\bm y$.
Since $v=1/n$, adding compression with the fixed-composition index
$\Gamma$ gives $\Delta n/n=\Delta P/(\Gamma P)-n\bm a^T\bm y$.
Equating the two expressions yields
\begin{subequations}
\begin{equation}
\xi'=-\Bigl(\frac{3}{r}+\frac{P'}{P+\varepsilon}\Bigr)\xi-\frac{\Delta P}{r\Gamma P}
+\frac{1}{r}\,\bm a^{T}\mathsf{C}\,(\bm\lambda-\bm a\,\Delta P).
\label{eq:stratxi}
\end{equation}
The equation for $\Delta P'$ is Eq.~(\ref{eq:radialdP}) without the inertial term. In beta equilibrium at zero temperature
the lepton potentials vanish, so the Lagrangian energy-density
perturbation is $(\varepsilon+P)\Delta n/n$ to first order.
The coefficients of Secs.~\ref{sec:linear}--\ref{sec:transport} are evaluated
in beta equilibrium at the local pressure and, by default, a uniform local temperature.
We follow both mantle fluxes where muons are present ($P>2.36\MeVfm$ in GM1)
and only electron flux elsewhere, including in the core where any muons are comoving.

\textbf{\textit{Matching and boundary conditions.}}---Unless specified, both exchanges
equilibrate at the interface, so $\mu_B$ and $\lambda_e$ are continuous.
As in Sec.~\ref{sec:muons}, there are no core muons at the boundary.
Using $\dd\mu_B=v\,\dd P-\sum_iY_i\,\dd\lambda_i$ on both sides gives
\[
 0=\Delta v\,p-\bm r_\ell^T\bm\lambda^I,\qquad
 p=\Delta P_{\rm trans}-\Delta P_{\rm conv},\qquad
 \bm r_\ell\equiv(Y_e^H-Y_e^Q,Y_\mu^H)^T .
\]
The baryon flux from $H$ to $Q$ is $J_B=\gamma N_{\rm conv}$. Positive
radial diffusion carries electrons away from the boundary in $H$ and
toward it in $Q$. With no surface storage, the net flux away from the
boundary must equal the lepton release,
\[
 (J_e^H-J_e^Q,J_\mu^H)^T=J_B\bm r_\ell
 =\gamma\,\frac{\Delta P_{\rm conv}}{\mu g}\bm r_\ell .
\]
Together these relations give Eq.~(\ref{eq:endinterface}).
The pressure balance in Eq.~(\ref{eq:jumpP}) still gives $[\Delta P]=0$.
Here Eq.~(\ref{eq:stratxi}) already includes the volume change due to
composition throughout each phase. Only the conversion volume contributes
to the displacement jump at the sharp boundary,
\[
 e^{\Psi_{\rm trans}}r_{\rm trans}[\xi]=-\Delta v N_{\rm conv},
 \qquad [\xi]=\Delta P_{\rm conv}\left[\frac{1}{rP'}\right].
\]
To recover the jump between the extrapolated bulk solutions, take the thin-layer
limit with weak reactions frozen. Hold the background coefficients fixed on
each side and subtract the smooth compression. Integrating the last term of
Eq.~(\ref{eq:stratxi}) outward across both layers adds their stored volumes.
Indeed, $\mathsf C(\bm\lambda-\bm a\Delta P)=n\bm y$ and
$\bm q_j\equiv\int_0^\infty n_j\bm y_j\,\dd z$ with $z$ measured into each phase.
On the core side the reversed integration limits cancel the sign of
$\dd z=-e^{\Psi_{\rm trans}}\dd r$. Thus
\begin{equation}
 e^{\Psi_{\rm trans}}r_{\rm trans}[\xi]_{\rm eff}
 =e^{\Psi_{\rm trans}}r_{\rm trans}[\xi]_{\rm sharp}
 +\sum_{j=H,Q}\bm a_j^T\bm q_j
 =-\Delta v N_{\rm conv}+\sum_{j=H,Q}\bm a_j^T\bm q_j=\delta V .
 \label{eq:thinmatch}
\end{equation}
\end{subequations}
Equation~(\ref{eq:thinmatch}) reproduces Eq.~(\ref{eq:jumpxi}).
Imposing that effective jump at the sharp boundary while retaining the storage
term in Eq.~(\ref{eq:stratxi}) would count the stored leptons twice.

At the center the fluxes vanish and regularity requires
$3\xi+\Delta P/(\Gamma P)-\bm a^{T}\mathsf{C}\,(\bm\lambda-\bm a\,\Delta P)=0$.
At the mantle muon threshold $J_\mu=0$, and $\xi$, $\Delta P$,
$\lambda_e$ and $J_e$ are continuous.
$J_e=0$ at the lower end of the fixed-composition table, $P_{\rm out}=0.239\MeVfm$
for GM1, $0.221\MeVfm$ for DD2 and $0.189\MeVfm$ for TM1e. The crust retains its composition and polytropic index,
and $\Delta P=0$ at the surface.

\textbf{\textit{Static limit.}}---Freeze weak reactions and first keep $\gamma\ne0$.
Integrate Eq.~(\ref{eq:endflux}) separately in each phase. The outer and
central fluxes vanish, and $e^{\Phi_{\rm trans}}=1$. Summing the integrals
and using Eq.~(\ref{eq:endinterface}) gives
\[
 \gamma\int e^\Psi r^2 n y_k\,\dd r
 =r_{\rm trans}^2(J_k^H-J_k^Q)
 =\gamma r_{\rm trans}^2 N_{\rm conv}(\bm r_\ell)_k ,
\]
where $J_\mu^Q=0$ at the boundary. Divide by $\gamma$ before taking
$\gamma\to0$. For bounded perturbations the fluxes then vanish and the
redshifted potentials become uniform in each connected diffusion region.
The integrated constraints survive in the form
\begin{equation}
\int e^{\Psi}r^{2}\,\bigl[\mathsf{C}\,(\bm\lambda-\bm a\,\Delta P)\bigr]_k\,\dd r
=r_{\mathrm{trans}}^{2}\,\frac{\Delta P_{\mathrm{conv}}}{\mu g}\,(\bm r_\ell)_k,\qquad k=e,\mu,
\label{eq:stratcons}
\end{equation}
over each species' diffusion region. These balances and the Clapeyron relation fix
the two constants and $\Delta P_{\mathrm{conv}}$ independently of the positive-definite
mobility matrices at fixed channels and diffusion regions. With $\xi(0)=1$ we track the sign of $\Delta P(R_\star)$ from the stable
low-density branch. We denote by $P_c^*$ a central pressure at which this residual
vanishes in the static limit. A sign
change across a pole of the normalized solution would not suffice.

\textbf{\textit{Reality of the quasistatic rates.}}---Freeze weak reactions, assume no surface storage
and allow the instantaneous resistance $\mathsf R_I$ of Sec.~\ref{sec:muons}.
Write $\bm s\equiv n\bm y$ and $\widehat{\bm\lambda}\equiv e^\Phi\bm\lambda$.
With stellar fluxes positive outward, the fluxes into $H$ and $Q$ are $\bm J_H$ and $-J_e^Q$.
The balances and exchange force law of Sec.~\ref{sec:muons} thus give
\[
 \begin{pmatrix}\bm J_H\\-J_e^Q\end{pmatrix}_{\rm trans}=\gamma\mathsf U\bm u,\qquad
 \mathsf U^T\bm\ell=\Delta v\,\bm e_1(\Delta P_{\rm trans}-\mu gN_{\rm conv})-\gamma\mathsf R_I\bm u .
\]
Multiply the adjoint of the conservation equation in Eq.~(\ref{eq:endflux})
by $\widehat{\bm\lambda}$ and integrate by parts. At the center and outer edge the flux
vanishes. At the muon threshold the electron terms cancel and the muon flux vanishes.
The core contributes its upper endpoint and the mantle its lower endpoint.
With $p=\Delta P_{\rm trans}-\mu g N_{\rm conv}$ their sum is
\[
 -r_{\rm trans}^2\gamma^*\bm u^\dagger\mathsf U^T\bm\ell
 =-r_{\rm trans}^2\gamma^*\Delta v\,N_{\rm conv}^*p
 +r_{\rm trans}^2|\gamma|^2\bm u^\dagger\mathsf R_I\bm u .
\]
Using the flux law in the remaining integral gives $\gamma^*\mathcal H+\mathcal D=0$, with
\begin{align*}
 \mathcal H&\equiv\int r^2e^\Psi\bm s^\dagger\widehat{\bm\lambda}\,\dd r
 -r_{\rm trans}^2\Delta v\,N_{\rm conv}^*(\Delta P_{\rm trans}-\mu gN_{\rm conv}),\\
 \mathcal D&\equiv\int r^2e^{-\Psi}(\widehat{\bm\lambda}')^\dagger\mathsf L\widehat{\bm\lambda}'\,\dd r
 +|\gamma|^2 r_{\rm trans}^2\bm u^\dagger\mathsf R_I\bm u\ge0 .
\end{align*}
To see that $\mathcal H$ is real, put $W\equiv r^3e^{\Phi+\Psi}(\xi^*\Delta P-\Delta P^*\xi)$.
The zero-frequency mechanical equations with Eq.~(\ref{eq:stratxi}) and
$\Phi'+\Psi'=4\pi r(\varepsilon+P)e^{2\Psi}$ give
\[
 W'=r^2e^{\Phi+\Psi}(\bm s^\dagger\bm a\,\Delta P-\Delta P^*\bm a^T\bm s).
\]
Since $\bm\lambda=\mathsf C^{-1}\bm s+\bm a\,\Delta P$ with $\mathsf C$ real symmetric,
the integral of $W'$ is the difference between the bulk term of $\mathcal H$ and its conjugate.
At the center and surface $W=0$. The jump
$[\xi]=-\Delta v N_{\rm conv}/(r_{\rm trans} e^{\Psi_{\rm trans}})$ gives
$-[W]=r_{\rm trans}^2\Delta v(N_{\rm conv}^*\Delta P_{\rm trans}-\Delta P_{\rm trans}^*N_{\rm conv})$,
which cancels the interface contribution to $\mathcal H-\mathcal H^*$.
Thus $\mathcal H$ is real. For every dissipative mode ($\mathcal D>0$),
$\gamma=-\mathcal D/\mathcal H$ is real. Dissipation damps a mode with
$\mathcal H>0$ and drives growth when $\mathcal H<0$.
This identity alone gives no mode count and assumes negligible fluid inertia.

\textbf{\textit{Secular instability near core onset.}}---Can lepton conservation prevent secular instability
near core onset for a density jump above the Seidov threshold~\cite{Seidov1971}?
Consider an existing two-flavor core of radius $a\equiv r_{\rm trans}>0$ with fixed
$\Delta\varepsilon\equiv\varepsilon_Q-\varepsilon_H>0$.
Both exchanges equilibrate locally, weak reactions are frozen and we neglect
surface tension and surface storage.
Take $a\to0^+$ after linearizing at each $a$. This continuum limit describes motion of a preexisting interface.
The mantle must provide a diffusion region of nonvanishing volume for each released lepton.
Here $Y_\mu^H>0$ and $Y_\mu^Q=0$ at the interface.
Assume smooth one-sided equations of state with positive finite stiffnesses and smooth,
positive-definite mobilities near the interface. We set $\Phi(a)=0$ as in Appendix~\ref{app:growthmethod},
so $\gamma$ is local to the interface.

For real trial fields write $N\equiv N_{\rm conv}$, $\dd V\equiv e^\Psi r^2\dd r$ per unit solid angle,
and $\bm I\equiv e^\Phi r^2\bm J/\gamma$, continued to zero rate by the balance law.
The independent fields $\xi$ and $\bm I$ obey
\[
 \frac{\Delta n}{n}=-\frac{e^\Phi}{r^2}(r^3e^{-\Phi}\xi)',\qquad
 a e^{\Psi_{\rm trans}}[\xi]=-\Delta v N,\qquad
 \bm I'=-r^2e^\Psi\bm s,\qquad [\bm I]=a^2N\bm r_\ell .
\]
Impose the preceding regularity and no-flux conditions. Extend absent components by zero
in jumps and invert transport matrices only on the mobile species.
Let $X$ denote the coefficient of $\xi$ at $\omega=0$ in Eq.~(\ref{eq:radialdP}).
Retaining radial inertia, define the quadratic form
\begin{equation}
\begin{aligned}
 \mathcal Q_\gamma & \equiv\mathcal W+\gamma\mathcal B+\gamma^2\mathcal T,\\
 \mathcal W&\equiv\int e^\Phi\big[\Gamma P(\Delta n/n+\bm a^T\bm s)^2+
 \bm s^T\mathsf C^{-1}\bm s-rX\xi^2\big]\dd V
 +a^2\mu g\Delta v N^2,\\
 \mathcal B&\equiv\int\frac{e^\Psi}{r^2}\bm I^T\mathsf L^{-1}\bm I\,\dd r,\qquad
 \mathcal T\equiv\int e^{3\Psi-\Phi}(\varepsilon+P)r^4\xi^2\,\dd r .
\end{aligned}
\label{eq:coreform}
\end{equation}

In $\delta\mathcal Q_\gamma/2$ the coefficient of $\delta(\Delta n/n)$ under $e^\Phi\dd V$ is
$\Delta P=\Gamma P(\Delta n/n+\bm a^T\bm s)$, and that of $\delta\bm s$ is $\bm\lambda$.
Integrating by parts in $\xi$ and $\bm I$ gives Eqs.~(\ref{eq:radialdP}) and~(\ref{eq:endflux})
with $\omega^2=-\gamma^2$, continuity of $\Delta P$ and $\lambda_e$, and the surface condition.
The boundary coefficient of $\delta N$ is $a^2(\bm r_\ell^T\bm\lambda^I-\Delta v\,p)$.
Its vanishing gives Eq.~(\ref{eq:endinterface}). For a real mode $\mathcal D=\gamma^2\mathcal B$.

Choose a smooth cutoff $q(r)$ equal to one up to a fixed $b>a$ and zero beyond $2b$,
with both leptons mobile for $a<r<2b$. Take zero perturbations in the core and in the mantle set
\begin{equation}
 \xi_*\equiv-\frac{a^2\Delta v N}{r^3}e^{\Phi-\Psi_{\rm trans}}q,\qquad
 \bm I_*\equiv a^2 N\bm r_\ell q,\qquad
 \bm s_*=-a^2N\bm r_\ell\, e^{-\Psi}q'/r^2 .
 \label{eq:coretrial}
\end{equation}
This trial field obeys both jumps and Eq.~(\ref{eq:stratcons}).
Only the shell $b<r<2b$ stores leptons or undergoes compression.
The two positive volume terms in $\mathcal W$ therefore cost $O(a^4N^2)$.
The mechanical terms are of order $a^3N^2$, as in the relativistic variational derivation
of the Seidov criterion~\cite{Yudin2017}.

The excess core mass contributes at leading order even in the mantle.
Write $h_j\equiv\varepsilon_j+P_{\rm trans}$, with $\varepsilon_H=\varepsilon_{\rm trans}$.
Restoring Newton's constant $G$ in Sec.~\ref{sec:modes} gives, for $a\le r\le b$,
\[
 m(r)=\frac{4\pi}{3}(\varepsilon_H r^3+\Delta\varepsilon\,a^3)+O(r^5),\quad
 X=\frac{4\pi G h_H}{3}\left[(4\varepsilon_H+6P_{\rm trans})r+
 4\Delta\varepsilon\,a^3/r^2\right]+O(r^3).
\]
Both $\int_a^b r^{-2}\dd r$ and $4a^3\int_a^b r^{-5}\dd r$ have leading term $1/a$.
Thus the gravitational term in Eq.~(\ref{eq:coreform}), divided by $a^3N^2$, tends to
$-(4\pi G/3)h_H(\Delta v)^2(4\varepsilon_H+6P_{\rm trans}+\Delta\varepsilon)$.
The surface contribution tends to $\kappa_*\equiv\lim_{a\to0^+}\mu g\Delta v/a
=(4\pi G/3)\mu\Delta v(\varepsilon_Q+3P_{\rm trans})$.
With $h_H\Delta v/\mu=\Delta\varepsilon/h_Q$, their sum is $-\kappa_* F_*$, where
\begin{equation}
 F_*\equiv\frac{2h_H(\Delta\varepsilon-\Delta\varepsilon_{\rm S})}
 {h_Q(\varepsilon_Q+3P_{\rm trans})}.
 \label{eq:coreSeidov}
\end{equation}
For a fixed supercritical jump, Eq.~(\ref{eq:coreSeidov}) gives $F_*>0$.
The mechanical energy gain therefore outweighs the cost of lepton storage for sufficiently small $a$.

The same $1/a$ integral in $\mathcal B$ and $\mathcal T$ gives
$\mathcal B/(a^3N^2)\to\bm r_\ell^T\mathsf L_H^{-1}\bm r_\ell$ and
$\mathcal T/(a^3N^2)\to h_H(\Delta v)^2$ for Eq.~(\ref{eq:coretrial}), with
$\mathsf L_H$ evaluated just outside the core.

To control the adjustment of the rest of the star, assume that at $N=0$,
\begin{equation}
 \mathcal W[u_0]\ge c_0\|u_0\|^2,\qquad c_0>0\ \text{independent of }a .
 \label{eq:coregap}
\end{equation}
Here $u_0\equiv(\xi_0,\bm I_0)$ is any admissible perturbation with no net conversion and $\|u_0\|^2$ is the sum of the two positive volume terms in Eq.~(\ref{eq:coreform}).
This sufficient condition excludes instabilities without net conversion and
allows us to isolate a unique growing mode near core onset.
Stability at fixed composition alone would not suffice.
Indeed, minimizing the local energy over $\bm s$ at fixed compression replaces $\Gamma P$
by $[(\Gamma P)^{-1}+\bm a^T\mathsf C\bm a]^{-1}$.
As a check, for both sequences of Fig.~\ref{fig:growth} at $x=10^{-6},10^{-7},\ldots,10^{-11}$,
the regular zero-frequency solution with this relaxed modulus and $N=0$ has no displacement node
and gives $\Delta P(R_\star)<0$ for $\xi(0)=1$, even with the modulus reduced by $1\%$.
These finite checks support the assumption without proving uniformity in $a$.

Any trial field at fixed $N$ differs from Eq.~(\ref{eq:coretrial}) by such a perturbation $u_0$.
Both $\xi_0$ and $\bm I_0$ are continuous across the interface.
Integrating their constraints from the center and using Cauchy--Schwarz gives
$|\xi_0|\le C r^{-3/2}\|u_0\|$ and $|\bm I_0|\le C r^{3/2}\|u_0\|$ for $r\le2b$,
where $C$ is independent of $a$. The cross terms with Eq.~(\ref{eq:coretrial}) are bounded by
$C a^2|N|\|u_0\|$ for bounded $\gamma\ge0$, since
the only potentially singular integrals are bounded by a multiple of $\int_a^{2b}r^{-1/2}\dd r$.
For fixed $a>0$ and $\gamma\ge0$, Eq.~(\ref{eq:coregap}) gives
$\mathcal Q_\gamma[u_0]\ge c_0\|u_0\|^2$ on the $N=0$ subspace.
The cross term is therefore continuous in the norm $\mathcal Q_\gamma^{1/2}$.
On completing this subspace in that norm, the Riesz representation theorem gives
a unique minimizer at fixed $N$.
All positive rates give equivalent norms since $\mathcal W$, $\mathcal B$ and $\mathcal T$
are nonnegative on these variations.
Completing the square using Eq.~(\ref{eq:coregap}) gives $\|u_0\|=O(a^2|N|)$ at the minimum
and bounds the decrease from the trial value by $O(a^4N^2)$. Hence
\begin{equation}
 \frac{\min_{N\ {\rm fixed}}\mathcal Q_\gamma}{a^3N^2}
 =-\kappa_*F_*+\gamma\,\bm r_\ell^T\mathsf L_H^{-1}\bm r_\ell
 +\gamma^2 h_H(\Delta v)^2+O(a).
 \label{eq:coregrowth}
\end{equation}
The minimum at fixed $N\ne0$ scales as $N^2$, so a zero gives stationarity also in $N$.
As a function of $\gamma^2>0$ it is continuous by concavity (an infimum of concave functions).
Comparison at the larger rate's minimizer gives strict increase since the jump requires $\mathcal T>0$.
Strict increase persists without inertia because $N\ne0$ implies
$[\bm I]=a^2N\bm r_\ell\ne0$ and hence $\mathcal B>0$.
For a fixed $\Delta\varepsilon>\Delta\varepsilon_{\rm S}$, Eq.~(\ref{eq:coregrowth})
has opposite signs at two fixed positive rates bracketing the limiting root, for all sufficiently small $a$.
The root is unique among positive real rates. By Eq.~(\ref{eq:coregap}), any growing solution
at such a rate must minimize at fixed $N$ and cannot have $N=0$.
At the Seidov threshold higher orders decide stability.
This local argument does not count modes along an entire branch or apply to neutron exchange alone.
It does not preclude secular growth at finite core radii for subcritical jumps (Sec.~\ref{sec:third}).

With zero interface resistance, the limiting rate is the positive root of the quadratic in
Eq.~(\ref{eq:coregrowth}). When $4h_H(\Delta v)^2\kappa_*F_*\ll
(\bm r_\ell^T\mathsf L_H^{-1}\bm r_\ell)^2$, inertia is negligible and the quasistatic limit gives
\begin{equation}
 \gamma_*=
 \frac{\kappa_*F_*}{\bm r_\ell^T\mathsf L_H^{-1}\bm r_\ell}.
 \label{eq:corerate}
\end{equation}
Only mantle transport enters at leading order. In the core $\bm I=\bm I_0$,
so the bound on $\bm I_0$ gives $\mathcal B_Q=O(a^6N^2)$ for the core contribution.
Thus the sensitivity in Eq.~(\ref{eq:growthalpha}) tends to zero.
For both models at $10^7$~K the ratio in the inertia test is below
$7\times10^{-19}$. Equation~(\ref{eq:corerate}) gives local e-folding times of $76.96$ and $27.79$~h
for twice and five times the Seidov jump in Fig.~\ref{fig:growth}, respectively.
At $x=10^{-11}$ the stellar solutions with inertia and the same transport inputs agree within
$0.01\%$ (doubling the mesh resolution changes the rates by less than $0.002\%$).
This tests the continuum limit well below the range plotted in Fig.~\ref{fig:growth}.

\textbf{\textit{Numerical solution.}}---We discretize the equations by a second-order box scheme
on a mesh refined toward the interface. With $\xi(0)=1$ we scan for sign changes
of $\Delta P(R_\star)$ at ten rates per decade from $10^{-20}$ to
$10^{2}\,\mathrm{s}^{-1}$. We verify roots in the homogeneous problem with
$\Delta P(R_\star)=0$ in place of the normalization. The scan can miss roots between
samples. With the direct Urca sinks of Sec.~\ref{sec:weak} we place nodes
at the thresholds and use spacings there and at the interface no larger than one
fifth of the local reaction--diffusion length.
We reject reacting solutions with scaled linear residuals of $10^{-8}$ or more.

\textbf{\textit{Growth along the two sequences of Fig.~\ref{fig:tconv}(b).}}---For Fig.~\ref{fig:growth}
both transfers equilibrate locally and weak reactions are frozen.
We sample 46 common values of $x$ from $0.0005$ to $0.95$, the four central pressures
of Fig.~\ref{fig:tconv}(b) and the GM1 table limit for the larger jump, 97 configurations in all.
We do not extrapolate this scan to either endpoint. Equation~(\ref{eq:coregrowth})
gives an independent result near core onset.
The scan finds one positive real root for each configuration.
The growth is quasistatic throughout: $\gamma/\omega_{\rm loc}<1.2\times10^{-5}$,
where $\omega_{\rm loc}$ is the local angular frequency of the slow-junction fundamental.

To measure what the quasistatic treatment omits we restore the inertial term,
replacing $\omega^2$ in Eq.~(\ref{eq:radialdP}) by $-\gamma^2$
with the redshift normalized at the interface and $\gamma$ taken from the quasistatic root.
Inertia slows the growth, since the fluid must also be accelerated.
The effect is negligible wherever $\gamma$ lies far below the dynamical frequencies.
At 12 values of $x$ from $10^{-5}$ to $0.95$ on each sequence, the rates fall by relative amounts that
increase with $x$ from $4\times10^{-20}$ to $3\times10^{-10}$.
It becomes appreciable only close to slow-junction neutrality, where the slow-mode frequency itself vanishes:
the decrease reaches $7\times10^{-7}$ at $x=0.99$ and
$1.3\%$ and $1.7\%$ at $x=0.999$ for twice and five times the Seidov jump.

\textbf{\textit{Sensitivity of the growth time to quark transport.}}---The fraction of the mode's dissipation
in the quark core determines the sensitivity of $1/\gamma$ to $\alpha_s$.
We keep the stellar background, thermodynamic derivatives and temperature fixed.
As in Fig.~\ref{fig:growth}, weak reactions are frozen, both transfers equilibrate locally
and we neglect electron drag in the core. Only the core mobility varies.
Since $q_D^2\propto\alpha_s$, Sec.~\ref{sec:transport} gives
$\mathcal L_Q=n_Q D_f/\chi_q\propto\alpha_s^{-5/3}$ at every radius in the core.

Follow a simple positive eigenvalue $\gamma$ at two nearby couplings.
Use $i=1,2$ to label the two real solutions, with $N_i\equiv N_{{\rm conv},i}$ and
$p_i=\Delta P_{{\rm trans},i}-\mu gN_i$. The bilinear form
\[
 \mathcal H_{12}\equiv\int r^2e^\Psi\bm s_1^T\widehat{\bm\lambda}_2\,\dd r
 -r_{\rm trans}^2\Delta v\,N_1p_2
\]
is symmetric. Indeed, replacing the conjugate and unconjugated fields in $W$ above
by solutions 1 and 2 gives
\[
 W_{12}'=r^2e^\Psi(\bm s_1^T\widehat{\bm\lambda}_2-\bm s_2^T\widehat{\bm\lambda}_1),
 \qquad
 -[W_{12}]=r_{\rm trans}^2\Delta v\,(N_1p_2-N_2p_1).
\]
The integral of $W_{12}'$ equals $-[W_{12}]$ and cancels the surface term in
$\mathcal H_{12}-\mathcal H_{21}$.

Define $\bm I_i\equiv e^\Phi r^2\bm J_i/\gamma_i$ and denote the mobility at each coupling
by $\mathsf L_i$. Equation~(\ref{eq:endflux}) gives
\[
 \bm I_i'=-r^2e^\Psi\bm s_i,\qquad
 \widehat{\bm\lambda}_i'=-\gamma_i\frac{e^\Psi}{r^2}\mathsf L_i^{-1}\bm I_i .
\]
Integrating $-(\bm I_1')^T\widehat{\bm\lambda}_2$ by parts gives the boundary term
$r_{\rm trans}^2N_1\bm r_\ell^T\bm\lambda_2^I=r_{\rm trans}^2\Delta v\,N_1p_2$
by Eq.~(\ref{eq:endinterface}). This cancels the interface term in $\mathcal H_{12}$.
Using $\mathcal H_{12}=\mathcal H_{21}$ and the symmetry of each mobility gives
\[
 \mathcal H_{12}=-\gamma_2\int\frac{e^\Psi}{r^2}\bm I_1^T\mathsf L_2^{-1}\bm I_2\,\dd r,
 \qquad
 \int\frac{e^\Psi}{r^2}\bm I_1^T
 (\gamma_2\mathsf L_2^{-1}-\gamma_1\mathsf L_1^{-1})\bm I_2\,\dd r=0 .
\]
Differentiate the second identity with respect to $\ln\alpha_s$ with solution 1 held fixed.
When the solutions coincide, the matrix in parentheses vanishes, so the term
involving $\partial\bm I_2/\partial\ln\alpha_s$ drops out.
With no interface resistance, $\mathcal D=\mathcal D_H+\mathcal D_Q$, where
$\mathcal D_j\equiv\gamma^2\int_j(e^\Psi/r^2)\bm I^T\mathsf L^{-1}\bm I\,\dd r$.
Since only the core inverse mobility scales as $\alpha_s^{5/3}$, we obtain
\begin{equation}
 \label{eq:growthalpha}
 \frac{\dd\ln(1/\gamma)}{\dd\ln\alpha_s}
 =\frac{\gamma^2}{\mathcal D}\int\frac{e^\Psi}{r^2}\bm I^T
 \frac{\partial\mathsf L^{-1}}{\partial\ln\alpha_s}\bm I\,\dd r
 =\frac53\frac{\mathcal D_Q}{\mathcal D_H+\mathcal D_Q}
 \ \in [0,5/3].
\end{equation}
The slope ranges from zero for dissipation confined to the mantle to $5/3$ for dissipation confined to the core.
Since the fraction varies, finite changes require integrating the slope over $\ln\alpha_s$.

\textbf{\textit{Coupling scan.}}---For twice and five times the Seidov jump the mean quark Fermi momenta
at the interface are $537$ and $663$~MeV, respectively. At $\alpha_s=1$,
$q_D/\mu_q=\sqrt{4/\pi}\simeq1.13$, so the weak-coupling normalization of $D_f$ is uncertain.
At $10^7$~K we find growth in all 97 configurations at each of four uniform couplings.
The table gives the local growth times for the four stars marked in Fig.~\ref{fig:growth}.
\begin{center}
\setlength{\tabcolsep}{9pt}
\begin{tabular}{ccccccc}
\hline\hline
$\Delta\varepsilon/\Delta\varepsilon_{\rm S}$ & $M/M_\odot$ &
$\mathcal D_Q/\mathcal D$ (\%) & \multicolumn{4}{c}{Local $1/\gamma$}\\
 & & $\alpha_s=1$ & $\alpha_s=1$ & $\alpha_s=0.5$ & $\alpha_s=0.3$ & $\alpha_s=0.2$\\
\hline
2 & 2.0 & 0.653  & 4.374~h & 4.354~h & 4.348~h & 4.346~h\\
2 & 1.4 & 50.3   & 177.28~s & 92.06~s & 52.10~s & 31.81~s\\
5 & 2.0 & 0.0842 & 3.920~h & 3.918~h & 3.917~h & 3.917~h\\
5 & 1.4 & 3.37   & 89.10~min & 86.92~min & 86.30~min & 86.06~min\\
\hline\hline
\end{tabular}
\end{center}
For twice the Seidov jump at $\alpha_s=1$, Eq.~(\ref{eq:convAlpha}) gives the same slope
$0.910$ for $\tconv$ in both stars. For $1/\gamma$, Eq.~(\ref{eq:growthalpha}) gives
$0.0109$ at $2.0\,M_\odot$ and $0.838$ at $1.4\,M_\odot$. Lowering $\alpha_s$ to 0.2 shortens
$\tconv$ by a factor of 6.23 in both stars but reduces $1/\gamma$ by $0.63\%$ and $82\%$,
respectively. For five times the jump $\tconv$ falls by a factor of 7.43.
All four stars retain the ordering of the two times.
The core share of the dissipation grows along each branch, from about $1\%$ or less at $x\le0.1$
to $53\%$ and $62\%$ at $x=0.95$ for the two jumps, and the sensitivity to $\alpha_s$ grows with it.
Lowering $\alpha_s$ to 0.2 raises the core mobility by a factor of 14.6.
Within the GM1 table the largest sampled
increases in $\gamma$ are factors of 5.97 and 1.64 for the two jumps, respectively.
For the larger jump the factor reaches 7.18 at $x=0.95$ if quark matter persists beyond the table.

\begin{figure}[!htbp]
\centering
\includegraphics[width=\linewidth]{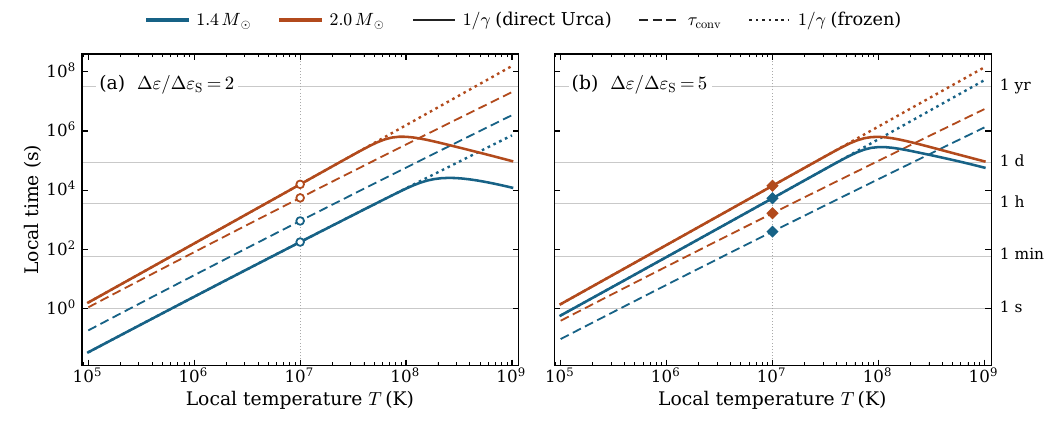}
\caption{Local growth and conversion times at fixed stellar structure
for the four stars in Fig.~\ref{fig:tconv}(b). Both exchanges equilibrate locally
and the energy-density jump is twice (a) or five times (b) the Seidov value.
Solid and dotted curves give $1/\gamma$ with mantle direct Urca and with weak reactions
frozen, respectively. They overlap at low $T$. Dashed curves show the high-frequency
$\tconv$ of Fig.~\ref{fig:tconv}(b). Symbols mark the frozen results in Fig.~\ref{fig:growth}
at $10^7$~K.}
\label{fig:growthT}
\end{figure}

\textbf{\textit{Temperature dependence at fixed mass.}}---We scan 61 logarithmically spaced temperatures
from $10^5$ to $10^9$~K per star (Fig.~\ref{fig:growthT}).
With weak reactions frozen, the growth time rises faster with temperature than $\tconv$.
At $10^7$~K the logarithmic slopes of $1/\gamma$ are $2.00$ for both $2.0\,M_\odot$ stars
and $1.83$ and $1.99$ at $1.4\,M_\odot$, in order of increasing jump, against $1.82$ and $1.78$
for $\tconv$. Numerically these slopes equal
$2(1-s)+\tfrac53s$ to within $0.002$, where $s\equiv\mathcal D_Q/\mathcal D$ is the core share in the table above:
each phase contributes the temperature dependence of its own diffusivity,
$D_H\propto T^{-2}$ or $D_Q\propto T^{-5/3}$, in proportion to the dissipation it carries.
The ratio $(1/\gamma)/\tconv$ therefore increases with temperature at all sampled points. It stays below unity for the
$1.4\,M_\odot$ star with twice the Seidov jump and above unity for the other three.

For each star we also switch linearized nucleonic direct Urca reactions
on and off on identical meshes resolving the thresholds.
The reactions matter once the growth time becomes comparable to the mantle relaxation times,
which fall as $T^{-4}$ from $(2$--$6)\times10^9$~s at $10^7$~K to $2$--$7$~d at $10^8$~K
(values at $80\MeVfm$, Sec.~\ref{sec:weak}). At $10^7$~K all
four rates change by less than $3.9\times10^{-6}$ in relative terms.
At $10^8$~K the growth time of the $2.0\,M_\odot$ star falls from $18.2$ to
$7.36$~d for twice the Seidov jump and from $16.3$ to $7.32$~d for five times
the jump. At $1.4\,M_\odot$ the frozen growth times are $3.23$~h and $6.07$~d and
the reductions $2.53\%$ and $45.6\%$, respectively: the faster mode leaves the reactions less time to act.
We omit quark reactions in the growth calculation. The frozen-reaction test in
Sec.~\ref{sec:weak} applies only on the oscillation timescale.

\textbf{\textit{Why the growth time peaks.}}---At low $T$, heating slows diffusion and
lengthens the growth time. At higher $T$, direct Urca relaxes the chemical imbalances
that impede conversion. Its rate coefficient rises as $T^4$, and the growth time
begins to fall (Fig.~\ref{fig:growthT}).
In three stars $1/\gamma$ crosses below $\tconv$ without a change in stability.
To quantify this competition, retain the reaction term in Eq.~(\ref{eq:endflux}).
It adds $\mathcal D_{\rm U}\equiv\int_H r^2e^\Psi
\widehat{\bm\lambda}^{T}\mathsf\Upsilon\widehat{\bm\lambda}\,\dd r$
to the dissipation of a real mode.

For two nearby temperatures the same integration
by parts as for Eq.~(\ref{eq:growthalpha}) gives
\[
 -\gamma_1\mathcal H_{12}=\int r^2\left[
 e^{-\Psi}(\widehat{\bm\lambda}_2')^T\mathsf L_1\widehat{\bm\lambda}_1'
 +e^\Psi\widehat{\bm\lambda}_2^T\mathsf\Upsilon_1\widehat{\bm\lambda}_1
 \right]\dd r .
\]
Subtract the identity with indices interchanged. Since $\mathcal H_{12}=\mathcal H_{21}$,
only the changes in the coefficients enter to first order on the right.
Dividing by $-\gamma\mathcal H=\mathcal D_H+\mathcal D_Q+\mathcal D_{\rm U}$
and using $\mathsf\Upsilon\propto T^4$, $\mathcal L_Q\propto T^{-5/3}$ and the
approximate mantle scaling $\mathsf L_H\propto T^{-2}$ set by proton--neutron drag gives
\begin{equation}
 \frac{\dd\ln\gamma}{\dd\ln T}\simeq
 \frac{4\mathcal D_{\rm U}-2\mathcal D_H-\tfrac53\mathcal D_Q}
 {\mathcal D_{\rm U}+\mathcal D_H+\mathcal D_Q}.
 \label{eq:growthT}
\end{equation}
At the peak of $1/\gamma$, Eq.~(\ref{eq:growthT}) gives $s_{\rm U}\simeq 1/3-s_Q/18$,
where $s_j$ is the fraction of total dissipation in channel $j$.
Core diffusion depends more weakly on $T$ than mantle diffusion, so a larger core
share lowers the reaction share needed for the turnover.
Solving for $\gamma$ between grid points locates the four peaks at
$(0.92$--$2.6)\times10^8$~K with $s_{\rm U}=32$--$33\%$.
At $10^9$~K this share reaches $47$--$49\%$,
with $90\%$ of $\mathcal D_{\rm U}$ within about $0.5$~m of the interface in the mantle.
We retain the sharp muon threshold of Sec.~\ref{sec:pt} and omit pairing and modified Urca.

\textbf{\textit{Cooling timescale.}}---Can the star remain near a given temperature for one e-fold?
For the uniform local $T$ of Fig.~\ref{fig:growthT}, we estimate the cooling time
in interface proper time from global energy balance~\cite{Yakovlev2004},
\begin{equation}
 t_{\rm cool}\equiv\frac{T}{|\dd T/\dd t|}
 \simeq\frac{T\int e^\Phi c_V\,\dd V}
 {\int e^{2\Phi}\sum_{k=e,\mu}\mathcal E_k\,\dd V},
 \qquad \dd V=4\pi r^2e^\Psi\dd r .
 \label{eq:growthcool}
\end{equation}
We set $\Phi(r_{\rm trans})=0$, neglect heat flow across $P_{\rm out}$ and include
only nucleonic direct Urca (Sec.~\ref{sec:weak}). For the heat capacity per unit
volume we sum $k_{Fi}^2T/(3v_{Fi})$ over species and colors, using the GM1 nucleon
Fermi velocities $v_{Fi}=k_{Fi}/m_{i,\rm Urca}^*$, free leptons and $v_{Fi}=1$
as an estimate for quarks. For the $2.0\,M_\odot$ star at twice the Seidov jump,
Eq.~(\ref{eq:growthcool}) gives $39$~d at $10^8$~K, longer than the $7.36$~d growth time.
At the four maxima $\gamma t_{\rm cool}=4.1$--$13.6$. The temperature can change
appreciably over one e-fold, but its effect on $\gamma$ is second order there.
At $10^9$~K cooling takes only $330$--$500$~s compared with $3.4$--$27$~h for growth.
The hot end of each solid curve thus gives an instantaneous growth time.
Predicting the accumulated amplification requires following the perturbation as the star cools.

\hypertarget{samestar}{\textbf{\textit{Oscillation and growth in the same star.}}}---Consider the $2.0\,M_\odot$ GM1 star in Fig.~\ref{fig:tconv}(b) with
$\Delta\varepsilon=2\Delta\varepsilon_{\rm S}$, $P_c=343.943\MeVfm$ and $T=10^7$~K.
The fundamental $\omega_0^2$ is $+2.23\times10^8$ and $-1.50\times10^8\,\mathrm{s^{-2}}$
for the slow and rapid junctions, respectively.
At the local slow-junction frequency of $5.030$~kHz, Eq.~(\ref{eq:psi3}) gives $|\Delta P_{\mathrm{conv}}/\Delta P_{\mathrm{trans}}|=7.59\times10^{-5}$.
For this mode $K/\omega_{\rm slow}^2=-1.352$ and $F_V/\sqrt{\omega_{\rm loc}\tconv}=7.840\times10^{-5}$.
Equation~(\ref{eq:damping}) gives an interface quality factor
$\mathcal Q=\omega_{\rm slow}/(2\,\mathrm{Im}\,\omega)=1.33\times10^4$
and an amplitude decay time $2\mathcal Q/\omega_{\rm slow}=1.787$~s at infinity.
Matching the central and surface solutions at complex frequency with
Eqs.~(\ref{eq:psi3}) and (\ref{eq:dV3}) gives $1.788$~s in the same thin-layer model.

With weak reactions frozen the growing mode has
$\Delta P_{\mathrm{conv}}/\Delta P_{\mathrm{trans}}=0.554$: conversion takes up more than half of the
pressure change at the interface, against $7.59\times10^{-5}$ in the oscillation.
At the interface the longest mantle diffusion length, $\sqrt{D_{\rm fast}/\gamma}$
(Sec.~\ref{sec:muons}), is $32$~km, three times the proper distance to the muon threshold ($10.7$~km). The half-space model
then underestimates the growth time ($2.28$ versus $4.37$~h, Appendix~\ref{app:controls}).
Farther along the same sequence, at $x=0.9$, the diffusion length falls to $1.47$~km
while the proper distance is $6.03$~km.
With weak reactions frozen and fixed-composition indices in both phases,
the half-space test $\mathcal R(-i\gamma)=\mathcal R_0=0.172$
(Sec.~\ref{sec:damping}) gives $33.4$~s versus $33.7$~s in the stratified star.
At $x=0.99$, beyond the plotted range, the longest diffusion length is
only $0.15$~km compared with $5.90$~km, and the two times are $0.327$ and $0.328$~s
($\gamma/\omega_{\rm loc}\simeq6\times10^{-4}$).
Thus the half-space estimate improves as the diffusion layers become thin on stellar scales.

For the $2.0\,M_\odot$ star, the oscillatory displacement threshold for
muon entry does not carry over to the growing mode, for which $[\xi]\ne0$. The pressure change at the moving interface is $\Delta P_{\mathrm{trans}}-\Delta P_{\mathrm{conv}}$.
There the change in the quark electron fraction is
$[\lambda_e^I-a_Q(\Delta P_{\mathrm{trans}}-\Delta P_{\mathrm{conv}})]/\chi_Q$, including the shift along the equilibrium profile.
Extrapolating the eigenfunction in the compression direction gives equality in
Eq.~(\ref{eq:gate}) at $\Delta P_{\mathrm{trans}}/P_{\mathrm{trans}}\simeq1.8\times10^{-3}$. Already at
$\Delta P_{\mathrm{trans}}/P_{\mathrm{trans}}\simeq2.8\times10^{-4}$ the local estimate of
$\max_i|\dot\lambda_i/\lambda_i|$ in Sec.~\ref{sec:weak} on the nucleonic side reaches
$\gamma$. These extrapolations indicate where the linear treatment may fail.

\textbf{\textit{Time evolution of the same star.}}---An initial imbalance unrelated to the eigenvector
evolves into the growing mode. With weak reactions frozen
we evolve the same spatial discretization with the homogeneous surface condition,
starting either with the released leptons distributed in the mantle
or with electrons redistributed within it and no initial conversion.
For both initial profiles the slope of $\ln|\Delta P_{\rm conv}|$ from 60 to 72~h
gives $1/\gamma=4.37374$~h, within $5\times10^{-6}$
in relative terms of the eigenvalue result on that mesh.
At 72~h the ratio $\Delta P_{\rm conv}/\Delta P_{\rm trans}$ is 0.55420 in both runs.
The evolution thus confirms the root search independently.

\textbf{\textit{Numerical checks.}}---For Fig.~\ref{fig:growth} the surface residual changes sign once
on the 221-point grid of rates for each of the 97 configurations.
Halving the bulk and interface spacings from $10$ and $0.2$~m to $5$ and $0.1$~m
changes the rates by less than $0.13\%$. On the finer mesh used for the figure,
the homogeneous eigenvalues agree with the roots to within $1.7\times10^{-10}$
in relative terms. For 22 configurations a further halving of the spacings changes the rates by less than
$0.031\%$ and independently doubling the coefficient table resolution by less than $0.0039\%$.
For all 16 entries of the coupling table, centered differences at $\ln\alpha_s\pm0.005$ agree with
Eq.~(\ref{eq:growthalpha}) to within $5.5\times10^{-7}$ in absolute value.
At the four peaks and at $10^8$ and $10^9$~K for each star, Eq.~(\ref{eq:growthT})
agrees with the numerical logarithmic slope of $\gamma$ to within $0.0013$.
For Fig.~\ref{fig:growthT} we find one sign change per star and temperature
with and without direct Urca. Halving the mesh spacings changes the rates by less than $0.012\%$.
At $10^5$~K the largest $\gamma/\omega_{\rm loc}$ is $1.25\times10^{-3}$ and restoring
inertia reduces the frozen rates by less than $4.4\times10^{-6}$ in relative terms.
At $10^9$~K the shortest reaction--diffusion length at the interface or a Urca
threshold is $0.29$~m. A further halving of the spacings, with the minimum radial
step reduced from $0.018$ to $0.009$~m, changes the reacting rates by less than $1.6\times10^{-5}$.
For the $2.0\,M_\odot$ star, using the fixed-composition core index changes both values of $\omega_0^2$ by less than $0.002\%$.
With nominal radial spacings of $10$~m in the bulk and $0.2$~m at the interface,
successive halvings change its local growth time by $1.3\times10^{-5}$
and $3.3\times10^{-6}$ in relative terms. Two meshes resolving the reaction
thresholds give the same fractional increase in $\gamma$ from direct Urca
at the precision quoted in Appendix~\ref{app:controls}.
The time evolution uses cumulative fluxes with time derivatives
$e^\Phi r^2\bm J$, one implicit Euler step and then
the second-order backward differentiation formula. On the 5~m bulk and
0.1~m interface mesh, halving the step from 450 to 56.25~s in three stages
reduces the error in the fitted rate by about four at each stage.

\section{Dependence on the stellar model and interface kinetics}
\label{sec:modeltests}

\begin{figure}[htbp]
\centering
\begin{minipage}[t]{0.485\linewidth}
\centering
\includegraphics[width=\linewidth]{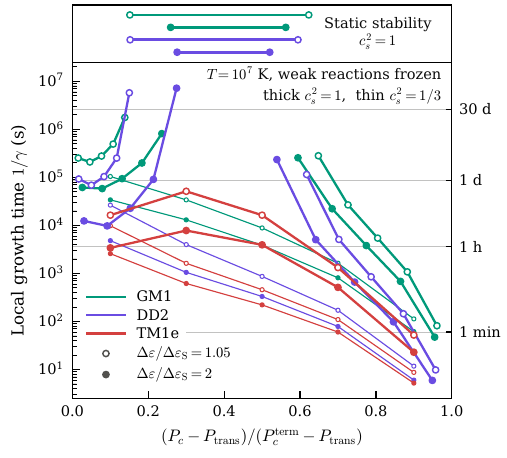}
\caption{Local growth times at $10^7$~K with weak reactions frozen.
The core appears at $2.01\,M_\odot$ in each sequence. The horizontal axis spans the full central-pressure interval
from core onset to the slow-neutral terminal star. Symbols mark
10\%, 30\%, 50\%, 70\% and 90\% of each branch's own pressure interval.
For example, the first midpoint for GM1 with $c_s^2=1$ and
the smallest jump lies at 0.077 on this axis. The two intermediate
jumps ($1.2$ and $1.5$ times the Seidov value) lie between the plotted
curves where all four overlap. Bars mark the interval between the two
static neutral points at fixed lepton numbers for GM1 and DD2 with $c_s^2=1$.}
\label{fig:growthmulti}
\end{minipage}\hfill
\begin{minipage}[t]{0.485\linewidth}
\centering
\includegraphics[width=\linewidth]{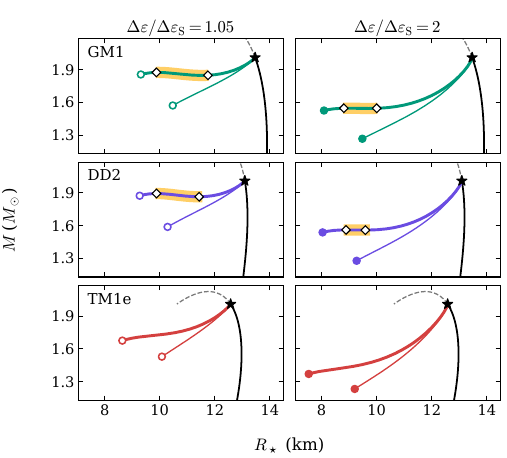}
\caption{Mass--radius curves for the sequences plotted in Fig.~\ref{fig:growthmulti}.
With increasing central pressure each hybrid sequence runs from
core onset (star) to the slow-neutral configuration (circle).
Thick and thin curves have $c_s^2=1$ and $1/3$, respectively.
For GM1 and DD2 with $c_s^2=1$, the diamonds mark rapid neutrality.
The third family between them separates two branches stable only
for slow conversion. Gold shading traces the interval between the two
static neutral points of the lepton-conserving
problem (bars in Fig.~\ref{fig:growthmulti}). The black nucleonic sequence
continues in dashed gray if no transition occurs.}
\label{fig:mrcs2}
\end{minipage}
\end{figure}

\textbf{\textit{Extent of growth.}}---Figures~\ref{fig:growthmulti} and \ref{fig:mrcs2} compare GM1,
DD2~\cite{Typel2010} and TM1e~\cite{Shen2020} with
$M_{\rm on}=2.01\,M_\odot$, hence $P_{\rm trans}=114.9$, $117.2$ and
$159.3\MeVfm$. This choice allows a common onset mass since nucleonic TM1e stars
reach only $2.125\,M_\odot$, below the onset in Fig.~\ref{fig:tconv}(b).
We take $c_s^2=1/3,1$ and jumps of 1.05, 1.2, 1.5
and 2 times the Seidov value. For these 24 models we keep core muons comoving and freeze weak
reactions.
Where the central pressure exceeds the nucleonic
table we again assume that the quark phase persists.

We locate the branch endpoints with the oscillation indices of
Sec.~\ref{sec:modes} and use fixed composition in both bulk indices
for the static test and growth rates.
For $c_s^2=1$ in GM1 and DD2 the first branch extends from core onset
to the first zero of $\omega_{0,\rm rapid}^2$. Between the two diamonds
in Fig.~\ref{fig:mrcs2} the third family is stable against radial oscillations for both junctions. The second branch starts
when rapid stability is lost and ends at the slow-neutral star. The static test of Sec.~\ref{sec:stratified} locates $P_c^*$
at $98.5$--$98.9\%$ and $90.5$--$91.5\%$ of the first branch in central
pressure, respectively. The second static neutral point lies $3$--$6\%$
into the second branch. The two static neutral points thus lie slightly
outside the endpoints of the third family. At $10^7$~K we find no
positive real root at the three points sampled on each third family.
We find growth at all five sampled positions on each of the
32 branches (16 single branches and eight pairs).

Growth slows near either static neutral point as $\gamma$ tends to zero
(Fig.~\ref{fig:growthmulti}). On all eight first branches the shortest sampled $1/\gamma$
occurs at $30\%$ of the branch. On the second branches the restoring force weakens
toward slow-junction neutrality and growth accelerates.
The quasistatic approximation fails as the slow mode with
fixed composition in both phases approaches neutrality.

At the midpoints of the first or only branches the growth times at $10^7$~K span
three orders of magnitude, from $3.7$--$7.6$~min for TM1e with $c_s^2=1/3$ to
$1.1$--$3.2$~d for GM1 with $c_s^2=1$. Two factors separate.
The mantle sets the conversion time through the interface coefficients and through gravity,
since $\tconv\propto g^{-2}$. For $c_s^2=1$ the midpoint $\tconv$ is
$44$--$232$~min in GM1, $3.7$--$21$~min in DD2 and $2.3$--$7.6$~min in TM1e.
At fixed $g$ it is $10.5$--$10.8$ times longer in GM1 than in DD2 and about $3.1$ times longer
than in TM1e, mainly because GM1 releases more leptons per converted baryon
($0.21$, against $0.11$ and $0.13$). The more compact TM1e midpoint stars
(radii of $8.4$--$9.5$~km against $11.3$--$12.6$~km) add a factor of $6$--$10$ through $g^2$.
In these midpoint samples the ratio of the two times follows the core stiffness: $(1/\gamma)/\tconv$ is
$0.46$--$2.2$ for $c_s^2=1/3$ and $20$--$103$ for $c_s^2=1$ in all three mantles.
The stiffer cores also have higher slow-junction frequencies at the midpoints
($2.7$--$4.1$ against $1.8$--$2.8$~kHz), consistent with a stronger restoring force.
Between the two extremes quoted above, $\tconv$ differs by a factor of $10$--$14$ and
$(1/\gamma)/\tconv$ rises from $0.46$--$0.85$ to $20$--$36$.

\textbf{\textit{Bag-model comparison.}}---To test sensitivity to the mantle equation of state, we repeat
the matching with DD2 and TM1e. We retain $B=55\MeVfm$ except for TM1e
at $80\MeVfm$, where $55\MeVfm$ gives three crossings and we use $60\MeVfm$
for a single transition. Between the rapid and slow neutral points
of Table~\ref{tab:othereos}, the GM1 central pressure rises by $2.3\%$ and $7.1\%$
while the mass drops by only $1.15\times10^{-4}$
and $1.68\times10^{-3}\,M_\odot$ for $P_{\rm trans}=10$ and $80\MeVfm$,
respectively. The branch stable only for slow conversion is nearly flat in mass. The static point precedes rapid neutrality for GM1 but
follows it for DD2 and TM1e.

\begin{table}[htbp]
\caption{Bag models with frozen weak reactions and equilibrated transfers.
All pressures are in $\mathrm{MeV\,fm^{-3}}$. The static onset column gives
$100(P_c^*-P_{c,\rm rapid})/(P_{c,\rm slow}-P_{c,\rm rapid})$.
The midpoint is halfway in central pressure between rapid and slow
neutrality, both computed with fixed-composition indices in both phases. Times there are local at $10^7$~K.}
\label{tab:othereos}
\begin{ruledtabular}
\begin{tabular}{lcccccccccc}
 & $P_{\mathrm{trans}}$ & $P_c(M_{\max})$ & \multicolumn{2}{c}{$P_c$, neutral} & $P_c^{*}$ &
$P_c^{*}/P_c(M_{\max})-1$ & static onset & \multicolumn{3}{c}{midpoint of the branch} \\
 & & & rapid & slow & & (\%) & (\%) & $P_c$ & $1/\gamma$ & $1/(\gamma\tconv)$ \\
\hline
GM1 & 10 & 270.67 & 271.43 & 277.60 & 271.13 & 0.17 & $-4.8$ & 274.51 & 0.60~h & 0.59 \\
GM1 & 80 & 255.53 & 264.94 & 283.65 & 261.07 & 2.17 & $-21$ & 274.30 & 16~h & 0.091 \\
\hline
DD2 & 10 & 274.03 & 274.20 & 277.44 & 274.53 & 0.18 & $10$ & 275.82 & 1.4~h & 0.73 \\
DD2 & 80 & 263.24 & 264.26 & 293.58 & 269.92 & 2.53 & $19$ & 278.92 & 27~h & 1.2 \\
\hline
TM1e & 10 & 274.20 & 274.29 & 278.01 & 274.78 & 0.21 & $13$ & 276.15 & 1.1~h & 0.84 \\
TM1e & 80 & 276.11 & 278.55 & 294.28 & 281.23 & 1.86 & $17$ & 286.42 & 33~h & 0.40 \\
\end{tabular}
\end{ruledtabular}
\end{table}

\textbf{\textit{GM1 bag models.}}---For $P_{\rm trans}=10$ and $80\MeVfm$
we find $P_c(M_{\max})<P_c^*<P_{c,\rm rapid}$ with weak reactions frozen
(Table~\ref{tab:othereos}).
We find growth in the samples above $P_c^*$
and no positive real root in the samples below it. Closing the diffusion region
at $P_{\rm out}=1\MeVfm$ raises $P_c^*$ by $0.038$ and $0.068\MeVfm$,
respectively. It changes the midbranch rates by at most $0.3\%$ but
the rate at $P_c=271.26\MeVfm$ by $23\%$. That star lies only $0.13\MeVfm$ above $P_c^*$,
where $\gamma$ vanishes, so a shift of $0.038\MeVfm$ in $P_c^*$ changes its rate appreciably.

With the direct Urca rates of Sec.~\ref{sec:weak}, each redshifted potential vanishes as $\gamma\to0$ throughout
a connected region with a sink for its species. Otherwise Eq.~(\ref{eq:stratcons})
still applies. At $80\MeVfm$ both species relax in the mantle, restoring the rapid junction
as $\gamma\to0$. At $10^8$~K both $\gamma=10^{-16}$ and $10^{-18}\,\mathrm{s^{-1}}$
give $P_c=255.53\MeVfm$ for the neutral point, coincident with $P_c(M_{\max})$ to the quoted precision.
Here the bulk composition can also relax, whereas the rapid-junction calculation in
Table~\ref{tab:othereos} uses fixed-composition indices in both phases. At $10\MeVfm$ only the core
electrons react. Mantle muon conservation places the neutral point at
$270.76\MeVfm$. We omit modified Urca. At $10^7$~K the stars with
$(P_{\rm trans},P_c)=(10,271.04)$ and $(80,260.23)$ in $\mathrm{MeV\,fm^{-3}}$
show growth only when direct Urca is included, with local e-folding times of about
$120$ and $81$~yr, respectively. The rates there scale as $T^4$ at
$T\le10^7$~K and depend on $P_{\rm out}$ (up to $31\%$ change at $1\MeVfm$).
Even a slow reaction can shift the static neutral point by removing a conservation
constraint, yet have little effect on modes that grow much faster than the imbalance relaxes.

\textbf{\textit{Transport tests.}}---We vary one input at a time at $10^7$~K with
both transfers equilibrated and weak reactions frozen. For the $2.0\,M_\odot$ star at twice the Seidov jump in Fig.~\ref{fig:tconv}(b), the
$D_Q=D_f$ test in Appendix~\ref{app:controls} retains the local
Fermi momenta and thermodynamic derivatives. It reverses the ordering of
$\tconv$ and $1/\gamma$ and reduces the oscillatory $|\mathcal R|$ from
$7.84\times10^{-5}$ to $4.26\times10^{-5}$.

In both $2.0\,M_\odot$ stars the mantle accounts for over $99\%$ of the dissipation
(Table~\ref{tab:transport}). Core drag has little effect and $1/\gamma$ nearly scales with
the proton--neutron friction, reaching $1.48$ and $13.1$~h in the two friction tests at twice
the Seidov jump. At the same jump the core accounts for half the dissipation at $1.4\,M_\odot$,
making the mode more sensitive to core drag. Equation~(\ref{eq:growthalpha}) quantifies
this sensitivity for infinitesimal uniform rescalings of the core mobility. We solve for each
finite change separately and find growth in every case.

\begin{table}[htbp]
\caption{Changes in local growth time $1/\gamma$ for Fig.~\ref{fig:tconv}(b) at fixed
interface temperature $10^7$~K. The core share of dissipation refers to the original model.
The next two columns give percentage changes for separate tests of electromagnetic drag
in the core (Sec.~\ref{sec:transport}, including screening and friction from comoving muons)
and uniform redshifted temperature~\cite{Yakovlev2004}, for which
$T(P)=T(P_{\rm trans})\mu(P)/\mu(P_{\rm trans})$ since $\mu e^\Phi$ is constant.
The last two columns give ratios to the original time when only $\mathcal J_{pn}$ is rescaled
throughout the mantle.}
\label{tab:transport}
\begin{ruledtabular}
\begin{tabular}{ccccccc}
 & & Core share & \multicolumn{2}{c}{Change in $1/\gamma$ (\%)} & \multicolumn{2}{c}{Ratio of growth times}\\
$\Delta\varepsilon/\Delta\varepsilon_{\rm S}$ & $M/M_\odot$ &
$\mathcal D_Q/\mathcal D$ (\%) & Core drag & Redshifted $T$ &
$\mathcal J_{pn}/3$ & $3\mathcal J_{pn}$\\
\hline
2 & 1.4 & 50.3 & $+9.30$ & $+1.68$ & 0.541 & 1.60\\
2 & 2.0 & 0.653 & $+0.13$ & $-4.53$ & 0.337 & 2.99\\
5 & 1.4 & 3.37 & $+1.75$ & $-5.40$ & 0.353 & 2.93\\
5 & 2.0 & 0.0842 & $+0.048$ & $-4.09$ & 0.334 & 3.00\\
\end{tabular}
\end{ruledtabular}
\end{table}

\textbf{\textit{Resistance to net conversion.}}---Restoring the fiducial diffusivities,
we take $\mathsf R_I=\mathrm{diag}(R_B,0)$ in Sec.~\ref{sec:muons}, with
$R_B\ge0$. Continuity of $\lambda_e$ and both flux conditions in Eq.~(\ref{eq:endinterface})
are unchanged. The force balance becomes
\begin{equation}
\bm r_\ell^T\bm\lambda^I=\Delta v\,[\Delta P_{\mathrm{trans}}-(1+\gamma\tau_I)\Delta P_{\mathrm{conv}}],\qquad
\tau_I\equiv\frac{R_B}{\mu g\Delta v}.
\label{eq:netresistance}
\end{equation}
For fixed finite $R_B$ the extra term vanishes in the static limit.
Even a large $R_B$ permits equal and opposite baryon currents in the
two channels. A sealed boundary imposes a stronger constraint.

In the small-core limit of Sec.~\ref{sec:stratified}, Eq.~(\ref{eq:netresistance})
adds $\gamma a^2R_B N^2$ to $\mathcal Q_\gamma$, hence $\gamma R_B/a$
to the right-hand side of Eq.~(\ref{eq:coregrowth}). For any fixed $0<R_B<\infty$
and a fixed supercritical jump,
\begin{equation}
 \gamma=\frac{\kappa_*F_*}{R_B}\,a+O(a^2),\qquad \gamma\tau_I\to F_* .
 \label{eq:coreresistance}
\end{equation}
Equation~(\ref{eq:coreresistance}) shows that the instability persists for sufficiently small
$a>0$ even as the growth time diverges like $1/a$.

Let $\gamma_0$ be the zero-resistance growth rate of this $2.0\,M_\odot$ star ($1/\gamma_0=4.37$~h).
The resistance slows growth once $\tau_I$ becomes comparable to $1/\gamma_0$.
The local growth time doubles to $8.75$~h at
$\tau_I=2.39$~h ($\gamma_0\tau_I=0.547$).
For $\gamma_0\tau_I=0.1$, 1 and 10 it is $5.28$, $11.9$ and $64.3$~h,
respectively. Between the last two it increases by $1.33$ times the increase in $\tau_I$:
a large resistance controls the rate. At the doubling point the net conversion mobility is
$J_B/[n_H(\mu_B^H-\mu_B^Q)]=1/(n_H R_B)=0.312\,\mathrm{cm\,s^{-1}\,MeV^{-1}}$,
where $J_B=\gamma N_{\rm conv}$ is the net baryon flux. A smaller mobility would more than double the growth time.
The microscopic rates remain unknown.

\textbf{\textit{Restricting exchange.}}---For the \hyperlink{mobilitybound}{neutron-only limit}
we retain diffusion in both phases. Electron number is conserved separately in each phase
when weak reactions are frozen. In place of continuity of $\lambda_e$ and the coexistence
relation in Eq.~(\ref{eq:endinterface}) we impose
\begin{equation}
Y_e^H\lambda_e^H+Y_\mu^H\lambda_\mu^H-Y_e^Q\lambda_e^Q
=\Delta v\,(\Delta P_{\mathrm{trans}}-\Delta P_{\mathrm{conv}}),\qquad
J_e^Q=\gamma\,\frac{\Delta P_{\mathrm{conv}}}{\mu g}\,Y_e^Q .
\label{eq:stratneutron}
\end{equation}
The original flux difference then gives $J_e^H=\gamma\Delta P_{\mathrm{conv}} Y_e^H/(\mu g)$.
For $\Delta P_{\mathrm{conv}}>0$ the core supplies electrons to the interface by outward diffusion.
With both channels closed we impose $\Delta P_{\mathrm{conv}}=J_e^Q=0$,
so $J_e^H=J_\mu^H=0$ as well. We test the two GM1 bag models near the midpoints of Table~\ref{tab:othereos},
at $P_c=274.497$ and $274.281\MeVfm$, respectively, the
$2.0\,M_\odot$ star at twice the Seidov jump and the $1.4\,M_\odot$
star at five times the jump in Fig.~\ref{fig:tconv}(b).
At $10^7$~K, with weak reactions frozen, all four stars still grow when equilibrated exchange is restricted to
neutrons, more slowly by factors of $1.2$--$4.2$: $1/\gamma$ changes from $0.608$, $15.9$, $4.37$ and $1.49$~h to
$2.54$, $19.8$, $5.95$ and $2.91$~h, respectively.
With both channels closed and diffusion retained in each phase, none of the four
scans reveals a sign change in the surface residual.

\textbf{\textit{Numerical checks.}}---For the 24 sequences, halving the mesh
spacings at the branch midpoints changes $\gamma$ by at most $4.4\times10^{-4}$ in relative terms.
For TM1e the lepton balance error reaches $1.2\times10^{-3}$ at 90\% of
the branch. For the GM1 bag models, halving the mesh spacing changes
$\gamma$ by at most $0.2\%$ ($0.9\%$ near onset), and with direct Urca lepton release balances storage plus consumption
to $4\times10^{-4}$ of the largest term.
To locate the doubling point of the resistance test we fix a nonzero $\Delta P_{\mathrm{conv}}$
at $\gamma=\gamma_0/2$, impose the surface
condition, infer $\tau_I$ from Eq.~(\ref{eq:netresistance}), insert this resistance and solve again for $\gamma$.
The two bag-model stars of the exchange test were selected
using the equilibrium core index for the neutral points only. In the neutron-only solutions the stored core electron
numbers per unit solid angle agree with
$-r_{\mathrm{trans}}^2\Delta P_{\mathrm{conv}}Y_e^Q/(\mu g)$ to $10^{-5}$
in relative terms.

\clearpage
\section{Two-flavor comparison at \texorpdfstring{\boldmath $c_s^2=1/3$}{cs² = 1/3}}
\label{sec:third}
\begingroup
\linespread{0.90}\selectfont
\setlength{\abovecaptionskip}{4pt}
\setlength{\intextsep}{2pt}
\begin{figure}[!htbp]
\centering
\begin{minipage}[c]{0.42\textwidth}
\centering
\includegraphics[width=\linewidth]{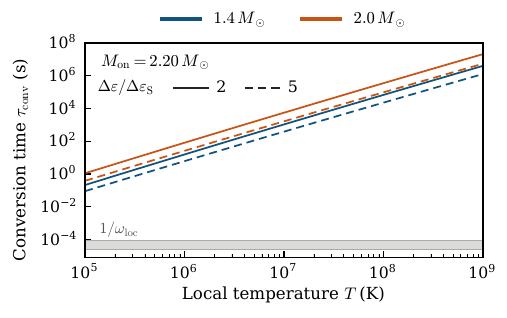}

\smallskip
{\small
\begin{tabular}{cccc}
\hline\hline
$\Delta\varepsilon/\Delta\varepsilon_{\rm S}$ & $M/M_\odot$ & $\tconv$ & $1/\gamma$\\
\hline
2 & 1.4 & 17.7~min & 9.53~s\\
2 & 2.0 & 92~min & 3.69~h\\
5 & 1.4 & 6.43~min & 1.01~h\\
5 & 2.0 & 27.4~min & 3.79~h\\
\hline\hline
\end{tabular}}
\end{minipage}\hspace{0.04\textwidth}
\begin{minipage}[c]{0.42\textwidth}
\centering
\includegraphics[width=\linewidth]{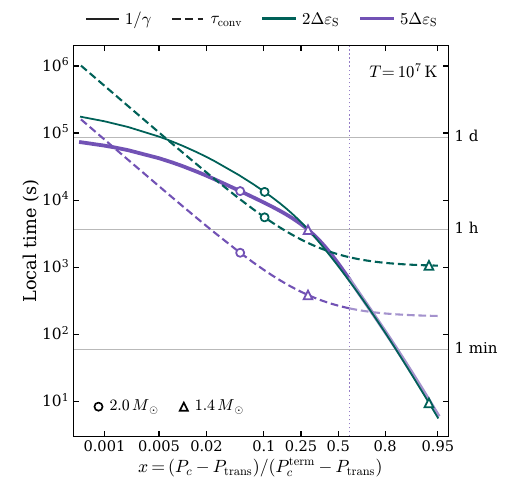}
\end{minipage}
\caption{Same GM1 transition pressure, jumps and transport prescription as in
Figs.~\ref{fig:tconv}(b) and \ref{fig:growth}, with $c_s^2=1/3$ in the quark phase.
Left, local conversion times with the colors and line styles of Fig.~\ref{fig:tconv}(b).
The table gives both time scales for the four stars at $10^7$~K.
Right, local time scales along the two branches at $10^7$~K,
with the conventions of Fig.~\ref{fig:growth}. Both transfers equilibrate and weak reactions are frozen.
The two stars at twice the Seidov jump give the two-flavor reference at fixed mass in Fig.~\ref{fig:uds}(b).}
\label{fig:third}
\end{figure}

\textbf{\textit{Dependence on stiffness.}}---All four stars in Fig.~\ref{fig:third} remain stable for slow
conversion and unstable for rapid conversion. For two and five times the Seidov jump,
respectively, $P_c^{\rm term}=1793.9$ and $4260.2\MeVfm$.
For the larger jump $x>0.5824$ requires the high-pressure assumption of Sec.~\ref{sec:pt}.
Increasing $c_s^2$ to $1/2$ lowers the masses at slow-junction neutrality
from $1.383$ to $1.349\,M_\odot$ and from $0.985$ to $0.911\,M_\odot$, respectively.
The largest change in growth time among the four stars occurs for $1.4\,M_\odot$ at twice the Seidov jump.
Increasing $c_s^2$ from $1/3$ to $1/2$ moves this star away from slow-junction neutrality
($x=0.936$ to $0.786$) and increases $1/\gamma$ from $9.53$ to $177$~s.
At fixed $x\simeq0.936$ the growth time instead changes from $9.53$ to $13.3$~s.

Growth does not rely on comoving core muons. Lowering $M_{\rm on}$ to $2.10\,M_\odot$ at the jump ratios of
Fig.~\ref{fig:third} keeps $\mu_e^Q$ below $m_\mu$ throughout the $2.0\,M_\odot$ stars (gaps of 6.38 and 6.05~MeV at the interface,
2.88 and 3.69~MeV at the centers).
With both transfers equilibrated and weak reactions frozen, local growth times are 11.2 and 8.35~h at $10^7$~K.

\textbf{\textit{\boldmath Interpretation of $a_4$.}}---At $c_s^2=1/3$, Eq.~(\ref{eq:css}) has $\beta=1$.
Writing the quark pressure in terms of the flavor chemical potentials gives
$P_q=a_4(\mu_u^4+\mu_d^4)/(4\pi^2)-B$, with $a_4=A_q^{-3}$ and $B=E_0$.
This identity uses no expansion in $\alpha_s$.
At fixed $P_{\rm trans}$ the Maxwell condition fixes the baryon chemical potential,
and the jump fixes $n_Q=(\varepsilon_H+\Delta\varepsilon+P_{\rm trans})/\mu$.
This fixes both bag parameters. In Fig.~\ref{fig:third} ($M_{\rm on}=2.20\,M_\odot$),
$a_4=1.59$ and $3.00$ lie outside the range of the first-order relation
$a_4=1-2\alpha_s/\pi$ for positive $\alpha_s$~\cite{Farhi1984}.
We use these sequences to test the dependence on stiffness and make no claim
of a perturbative realization. The $\alpha_s=1$ in $D_f$ is an independent transport input.
At $c_s^2=1/2$, $\beta=9/8$ and no constant $a_4$ represents Eq.~(\ref{eq:css}).
The baryon density just inside the core is unchanged at each jump.

For comparison, keeping $P_{\rm trans}=184.05\MeVfm$ and $c_s^2=1/3$ but reducing
the jumps to $0.55$ and $0.70$ times the Seidov value gives $a_4=0.908$ and $0.978$.
The mass now rises briefly after core onset. On the descending branches the
$2.0\,M_\odot$ stars still satisfy $\omega_{0,\rm slow}^2>0>\omega_{0,\rm rapid}^2$.
At $10^7$~K with both exchanges equilibrated and weak reactions frozen,
$|\mathcal R|<8\times10^{-5}$ at the fundamental frequencies, while the local
growth times are $10.6$ and $74.7$~min, respectively. Thus at finite core radii,
slow conversion and secular growth coexist even for subcritical jumps with $a_4<1$ (cf.~Sec.~\ref{sec:stratified}).

Figure~\ref{fig:smallthird} differs from Fig.~\ref{fig:tconv}(a) in $P_{\rm trans}$ and jump size. Conversion stays slow at the lower $\alpha_s$ values in the caption.

\begin{figure}[!htbp]
\centering
\begin{minipage}[c]{0.39\textwidth}
\includegraphics[width=\linewidth]{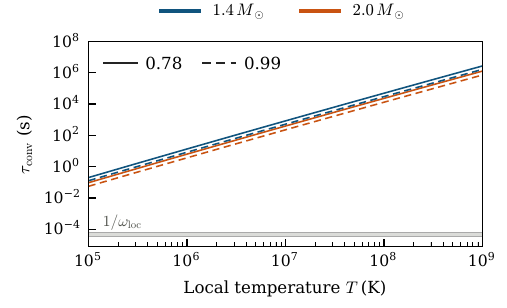}
\end{minipage}\hfill
\begin{minipage}[c]{0.60\textwidth}
\caption{Subcritical GM1 sequences at $P_{\rm trans}=4\MeVfm$ and $c_s^2=1/3$. The curves use $\alpha_s=1$.
The core appears at $0.373\,M_\odot$. Line styles give $\Delta\varepsilon/\Delta\varepsilon_{\rm S}$
and the band spans $1/\omega_{\rm loc}$.
At $10^7$~K, $\tconv$ falls from $14.0$ to $6.6$~min for the smaller jump
and from $8.6$ to $3.8$~min for the larger as $M$ increases from $1.4$ to $2.0\,M_\odot$.
The maximum masses are $2.190$ and $2.102\,M_\odot$.
For the binaries of Sec.~\ref{sec:pt}, $\widetilde\Lambda$ spans 887--932 and
719.9--756, respectively. The first range lies above the GW170817 interval
(70--720) and the second barely overlaps it.
For $a_4=0.7530$ and $0.8120$, replacing $\alpha_s=1$ in $D_f$ by
$\pi(1-a_4)/2$ ($0.388$ and $0.295$) at fixed mean quark Fermi momentum gives
$\min\omega_{\rm loc}\tconv=1.54\times10^4$ and $\max|\mathcal R|=8.26\times10^{-3}$ over
$10^6$--$10^8$~K. Both extrema occur at $10^6$~K for the $2.0\,M_\odot$ star with the larger jump.}
\label{fig:smallthird}
\end{minipage}
\end{figure}

\clearpage
\endgroup
\section{Strangeness transport in an unpaired three-flavor core}
\label{sec:uds}
\begingroup
\linespread{0.90}\selectfont
\setlength{\abovedisplayskip}{4pt plus 2pt minus 3pt}
\setlength{\belowdisplayskip}{4pt plus 2pt minus 3pt}
\setlength{\intextsep}{6pt}

\textbf{\textit{Composition and rates.}}---We match GM1 to
$P=a_4[(\mu_u^4+\mu_d^4)/(4\pi^2)+P_s^{\rm FG}]+P_e-B$,
with electron pressure $P_e$ and free strange-quark pressure $P_s^{\rm FG}$ at mass $m_s$.
Neutrality gives $Y_u=1+Y_e$ and $Y_d=2-Y_e-Y_s$.
For $\bm Y_Q\equiv(Y_e,Y_s)^T$ the conjugate potentials are
$\bm\lambda_Q=(\mu_u+\mu_e-\mu_d,\mu_s-\mu_d)^T$.
The nonleptonic reaction gives $n_Q\dot Y_s|_{\rm weak}=-\Upsilon_s\lambda_s$.
We linearize the rate for free massless quarks~\cite{Madsen1993,Heikinheimo2026}
in Ref.~\cite{Alford2015}, Eqs.~(31)--(33), with $\mu_K=-\lambda_s$ and scale $\mu_d$,
\begin{equation}
\mathsf\Upsilon_Q\equiv\mathrm{diag}(0,\Upsilon_s),\;
\Upsilon_s(\mu_d)=\frac{64G_F^2\sin^2\theta_C\cos^2\theta_C}{5\pi^3}\mu_d^5 T^2,\;
\lambda_s\equiv\mu_s-\mu_d,\; \chi_{ss}\equiv(\partial\lambda_s/\partial Y_s)_{P,Y_e},\; \tau_s=\frac{n_Q}{\chi_{ss}\Upsilon_s}.
\label{eq:udsrate}
\end{equation}
Here $G_F$ is the Fermi constant, $\theta_C$ the Cabibbo angle and $\tau_s$ the relaxation time at fixed $P,Y_e$.
We use the derivatives of Sec.~\ref{sec:muons} ($i,k=e,s$ in $Q$) and $\mathsf L_Q=n_Q D_f(\chi_q^{(n)})^{-1}$,
neglecting electron drag. For the mobility alone $\chi_q^{(n)}$ is the derivative of
$(\mu_u-\mu_d,\mu_s-\mu_d)$ with respect to $(Y_e,Y_s)$ at fixed $n_Q$.
In $D_f$ of Sec.~\ref{sec:transport} we use $N_f=3$, $\mu_q=\mu_B/3$ and $\alpha_s=1$ independently of $a_4$.

\textbf{\textit{Interface and transport.}}---Equilibrating neutron and proton--electron exchange separately gives continuity of $\lambda_e$ and
$\mu_n^H=\mu_B^Q=\mu_u+2\mu_d=\mu_Q-Y_e^Q\lambda_e-Y_s^Q\lambda_s$.
The change in $\mu_B$ on the quark side contains $-Y_s^Q\lambda_s^{Q,I}$.
Thus $\bm r^T\bm\lambda^I=\Delta v\,p$ replaces the first line of
Eq.~(\ref{eq:endinterface}). The released fractions, interface potentials
and flux balance are
\begin{equation}
\bm r\equiv(Y_e^H-Y_e^Q,Y_\mu^H,-Y_s^Q)^T,\quad
\bm\lambda^I\equiv(\lambda_e^I,\lambda_\mu^I,\lambda_s^{Q,I})^T,\quad
(J_e^H-J_e^Q,J_\mu^H,-J_s^Q)^T=J_B\bm r .
\label{eq:udsflux}
\end{equation}
For perturbations proportional to $e^{\zeta t}$, $J_B=\zeta\Delta P_{\rm conv}/(\mu g)$,
with $\zeta=i\omega_{\rm loc}$ for oscillations and $\zeta=\gamma>0$ for growth.
Diffusive fluxes are positive radially outward. The flux into the core
is therefore $J_{{\rm in},s}^Q=-J_s^Q$. Since the mantle supplies no
strangeness and there is no surface source or storage, the last component
of Eq.~(\ref{eq:udsflux}) gives $J_s^Q=Y_s^Q J_B$. The flux reverses
when the core shrinks.

Ref.~\cite{Alford2015} assumes a steady front saturating a bound on the Gibbs energy per baryon
[its Eqs.~(35)--(39)] and uses hyperons for reverse conversion.
At fixed pressure, weak equilibrium minimizes the Gibbs energy per baryon, so the leading
excess in the forward process is quadratic in $\lambda_s$.
In our exchange condition, the cost of adding a neutron, $\mu_u+2\mu_d$, contains the linear term $-Y_s^Q\lambda_s$.
We retain time-dependent transport because at $\omega_{\rm loc}\tau_s\gg1$ the flux reverses before a steady
reaction--diffusion profile forms.

\textbf{\textit{Reaction and diffusion in a half space.}}---Reactions can consume
part of the flux $\bm J_{\rm in}$ into a phase, so the excess column
stored there can differ from $\bm J_{\rm in}/\zeta$. To calculate both quantities we first
separate the uniform bulk response from the perturbation that decays
away from the interface. Let $z$ increase into each phase and take the
coefficients and $\Delta P_{\rm trans}$ uniform over the layer.
The local form of Eq.~(\ref{eq:endflux}) gives
\[
 \mathsf L\,\partial_z^2\bm\lambda
 =\zeta\mathsf C(\bm\lambda-\bm a\Delta P_{\rm trans})+\mathsf\Upsilon\bm\lambda
 =\zeta\mathsf B(\bm\lambda-\widetilde{\bm a}\Delta P_{\rm trans}),
 \qquad
 \mathsf B\equiv\mathsf C+\mathsf\Upsilon/\zeta,\quad
 \widetilde{\bm a}\equiv\mathsf B^{-1}\mathsf C\bm a .
\]
Setting the spatial derivatives to zero gives the uniform solution
$\bm\lambda(\infty)=\widetilde{\bm a}\Delta P_{\rm trans}$.
The difference $\bm\lambda(z)-\bm\lambda(\infty)$ obeys the homogeneous equation.
For both oscillations and growth the principal square root selects the decaying solution,
\[
 \bm\lambda(z)-\bm\lambda(\infty)
 =\exp\!\left[-z\sqrt{\zeta}\,(\mathsf L^{-1}\mathsf B)^{1/2}\right]
 [\bm\lambda(0)-\bm\lambda(\infty)] .
\]
Differentiating at the boundary of phase $j$ gives
\[
 \bm J_{{\rm in},j}=-\mathsf L\,\partial_z\bm\lambda(0)
 =\sqrt{\zeta}\,\mathsf E_j[\bm\lambda(0)-\widetilde{\bm a}\Delta P_{\rm trans}],
 \qquad \mathsf E_j\equiv\mathsf L_j(\mathsf L_j^{-1}\mathsf B_j)^{1/2}.
\]
Integrating the transport equation after subtracting the uniform far field gives
\[
 \bm J_{{\rm in},j}=\zeta\mathsf B\int_0^\infty
 [\bm\lambda(z)-\bm\lambda(\infty)]\,\dd z,\qquad
 \bm q_{{\rm excess},j}\equiv\int_0^\infty\mathsf C
 [\bm\lambda(z)-\bm\lambda(\infty)]\,\dd z
 =\mathsf C\mathsf B^{-1}\frac{\bm J_{{\rm in},j}}{\zeta}.
\]
For $\mathsf\Upsilon=0$, $\mathsf B=\mathsf C$ and we recover
$\bm q_{{\rm excess},j}=\bm J_{{\rm in},j}/\zeta$ as in Eq.~(\ref{eq:flux}).

\textbf{\textit{Column and volume responses.}}---Match the currents at the interface
in the channel order $(e,\mu)_H,(e,s)_Q$. Collect the fluxes into the two
phases as $\bm J_{\rm in}\equiv(J_e^H,J_\mu^H,-J_e^Q,-J_s^Q)^T$ and set
$\mathsf E\equiv\mathrm{diag}(\mathsf E_H,\mathsf E_Q)$,
$\widetilde{\bm a}\equiv(\widetilde{\bm a}_H^T,\widetilde{\bm a}_Q^T)^T$.
Then
\[
 \bm J_{\rm in}=\sqrt{\zeta}\,\mathsf E
  (\mathsf N^T\bm\lambda^I-\widetilde{\bm a}\Delta P_{\rm trans}),\qquad
 \mathsf N\bm J_{\rm in}=\zeta N_{\rm conv}\bm r,\qquad
 \mathsf N\equiv\begin{pmatrix}1&0&1&0\\0&1&0&0\\0&0&0&1\end{pmatrix}.
\]
Together with $\bm r^T\bm\lambda^I=\Delta v\,p$, these are the balances
of Eq.~(\ref{eq:three}) with $\bm r_\ell\to\bm r$, $\bm a\to\widetilde{\bm a}$
and $i\omega_{\rm loc}\to\zeta$. Eliminating the potentials as in
Sec.~\ref{sec:muons} gives the first part of Eq.~(\ref{eq:psi3}) with these replacements.

Here $\delta V$ measures the interfacial volume change relative to the uniform
reacting bulk response in each phase. With reactions frozen, this reference
reduces to compression at fixed composition as in Eq.~(\ref{eq:dVmain}).
Only the excess columns contribute to the volume change from diffusion. In each phase,
symmetry of $\mathsf B$ and $\mathsf C$ gives
$\bm a^T\mathsf C\mathsf B^{-1}=\widetilde{\bm a}^{\,T}$, so
\[
 \delta V=-\Delta v N_{\rm conv}+\sum_{j=H,Q}\bm a_j^T\bm q_{{\rm excess},j}
 =-\Delta v N_{\rm conv}+\widetilde{\bm a}^{\,T}\bm J_{\rm in}/\zeta .
\]
The matrices $\mathsf E_j$ remain symmetric, since
$\mathsf E_j=\mathsf L_j^{1/2}(\mathsf L_j^{-1/2}\mathsf B_j\mathsf L_j^{-1/2})^{1/2}\mathsf L_j^{1/2}$.
All transposes here are ordinary transposes, even for complex $\zeta$.
Thus the same replacements give Eq.~(\ref{eq:dV3}).

For oscillations at fixed finite reaction rates,
$\mathsf B\to\mathsf C$ and $\widetilde{\bm a}\to\bm a$ as $|\zeta|\to\infty$.
The coefficient of $1/\sqrt{\zeta}$ in the column response then gives
$1/\sqrt{\tconv}$ from the second part of Eq.~(\ref{eq:psi3}) with the limiting matrices.
For stellar growth ($\zeta=\gamma$) we retain the rates in Eq.~(\ref{eq:endflux}) and storage in Eq.~(\ref{eq:stratxi}),
with both core fluxes zero at the center and the outer conditions of Sec.~\ref{sec:stratified}.

\textbf{\textit{Matched stars.}}---We fix $B$ by Maxwell matching and use fixed-composition indices in both phases for the $uds$ stars.
For Fig.~\ref{fig:uds}, $(a_4,m_s/\mathrm{MeV})=(1,86.143)$ gives $Y_s^Q=0.975$ at the boundary.
For the comparison at equal $x$ in Fig.~\ref{fig:uds}(a), the $uds$ and $ud$ sequences have
$P_c^{\rm term}=1790.7$ and $1793.9\MeVfm$, respectively.

\begin{figure}[!htbp]
\centering
\includegraphics[width=0.96\textwidth]{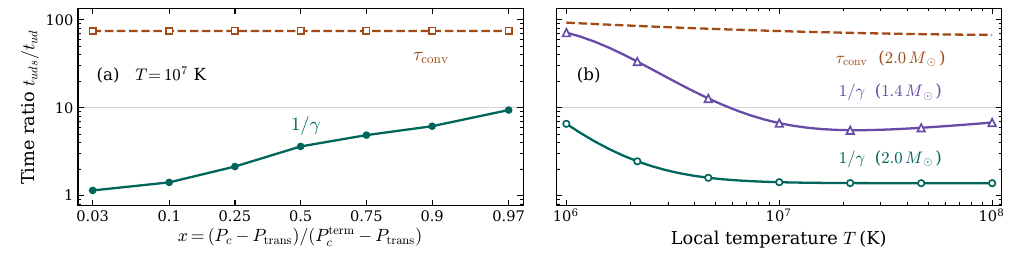}
\caption{Local $t_{uds}/t_{ud}$ ($t=\tconv$ or $1/\gamma$) at $2\Delta\varepsilon_{\rm S}$ with Urca frozen and $\Upsilon_s$ from Eq.~(\ref{eq:udsrate}).
The $ud$ reference has $c_s^2=1/3$ (Fig.~\ref{fig:third}). (a) At equal $x$ (defined separately as in Fig.~\ref{fig:growth}, logit scale),
the $\tconv$ ratio stays near 75 while the growth-time ratio rises from 1.14 to 9.38.
(b) At fixed mass, the two $\tconv$ ratios agree within $0.3\%$ and only one is shown.}
\label{fig:uds}
\end{figure}

\textbf{\textit{Oscillatory response.}}---At $2.0\,M_\odot$ and $10^7$~K, setting $\lambda_s=0$ before taking the high-frequency limit gives
$\tconv=7.41$~h, $4.82$ times the $ud$ value. At finite rates, strangeness freezes in this limit,
raising $\tconv$ by another factor of $15.4$ for the same $uds$ star.

\textbf{\textit{Conserved strangeness.}}---With all weak reactions frozen, the original core supplies
the strange quarks in newly converted matter. Integrating Eq.~(\ref{eq:endflux}) for strangeness
over the core, using Eq.~(\ref{eq:udsflux}) and dividing by $\gamma$ before taking $\gamma\to0$
adds a third constraint to Eq.~(\ref{eq:stratcons}),
\begin{equation}
 \int_Q e^\Psi r^2 n_Q y_s\,\dd r
 =-r_{\rm trans}^2 Y_s^Q\,\frac{\Delta P_{\rm conv}}{\mu g},
 \label{eq:udscons}
\end{equation}
where $y_s$ is the Lagrangian perturbation of $Y_s$. Since only the core can supply strangeness, Eq.~(\ref{eq:udscons})
and Cauchy--Schwarz give, with $a\equiv r_{\rm trans}$ and $N\equiv N_{\rm conv}$,
\begin{equation}
 \int_Q(n_Q y_s)^2\,\dd V\ge
 \frac{a^4(Y_s^Q N)^2}{\int_Q\dd V}
 =3a(Y_s^Q N)^2[1+O(a^2)] .
 \label{eq:corestrange}
\end{equation}
Assume $Y_s^Q>0$, finite positive stiffnesses and Eq.~(\ref{eq:coregap}) even without the
total strangeness constraint. Subtracting Eq.~(\ref{eq:coretrial}) leaves all of $y_s$ in $u_0$.
The energy cross term costs at most $c_0\|u_0\|^2/2+O(a^4N^2)$ as in Sec.~\ref{sec:stratified}.
By Eq.~(\ref{eq:corestrange}) the remaining $c_0\|u_0\|^2/2$ is at least of order $aN^2$,
outweighing the $O(a^3N^2)$ mechanical driving and precluding growth for sufficiently small cores.

At finite radius we solve with Eq.~(\ref{eq:udscons}). The surface
residual vanishes at $P_c^*=800.8\MeVfm$ ($x=0.384$, $M=1.653\,M_\odot$).
At $10^7$~K the mode changes from decay to growth as $x$ increases through this point.
We find no growth at $2.0\,M_\odot$ ($x=0.102$), while at $1.4\,M_\odot$ ($x=0.938$)
redistribution alone gives $1/\gamma=644$~s.

\textbf{\textit{Finite reaction rate.}}---With Urca frozen, we now take $\gamma\to0$ at fixed $\Upsilon_s>0$.
Integrating by parts as in Sec.~\ref{sec:stratified} gives
$\mathcal D+\int_Q r^2e^\Psi\Upsilon_s|\widehat\lambda_s|^2\,\dd r=0$.
Both terms are nonnegative, so the static condition $\lambda_s=0$ throughout the core
replaces Eq.~(\ref{eq:udscons}). At the rate in Eq.~(\ref{eq:udsrate}) we find growth in both stars.
Even for $\gamma\tau_s\ll1$, the flux per unit affinity scales as $\sqrt{\Upsilon_s}$
in the single-channel estimate of Sec.~\ref{sec:cfl}. At $10^7$~K, multiplying $\Upsilon_s$ by $10^5$
at fixed structure shortens $1/\gamma$ by $3.0\%$ at $2.0\,M_\odot$ and $35\%$ at $1.4\,M_\odot$.
Across Fig.~\ref{fig:uds}(a) the reduction rises from $2.6\%$ at $x=0.03$ to $51\%$ at $x=0.97$.
Even at the enhanced rate the $uds$ growth time at $x=0.97$ is $4.56$ times the $ud$ value.

For the $2.0\,M_\odot$ star at the original rate with Urca frozen, $|\lambda_s^{Q,I}|$ in the growing mode reaches $2\pi T$,
the limit of the linear rate, at
$|\Delta P_{\rm trans}|/P_{\rm trans}=2.92\times10^{-3}$ ($10^7$~K) or $8.75\times10^{-6}$ ($10^6$~K).
At $a_4=1$, $m_s=100$~MeV gives a jump of $1.98\Delta\varepsilon_{\rm S}$ and growth times of
$5.21$~h and $35.2$~s at $2.0$ and $1.4\,M_\odot$, respectively ($10^7$~K, frozen Urca; $5.21$~h and $63.4$~s in Fig.~\ref{fig:uds}).

At $P_{\rm trans}=4\MeVfm$ we match the jumps in Fig.~\ref{fig:smallthird} in increasing order with
$m_s=100$~MeV and $a_4=0.488815,0.527145$. The $2.0\,M_\odot$ stars give $\tconv=93.3,45.9$~d at $10^7$~K.
Both limiting junctions give stable fundamental modes.
Halving the nominal mesh spacing from 5 to 2.5~m changes the growth times of the nine $uds$ stars
in Fig.~\ref{fig:uds}(a) and (b) at $10^7$~K by less than $0.03\%$.
\par\endgroup

\clearpage
\section{Local response of a color-flavor-locked interface}
\label{sec:cfl}
\begingroup
\linespread{0.90}\selectfont
\setlength{\abovedisplayskip}{4pt plus 2pt minus 3pt}
\setlength{\belowdisplayskip}{4pt plus 2pt minus 3pt}

\textbf{\textit{Lepton diffusion.}}---Neutral color-flavor-locked (CFL) matter~\cite{Alford1999,RajagopalWilczek2001} contains no bulk leptons.
Neglecting storage in charged boundary layers~\cite{Alford2001}, all released leptons stay in $H$.
We use the CFL grand potential density~\cite{Alford2005,ZhangMann2021}
\begin{equation}
\Omega=\frac{3}{4\pi^2}\left[(m_s^2-4\Delta^2)(\mu_B/3)^2-a_4(\mu_B/3)^4\right]+B_{\rm eff}.
\label{eq:cfl}
\end{equation}
From the reference $(a_4,m_s/\mathrm{MeV},\Delta/\mathrm{MeV})=(0.8,100,50)$ we vary one parameter at a time,
taking $a_4=0.65,1$, strange-quark mass $m_s=150$~MeV or pairing gap $\Delta=30,100$~MeV.
We refit $B_{\rm eff}$ for each set by matching pressures at $\mu_B=\mu_n^H$ to normal GM1 matter
at $P_{\rm trans}=10$ or $80\MeVfm$.

We use two half spaces, $n_H\mu g=10\MeVfm\,\mathrm{km^{-1}}$, frozen Urca reactions and no stellar mass constraint.
For comparison we use the two-flavor equations of state of Table~\ref{tab:main} at this same pressure gradient.
Both CFL and two-flavor estimates use one lepton current (Sec.~\ref{sec:linear}) with $Y_H=Y_e^H+Y_\mu^H$.
We hold $Y_\mu^H$ fixed in the derivatives, taking $a_H=a_e$ and $\chi_H=\chi_{ee}$
in place of the fast-interdiffusion reduction of Eq.~(\ref{eq:muons}).
At $10\MeVfm$ this two-flavor $\tconv$ ($\alpha_s=1$ in the quark diffusivity)
exceeds the two-current value (Sec.~\ref{sec:muons}) by $13$--$30\%$ at the same gradient over $10^5$--$10^9$~K.

For CFL we approximate the lepton work $Y_e^H\lambda_e^I+Y_\mu^H\lambda_\mu^I$
by $Y_H\mu_L^I$, where $\mu_L^I$ is the mantle lepton potential at the interface.
For instantaneous strangeness production we match $\mu_B^H=\mu_H-Y_H\mu_L^I=\mu_B^{\rm CFL}$
at the common interface pressure.
With $\Delta Y=Y_H$ and $a_{\rm co}=\Delta v/Y_H$, Eq.~(\ref{eq:tconv}) gives $\tconv=L_H^2/D_H$.
Thus $\tconv\propto T^2$ for CFL and increases more slowly for two flavors,
where quark diffusion also contributes (Sec.~\ref{sec:transport}).
At $10\MeVfm$, $L_H=0.29$--$0.44$~km and $\tconv$ is $0.49$--$1.1$ times the two-flavor value at
$10^5$~K and $2.7$--$6.2$ times at $10^9$~K. At $80\MeVfm$, $L_H=3.81$--$6.85$~km.
For instantaneous production $\tconv$ sets the initial response. Extending this solution
to $t\sim\tconv$ requires a mantle much thicker than $L_H$.

\textbf{\textit{Bulk versus surface supply.}}---Let $\lambda$ be the energy available per converted baryon after
subtracting the work of redistributing the leptons. For the unpaired core,
the three-flavor coexistence condition of Sec.~\ref{sec:uds} gives
$\lambda\equiv\Delta v\,p-(Y_e^H-Y_e^Q)\lambda_e^I-Y_\mu^H\lambda_\mu^I
=-Y_s^Q\lambda_s^{Q,I}$.
To illustrate how a bulk rate gives a flux per unit area, take a single strangeness channel with constant
coefficients and diffusivity $D_f$. For $\gamma\tau_s\ll1$ we can neglect storage to leading order.
At proper distance $z$ into a large quark core,
$D_f\partial_z^2\lambda_s=\lambda_s/\tau_s$ with $\lambda_s(\infty)=0$. Thus
\[
\lambda_s(z)=\lambda_s^{Q,I}e^{-z/\ell_s},\qquad \ell_s=\sqrt{D_f\tau_s},\qquad
Y_s^Q J_B=-\int_0^\infty\Upsilon_s(\mu_d)\lambda_s(z)\,\dd z
=\frac{\Upsilon_s(\mu_d)\ell_s}{Y_s^Q}\lambda .
\]
The two factors of $Y_s^Q$ in $\lambda/J_B$ come from the strangeness
required per baryon and the conversion of $\lambda_s^{Q,I}$ to $\lambda$.
The reaction region can extend far beyond the microscopic interface. To match the mass, transition pressure
and jump of the $2.0\,M_\odot$ CFL star in Sec.~\ref{sec:cflstar}, we use $(a_4,m_s/\mathrm{MeV})=(0.817731,100)$
for the unpaired core.
At $10^7$~K, $\ell_s=3.90$~m and $Y_s^Q=0.967$ give an effective thickness $\ell_s/(Y_s^Q)^2=4.17$~m.

In our CFL limit $Y_s^Q=1$ and no independent bulk current supplies strangeness.
Each converted baryon requires one $d\to s$ transition at the interface.
We normalize the unknown surface rate to Eq.~(\ref{eq:udsrate}) with $\mu_d$ replaced by $\mu_B/3$.
The linear baryon flux $J_B$ and affinity $\lambda$ in the one-current model are
\begin{equation}
J_B=\delta\Upsilon_s\lambda,\qquad
\Upsilon_s(\mu_B/3)=\frac{64G_F^2\sin^2\theta_C\cos^2\theta_C}{5\pi^3}(\mu_B/3)^5 T^2,\qquad
\lambda=\Delta v(\Delta P_{\rm trans}-\Delta P_{\rm conv})-Y_H\mu_L^I ,
\label{eq:nonlept}
\end{equation}
where $\delta$ is the effective thickness. For forcing proportional to $e^{\gamma t}$,
$\gamma>0$, lepton conservation gives
$\sqrt{\gamma}\,e_H(\mu_L^I-a_H\Delta P_{\rm trans})=Y_H J_B$.
Using $J_B=\gamma\Delta P_{\rm conv}/(\mu g)$ and $f_H\equiv1-a_H/a_{\rm co}$ gives
\begin{subequations}
\begin{equation}
\frac{\Delta P_{\rm conv}}{\Delta P_{\rm trans}}=
\frac{f_H}{1+f_H\sqrt{\gamma\tconv}+\gamma\tau_\delta},\qquad
\tau_\delta\equiv\frac{1}{\mu g\,\Delta v\,\delta\,\Upsilon_s}.
\label{eq:layer}
\end{equation}
Diffusion and reaction act in series but their times do not add.
For a pressure step (Sec.~\ref{sec:linear}), multiply Eq.~(\ref{eq:layer})
at $\gamma=\zeta$ by the unit-step transform $1/\zeta$. For fixed $\tau_\delta>0$,
\begin{equation}
 \int_0^\infty e^{-\zeta t}\frac{N_{\rm conv}(t)}{N_{\rm rap}}\,\dd t
 =\frac{f_H}{\zeta(1+f_H\sqrt{\zeta\tconv}+\zeta\tau_\delta)}
 \sim\frac{f_H}{\zeta^2\tau_\delta}\quad(\zeta\to+\infty).
 \label{eq:cflstep}
\end{equation}
\end{subequations}
The finite surface rate caps the initial flux. Inverting the leading term in Eq.~(\ref{eq:cflstep})
gives $N_{\rm conv}/N_{\rm rap}\simeq f_Ht/\tau_\delta$. Setting $\tau_\delta=0$
first recovers the $\sqrt t$ law of Eq.~(\ref{eq:convstepshort}).

Matching $J_B/\lambda$ in Eq.~(\ref{eq:nonlept}) to the single-channel estimate above gives
$\delta=[\ell_s/(Y_s^Q)^2]\,\Upsilon_s(\mu_d)/\Upsilon_s(\mu_B/3)=[\ell_s/(Y_s^Q)^2](3\mu_d/\mu_B)^5=4.25$~m.
We use this normalization for the stellar comparison in Sec.~\ref{sec:cflstar}.

For the reference CFL set at $10\MeVfm$, $f_H=1.12$ and a $10$~fm layer gives
$\tau_\delta=1.6\times10^6$~yr at $10^9$~K. For $\tau_\delta\gg\tconv$, $\Delta P_{\rm conv}/\Delta P_{\rm trans}=1/2$
in Eq.~(\ref{eq:layer}) occurs at $1/\gamma\simeq\tau_\delta/(2f_H-1)=0.81\,\tau_\delta$.
This is a forcing time, distinct from a pressure-step response or a stellar growth time.

Before conversion, $\mu_L^I=a_H\Delta P_{\rm trans}$ and $\lambda=f_H\Delta v\,\Delta P_{\rm trans}$
reaches $2\pi T$ at
$\Delta P_{\rm trans}/P_{\rm trans}=0.021(T/10^9\,\mathrm K)$.
The nonlinear rate divides $\tau_\delta$ by $1+(\lambda/2\pi T)^2$, giving initial reaction times
of $1.3$, $6.6$ and $6.9$~Myr at $10^9$, $10^8$ and $10^7$~K for a $1\%$ overpressure.
At fixed overpressure and $|\lambda|\gg2\pi T$, the nonlinear factor cancels the
$T^{-2}$ dependence of $\tau_\delta$, leaving a finite initial reaction time.
The layer and rate are hypothetical. Over such times both the half-space and frozen-Urca approximations may fail.
\par\endgroup

\clearpage
\section{Secular growth of a star with a color-flavor-locked core}
\label{sec:cflstar}
\setlength{\intextsep}{5pt}

\textbf{\textit{Stellar model.}}---We now replace the two half spaces of Sec.~\ref{sec:cfl} by a finite, stratified star.
For the reference CFL parameters in Sec.~\ref{sec:cfl}, $m_s=2\Delta$ and Eq.~(\ref{eq:cfl}) gives
$c_s^2=1/3$. Matching to GM1 at $P_{\rm trans}=184.05\MeVfm$ gives
$B_{\rm eff}=227.48\MeVfm$ and $\Delta\varepsilon=1.3675\Delta\varepsilon_{\rm S}$.
The mass at core onset is $2.20\,M_\odot$. The $2.0\,M_\odot$ hybrid star has
$P_c=359.83\MeVfm$, $R_\star=12.49$~km, $r_{\rm trans}=3.32$~km and
$n_H\mu g=37.59\MeVfm\,\mathrm{km^{-1}}$. With inertia retained and fixed mantle composition,
the nodeless fundamental has $\omega_0^2=+1.93\times10^8$ and $-1.41\times10^8\,\mathrm{s^{-2}}$
for slow and rapid conversion, respectively.

\textbf{\textit{Interface conditions.}}---We use the quasistatic mechanics of Sec.~\ref{sec:stratified}, retaining
$\gamma$ in transport and conversion. The only perturbations in the barotropic core are $\xi$ and $\Delta P$,
with $3\xi+\Delta P/(\Gamma P)=0$ at the center. In the mantle we solve Eqs.~(\ref{eq:endflux})
and (\ref{eq:stratxi}) with independent electron and muon currents and the outer conditions
of Sec.~\ref{sec:stratified}. The pressure perturbation is continuous and
$[\xi]=\Delta P_{\rm conv}[1/(rP')]$. We assign no lepton flux or bulk weak rate to the core.
With $\bm r_\ell\equiv(Y_e^H,Y_\mu^H)^T$, each converted baryon releases $\bm r_\ell$ into the mantle.
We therefore replace $Y_H\mu_L^I$ in Eq.~(\ref{eq:nonlept}) by $\bm r_\ell^T\bm\lambda^I$.
Lepton balance and Eq.~(\ref{eq:cflflux}) give
\begin{equation}
\bm J_H^I=\frac{\gamma\Delta P_{\rm conv}}{\mu g}\bm r_\ell,\qquad
\bm r_\ell^T\bm\lambda^I
=\Delta v\,[\Delta P_{\rm trans}-(1+\gamma\tau_\delta)\Delta P_{\rm conv}],\qquad
\tau_\delta\equiv(\mu g\Delta v\,\delta\Upsilon_s)^{-1}.
\label{eq:cflstar}
\end{equation}
Here $\bm\lambda^I$ is evaluated on the mantle side. Instantaneous strangeness production
sets $\tau_\delta=0$ but leaves both mantle flux conditions in place.
With $\xi(0)=1$ we find positive real roots of $\Delta P(R_\star)=0$ and verify them as eigenvalues of
the homogeneous problem. The solution fixes $\Delta P_{\rm conv}/\Delta P_{\rm trans}$, which was prescribed
as $1/2$ only in the local forcing example of Sec.~\ref{sec:cfl}.

\begin{table}[htbp]
\caption{Local linear growth time $1/\gamma$ for the $2.0\,M_\odot$ star with a CFL core.
At each uniform local $T$, we vary strangeness production at the interface and independently
freeze or include linearized nucleonic direct Urca wherever allowed (Sec.~\ref{sec:weak}).
The $10^9$~K row extrapolates the mantle transport model. To obtain times at infinity,
divide by the interface lapse $0.4702$ for $\Phi(\infty)=0$.}
\label{tab:cflstar}
\begin{ruledtabular}
\begin{tabular}{ccccc}
&\multicolumn{2}{c}{Instantaneous strangeness production}&\multicolumn{2}{c}{Effective thickness $\delta=10$~fm}\\
$T$ (K)&Urca frozen&Direct Urca&Urca frozen&Direct Urca\\
\hline
$10^7$&$5.47$~h&$5.47$~h&$5.69\times10^9$~yr&$5.65\times10^9$~yr\\
$10^8$&$22.8$~d&$8.47$~d&$5.69\times10^7$~yr&$5.65\times10^7$~yr\\
$10^9$&$6.24$~yr&$26.1$~h&$5.69\times10^5$~yr&$5.65\times10^5$~yr
\end{tabular}
\end{ruledtabular}
\end{table}

At $10^7$~K with nucleonic direct Urca, $\delta=4.25$~m (Sec.~\ref{sec:cfl}) gives $\tau_\delta=427$~s
and $1/\gamma=5.64$~h, near the instantaneous limit of $5.47$~h. With the same Urca rates,
the equations of Sec.~\ref{sec:uds} give $5.58$~h for the matched unpaired star of Sec.~\ref{sec:cfl}.
Matching pressure, jump and mass still leaves differences in the equation of state and transport.

\textbf{\textit{Which reaction sets the time?}}---For instantaneous strangeness production, direct Urca
relaxes the lepton excess and substantially accelerates growth at high $T$ (Table~\ref{tab:cflstar}).
For $\delta=10$~fm, including direct Urca changes the growth time by less than $1\%$.
In this case $|\bm r_\ell^T\bm\lambda^I/(\Delta v\Delta P_{\rm trans})|<10^{-8}$ with direct Urca
and $\Delta P_{\rm conv}/\Delta P_{\rm trans}=0.4958$ at all three temperatures.
Equation~(\ref{eq:cflstar}) then gives
\begin{equation}
\frac{1}{\gamma}\simeq \tau_\delta
\frac{\Delta P_{\rm conv}}{\Delta P_{\rm trans}-\Delta P_{\rm conv}}
\simeq 0.983\,\tau_\delta .
\label{eq:cflscale}
\end{equation}
For example, at $10^7$~K the local reaction parameter is $\tau_\delta=5.74\times10^9$~yr.
The factor relating it to the growth time depends on the star. For the same CFL parameters rematched at
$P_{\rm trans}=80\MeVfm$, the $1.60\,M_\odot$ star at $P_c=400\MeVfm$
gives a pressure ratio of $0.693$ and $1/\gamma\simeq2.26\,\tau_\delta$ at $10^7$~K
with the same $\delta$ and direct Urca.

\textbf{\textit{Sensitivity to the interface rate and bulk gap.}}---For the $2.0\,M_\odot$ star with direct Urca we find
$1/\gamma\propto(\delta T^2)^{-1}$ to within $10^{-4}$ for $\delta=1,10,100$~fm
at the three temperatures in Table~\ref{tab:cflstar}. At $10^9$~K, refitting $B_{\rm eff}$
and $P_c$ at the same transition pressure and mass for bulk gaps $\Delta=30$ and $100$~MeV
gives $5.60\times10^5$ and $5.78\times10^5$~yr at fixed $\delta=10$~fm.
The bulk gap enters the equation of state. We do not solve for the electrostatic potential
or gap profile across the interface, so the actual reaction strength remains unknown.
The fixed-temperature eigenvalues give linear amplification times. Predicting the accumulated growth
requires the thermal history.

\textbf{\textit{Numerical checks.}}---Halving the nominal mesh spacing from $5$ to $2.5$~m changes the times in Table~\ref{tab:cflstar}
by less than $10^{-5}$ in relative terms. The surface roots and the corresponding homogeneous eigenvalues
agree to $10^{-9}$ in relative terms. With conversion blocked, a scan of 51 logarithmically
spaced rates from $10^{-28}$ to $10^2\,\mathrm{s^{-1}}$ gives no surface sign change
at $10^7$ or $10^9$~K with direct Urca.


\begin{thebibliography}{99}
\addtolength{\itemsep}{0pt minus 0.3pt}
\setlength{\baselineskip}{0.96\baselineskip}

\bibitem{Xia2020} C.-J. Xia, T. Maruyama, N. Yasutake, T. Tatsumi, H. Shen, and
H. Togashi, Phys. Rev. D \textbf{102}, 023031 (2020), arXiv:2005.02273.

\bibitem{Yasutake2016} N. Yasutake, H. Chen, T. Maruyama, and T. Tatsumi,
J. Phys. Conf. Ser. \textbf{665}, 012068 (2016), arXiv:1309.1954.

\bibitem{Haensel1989} P. Haensel, J. L. Zdunik, and R. Schaeffer, Astron. Astrophys.
\textbf{217}, 137 (1989).

\bibitem{Pereira2018} J. P. Pereira, C. V. Flores, and G. Lugones, Astrophys. J.
\textbf{860}, 12 (2018), arXiv:1706.09371.

\bibitem{Lugones2023} G. Lugones, M. Mariani, and I. F. Ranea-Sandoval, J. Cosmol.
Astropart. Phys. 03 (2023) 028, arXiv:2106.10380.

\bibitem{Mariani2019} M. Mariani, M. G. Orsaria, I. F. Ranea-Sandoval, and G. Lugones,
Mon. Not. R. Astron. Soc. \textbf{489}, 4261 (2019), arXiv:1909.08661.

\bibitem{Ranea2022} I. F. Ranea-Sandoval, O. M. Guilera, M. Mariani, and G. Lugones,
Phys. Rev. D \textbf{106}, 043025 (2022), arXiv:2208.07667.

\bibitem{Rau2023} P. B. Rau and A. Sedrakian, Phys. Rev. D \textbf{107}, 103042 (2023),
arXiv:2212.09828.

\bibitem{RauSalaben2023} P. B. Rau and G. G. Salaben, Phys. Rev. D \textbf{108}, 103035
(2023), arXiv:2309.08540.

\bibitem{Zhang2026} C. Zhang, Phys. Rev. D \textbf{114}, 083025 (2026), arXiv:2606.17231.

\bibitem{Mariani2026} M. Mariani, M. G. Orsaria, G. Lugones, and I. F. Ranea-Sandoval,
Phys. Rev. D \textbf{114}, 023035 (2026), arXiv:2606.30264.

\bibitem{Iida1997a} K. Iida and K. Sato, Prog. Theor. Phys. \textbf{98}, 277 (1997).

\bibitem{Iida1997b} K. Iida, Prog. Theor. Phys. \textbf{98}, 739 (1997).

\bibitem{Iida1998} K. Iida and K. Sato, Phys. Rev. C \textbf{58}, 2538 (1998).

\bibitem{RenZhang2020} J. Ren and C. Zhang, Phys. Rev. D \textbf{102}, 083003 (2020),
arXiv:2006.09604.

\bibitem{LugonesGrunfeld2021} G. Lugones and A. G. Grunfeld, Universe \textbf{7}, 493 (2021).

\bibitem{supplement} See the \hyperlink{supplementstart}{Supplemental Material}
for the stellar models, transport coefficients, finite-frequency response,
a response bound for finite interface resistance, parameter scans, numerical checks,
and strangeness transport and secular growth in stars with unpaired or color-flavor-locked cores.
The Supplemental Material includes Refs.~\cite{Yakovlev2004,Sun2025,Alford2005,Farhi1984,Chandrasekhar1964ApJ,Read2009,Yakovlev2001,Haensel1992,Iwamoto1982,Blaschke2001,Fernandez2005,Haensel2002,Hinderer2008,TakatsyKovacs2020,Yudin2017,Heikinheimo2026,ZhangMann2021}.

\bibitem{Olinto1987} A. V. Olinto, Phys. Lett. B \textbf{192}, 71 (1987).

\bibitem{Furusawa2016} S. Furusawa, T. Sanada, and S. Yamada, Phys. Rev. D \textbf{93},
043019 (2016), arXiv:1511.08153.

\bibitem{Alford2015} M. G. Alford, S. Han, and K. Schwenzer, Phys. Rev. C \textbf{91},
055804 (2015), arXiv:1404.5279.

\bibitem{Thorne1977} K. S. Thorne, Astrophys. J. \textbf{212}, 825 (1977).

\bibitem{Chandrasekhar1964} S. Chandrasekhar, Phys. Rev. Lett. \textbf{12}, 114 (1964),
\textbf{12}, 437(E) (1964).

\bibitem{Gondek1997} D. Gondek, P. Haensel, and J. L. Zdunik, Astron. Astrophys.
\textbf{325}, 217 (1997).

\bibitem{Karlovini2004} M. Karlovini, L. Samuelsson, and M. Zarroug,
Class. Quantum Grav. \textbf{21}, 1559 (2004), arXiv:gr-qc/0309056.

\bibitem{Canullan2025} M. O. Canullan-Pascual, G. Lugones, M. G. Orsaria, and
I. F. Ranea-Sandoval, Astrophys. J. \textbf{989}, 135 (2025), arXiv:2412.20133.

\bibitem{Jimenez2026} J. C. Jim\'enez, R. Mamani-Ramirez, and D. Gondek-Rosi\'nska,
arXiv:2612.10507.

\bibitem{GM1991} N. K. Glendenning and S. A. Moszkowski, Phys. Rev. Lett. \textbf{67},
2414 (1991).

\bibitem{Alford2013} M. G. Alford, S. Han, and M. Prakash, Phys. Rev. D \textbf{88},
083013 (2013).

\bibitem{Carslaw1959} H. S. Carslaw and J. C. Jaeger, \textit{Conduction of Heat in Solids}, 2nd ed.
(Clarendon Press, Oxford, 1959), Chap.~XI.

\bibitem{Kraav2021} K. Y. Kraav, M. E. Gusakov, and E. M. Kantor,
Mon. Not. R. Astron. Soc. Lett. \textbf{506}, L74 (2021).

\bibitem{YS1990} D. G. Yakovlev and D. A. Shalybkov, Sov. Astron. Lett. \textbf{16}, 86 (1990).

\bibitem{Passamonti2017} A. Passamonti, T. Akg\"un, J. A. Pons, and J. A. Miralles,
Mon. Not. R. Astron. Soc. \textbf{465}, 3416 (2017).

\bibitem{Beloborodov2016} A. M. Beloborodov and X. Li, Astrophys. J. \textbf{833}, 261 (2016).

\bibitem{Dommes2020} V. A. Dommes, M. E. Gusakov, and P. S. Shternin, Phys. Rev. D
\textbf{101}, 103020 (2020), arXiv:2006.09840.

\bibitem{Heiselberg1993} H. Heiselberg and C. J. Pethick, Phys. Rev. D \textbf{48}, 2916
(1993).

\bibitem{Seidov1971} Z. F. Seidov, Astron. Zh. \textbf{48}, 443 (1971) [Sov. Astron.
\textbf{15}, 347 (1971)].

\bibitem{GW170817Properties} B. P. Abbott \textit{et al.} (LIGO Scientific Collaboration and Virgo Collaboration),
Phys. Rev. X \textbf{9}, 011001 (2019), arXiv:1805.11579.

\bibitem{Typel2010} S. Typel, G. R\"opke, T. Kl\"ahn, D. Blaschke, and H. H. Wolter,
Phys. Rev. C \textbf{81}, 015803 (2010).

\bibitem{Shen2020} H. Shen, F. Ji, J. Hu, and K. Sumiyoshi, Astrophys. J. \textbf{891}, 148 (2020).

\bibitem{Alford1999} M. Alford, K. Rajagopal, and F. Wilczek, Nucl. Phys. B \textbf{537},
443 (1999), arXiv:hep-ph/9804403.

\bibitem{RajagopalWilczek2001} K. Rajagopal and F. Wilczek, Phys. Rev. Lett. \textbf{86},
3492 (2001), arXiv:hep-ph/0012039.

\bibitem{Alford2001} M. Alford, K. Rajagopal, S. Reddy, and F. Wilczek, Phys. Rev. D \textbf{64},
074017 (2001), arXiv:hep-ph/0105009.

\bibitem{Madsen1993} J. Madsen, Phys. Rev. D \textbf{47}, 325 (1993).

\bibitem{Page2013} D. Page, J. M. Lattimer, M. Prakash, and A. W. Steiner,
Stellar superfluids, in \textit{Novel Superfluids}, edited by K. H. Bennemann and
J. B. Ketterson (Oxford University Press, Oxford, 2014), Vol.~2, Chap.~21,
pp.~505--579, arXiv:1302.6626.

\bibitem{Goglichidze2023} O. A. Goglichidze and M. E. Gusakov, Phys. Rev. C
\textbf{108}, 025814 (2023), arXiv:2309.03313.

\bibitem{Alford2014} M. G. Alford, H. Nishimura, and A. Sedrakian, Phys. Rev. C
\textbf{90}, 055205 (2014), arXiv:1408.4999.

\bibitem{ZhangPretel2026} C. Zhang, J. M. Z. Pretel, and R. Xu, Phys. Rev. D
\textbf{113}, 043006 (2026), arXiv:2507.01371.

\bibitem{Zhang2024} C. Zhang, Y. Luo, H.-B. Li, L. Shao, and R. Xu, Phys. Rev. D
\textbf{109}, 063020 (2024), arXiv:2306.08234.

\bibitem{Yang2026} Z. Yang, T. Zeng, Y. Yan, W.-L. Yuan, C. Zhang, and E. Zhou,
Phys. Rev. D \textbf{113}, 023021 (2026), arXiv:2507.00776.

\bibitem{Yakovlev2004} D. G. Yakovlev and C. J. Pethick, Annu. Rev. Astron. Astrophys.
\textbf{42}, 169 (2004), arXiv:astro-ph/0402143.

\bibitem{Sun2025} T. T. Sun, Z. Y. Zheng, H. Chen, J. B. Wei, G. F. Burgio, and
H.-J. Schulze, Phys. Rev. D \textbf{111}, 043008 (2025), arXiv:2408.06599.

\bibitem{Alford2005} M. Alford, M. Braby, M. Paris, and S. Reddy, Astrophys. J. \textbf{629},
969 (2005).

\bibitem{Farhi1984} E. Farhi and R. L. Jaffe, Phys. Rev. D \textbf{30}, 2379 (1984).

\bibitem{Chandrasekhar1964ApJ} S. Chandrasekhar, Astrophys. J. \textbf{140}, 417 (1964),
\textbf{140}, 1342(E) (1964).

\bibitem{Read2009} J. S. Read, B. D. Lackey, B. J. Owen, and J. L. Friedman,
Phys. Rev. D \textbf{79}, 124032 (2009).

\bibitem{Yakovlev2001} D. G. Yakovlev, A. D. Kaminker, O. Y. Gnedin, and P. Haensel,
Phys. Rep. \textbf{354}, 1 (2001), arXiv:astro-ph/0012122.

\bibitem{Haensel1992} P. Haensel and R. Schaeffer, Phys. Rev. D \textbf{45}, 4708 (1992).

\bibitem{Iwamoto1982} N. Iwamoto, Ann. Phys. (N.Y.) \textbf{141}, 1 (1982).

\bibitem{Blaschke2001} D. Blaschke, H. Grigorian, and D. N. Voskresensky,
Astron. Astrophys. \textbf{368}, 561 (2001), arXiv:astro-ph/0009120.

\bibitem{Fernandez2005} R. Fern\'andez and A. Reisenegger, Astrophys. J. \textbf{625}, 291
(2005), arXiv:astro-ph/0502116.

\bibitem{Haensel2002} P. Haensel, K. P. Levenfish, and D. G. Yakovlev,
Astron. Astrophys. \textbf{394}, 213 (2002), arXiv:astro-ph/0208078.

\bibitem{Hinderer2008} T. Hinderer, Astrophys. J. \textbf{677}, 1216 (2008),
\textbf{697}, 964(E) (2009), arXiv:0711.2420.

\bibitem{TakatsyKovacs2020} J. Tak\'atsy and P. Kov\'acs, Phys. Rev. D \textbf{102}, 028501 (2020), arXiv:2007.01139.

\bibitem{Yudin2017} A. V. Yudin, T. L. Razinkova, and D. K. Nadyozhin,
Astron. Lett. \textbf{43}, 50 (2017), arXiv:1702.04546.

\bibitem{Heikinheimo2026} M. Heikinheimo, H. Lempi\"ainen, R. Paatelainen,
T. Ruosteoja, and K. Tuominen, arXiv:2609.35165.

\bibitem{ZhangMann2021} C. Zhang and R. B. Mann, Phys. Rev. D \textbf{103},
063018 (2021), arXiv:2009.07182.

\end{thebibliography}
\end{document}